\let\StandardLabel\label
\documentclass[aps,prl,reprint,longbibliography,floatfix,nobibnotes,nofootinbib,eprint]{revtex4-2}
\let\label\StandardLabel

\usepackage{footnotehyper}

\makeatletter
\AtBeginDocument{
  \long\def\make@footnotetext#1{%
    \set@footnotefont
    \set@footnotewidth
    \@parboxrestore
    \protected@edef\@currentlabel{\csname p@\@mpfn\endcsname\@thefnmark}%
    \color@begingroup
      \@makefntext{\rule\z@\footnotesep\ignorespaces#1\@finalstrut\strutbox}%
    \color@endgroup
    \minipagefootnote@drop
  }%
}
\makeatother
\usepackage{graphicx}
\usepackage{tikz}
\usetikzlibrary{arrows.meta}

\usepackage{microtype}
\usepackage[dvipsnames]{xcolor}
\makeatletter
\renewcommand{\p@subsection}{}
\renewcommand{\p@subsubsection}{}
\makeatother

\usepackage{mathtools,amssymb,amsthm,thmtools}
\usepackage{ascmac,fancybox}

\usepackage[most,breakable]{tcolorbox}
\makesavenoteenv{tcolorbox}
\usepackage{physics2}
\usephysicsmodule{ab,braket,diagmat,xmat,nabla.legacy,op.legacy,qtext.legacy,ab.legacy}
\usepackage{fixdif,derivative}
\usepackage{bm}
\allowdisplaybreaks[4]

\usepackage{hyperref}
\hypersetup{
    bookmarksnumbered=true,
    unicode=true,
    pdfstartview={FitH},
    pdftitle={},
    pdfauthor={},
    pdfsubject={},
    pdfcreator={},
    pdfproducer={},
    pdfkeywords={},
    pdfnewwindow=true,
    colorlinks=true,
    linkcolor=NavyBlue,
    citecolor=NavyBlue,
    filecolor=NavyBlue,
    urlcolor=NavyBlue,
    breaklinks=true,
    plainpages=false,
}
\usepackage{cleveref}
\crefname{equation}{Eq.}{Eqs.}
\Crefname{equation}{Eq.}{Eqs.}

\theoremstyle{plain}
\newtheorem{thm}{Theorem}
\crefname{thm}{Theorem}{Theorems}
\Crefname{thm}{Theorem}{Theorems}

\theoremstyle{definition}
\newtheorem{dfn}{Definition}
\crefname{dfn}{Definition}{Definitions}
\Crefname{dfn}{Definition}{Definitions}

\crefname{section}{Sec.}{Secs.}
\Crefname{section}{Section}{Sections}

\crefname{figure}{Fig.}{Figs.}
\Crefname{figure}{Figure}{Figures}

\tcbuselibrary{skins, breakable, theorems}
\tcbset{
    mytcb/.style={
        enhanced,
        breakable = true,
        fonttitle = \bfseries\hypersetup{allcolors=.},
        separator sign={:},
    }
}
\newtcolorbox{rebox}[1][]{
    mytcb,
    colback = white,
    title = {#1},
    separator sign={}
}
\makesavenoteenv{rebox}
\newtcbtheorem[auto counter, number within = section, crefname = {Def.}{Defs.}]{definition}{Def.}{mytcb}{thm}
\makesavenoteenv{definition}
\newtcbtheorem[auto counter, use counter from = definition, crefname = {Thm.}{Thms.}]{theorem}{Thm.}{mytcb}{thm}
\makesavenoteenv{theorem}
\newtcbtheorem[auto counter, use counter from = definition, crefname = {Prop.}{Props.}]{proposition}{Prop.}{mytcb}{thm}
\makesavenoteenv{proposition}
\newtcbtheorem[auto counter, use counter from = definition, crefname = {Lem.}{Lems.}]{lemma}{Lem.}{mytcb}{thm}
\makesavenoteenv{lemma}
\newtcbtheorem[auto counter, use counter from = definition, crefname = {Cor.}{Cors.}]{corollary}{Cor.}{mytcb}{thm}
\makesavenoteenv{corollary}
\newtcbtheorem[auto counter, use counter from = definition, crefname = {Rem.}{Rems.}]{remark}{Rem.}{mytcb, colback = white}{thm}
\makesavenoteenv{remark}
\newtcbtheorem[auto counter, use counter from = definition, crefname = {Conj.}{Conjs.}]{conjecture}{Conj.}{mytcb, colback = white}{thm}
\makesavenoteenv{conjecture}

\newcommand{\Explain}[1]{
    \text{\fcolorbox{black}{red!20}{\textcolor{black}{\scriptsize$#1$}}}{\color{red}
    \to}
}

\newcommand{\set}[2]{\left\{ #1 \mathrel{}\middle|\mathrel{} #2 \right\}}
\DeclareMathOperator{\id}{id}
\newcommand{\e}[1]{\mathrm{e}^{#1}}
\newcommand{\st}{\ \text{s.t.} \ }

\newcommand{\A}{\mathcal{A}}

\newcommand{\calC}{\mathcal{C}}
\newcommand{\D}{\mathcal{D}}
\newcommand{\E}{\mathcal{E}}
\newcommand{\F}{\mathcal{F}}
\newcommand{\freeF}{\mathbb{F}}
\renewcommand{\H}{\mathcal{H}}
\newcommand{\I}{\mathcal{I}}
\renewcommand{\L}{\mathcal{L}}
\newcommand{\M}{\mathcal{M}}
\newcommand{\N}{\mathbb{N}}

\newcommand{\freeO}{\mathbb{O}}
\renewcommand{\P}{\mathcal{P}}

\newcommand{\R}{\mathbb{R}}
\newcommand{\calR}{\mathcal{R}}
\newcommand{\freeS}{\mathbb{S}}
\newcommand{\T}{\mathsf{T}}
\newcommand{\U}{\mathcal{U}}
\newcommand{\V}{\mathcal{V}}
\newcommand{\W}{\mathcal{W}}
\newcommand{\Z}{\mathbb{Z}}

\DeclareMathOperator{\Fid}{Fid}

\newcommand{\sym}{\mathrm{sym}}
\newcommand{\cov}{\mathrm{cov}}
\newcommand{\rmmax}{\mathrm{max}}
\newcommand{\rmmin}{\mathrm{min}}
\newcommand{\rmin}{\mathrm{in}}
\newcommand{\rmout}{\mathrm{out}}
\newcommand{\rmtot}{\mathrm{tot}}

\newcommand{\eq}[1]{\begin{equation} #1 \end{equation}}

\def \({\left(}
\def \){\right)}
\def \[{\left[}
\def \]{\right]}

\newcommand{\lb}{\label}

\begin{document}

\title{Asymptotic distillation of channels and measurements with quantum coherence}
\author{Hiroaki Shimeno}
\email{shimeno.qi@gmail.com}
\affiliation{Department of Basic Science, The University of Tokyo, 3-8-1 Komaba, Meguro-ku, Tokyo 153-8902, Japan}

\author{Naoto Shiraishi}
\email{shiraishi@phys.c.u-tokyo.ac.jp}
\affiliation{Department of Basic Science, The University of Tokyo, 3-8-1 Komaba, Meguro-ku, Tokyo 153-8902, Japan}

\author{Ryuji Takagi}
\email{ryujitakagi@g.ecc.u-tokyo.ac.jp}
\affiliation{Department of Basic Science, The University of Tokyo, 3-8-1 Komaba, Meguro-ku, Tokyo 153-8902, Japan}

\begin{abstract}
    Unitary gates and projective measurements are essential building blocks in many quantum information processing tasks, and implementing them using the given noisy quantum processes under physical restrictions---known as distillation---is of practical and fundamental importance. Here, we fully characterize the asymptotic rates of distilling pure dynamical resources with energetic coherence only using the processes respecting energy conservation. In particular, we show that the optimal rate of distilling coherent unitary scales with the square root of the number of input copies. This stands in stark contrast to the coherent state distillation, which achieves an arbitrary sublinear rate, and the channel distillation in other settings that realize linear rates. Furthermore, we formulate the framework for asymptotic measurement distillation and show that the optimal rate of distilling projective coherent measurements obeys exactly the same square-root threshold as unitary distillation. Our results not only offer a novel characterization of the dynamical resource distillation with operationally motivated free operations, but also initiate the asymptotic analysis of quantum measurement manipulation under physical constraints.
\end{abstract}

\maketitle

\textit{\textbf{Introduction.---}}
Quantum coherence, superposition over distinct energy eigenstates, plays a pivotal role in many quantum information tasks, including quantum metrology~\cite{Giovannetti2006quantum}, clocks~\cite{Janzing2003quasiorder}, and work extraction~\cite{Lostaglio2015description}.
However, we cannot freely prepare quantum coherence due to the law of energy conservation, which forbids generating coherent states from scratch without additional resources~\cite{Bartlett2007reference,Gour2008resource,Marvian2012symmetry}.
Since energy conservation is a universal law, we should take into account the limitation coming from coherence in considering any quantum process.

This physical restriction raises a natural challenge in executing quantum information processing tasks, as protocols of interest typically employ quantum dynamics that necessarily do not respect the energy conservation law. 
Among those, coherent \emph{unitaries} and \emph{measurements}---which create and detect superposition between energy eigenbasis---serve as fundamental building blocks.
Their implementability with energy-conserving unitaries with the help of coherent quantum states has been investigated extensively~\cite{Wigner1952messung,Araki1960measurement,Yanase1961optimal,Ozawa2002conservation,Ozawa2002conservative,Aberg2014catalytic,Hayashi2017measurement,Tajima2018uncertainty,Tajima2020coherence,Tajima2022universal}.
However, recalling that quantum states are special form of quantum channels,  investigating the more general setting where one transforms given \emph{channels} to the desired operations is well motivated. 

The process of obtaining the desired ``pure'' resource from imperfect ones, known as \emph{resource distillation}, has been a central notion studied using the tools developed in quantum resource theories~\cite{Chitambar2019quantum,Gour2025quantum}.
Despite its recent developments, distillation of quantum channels---which is most relevant to our setting---is still poorly understood.
The understanding of channel distillation is mostly limited to several specific settings~\cite{Holevo1998capacity,Schumacher1997sending,Lloyd1997capacity,Devetak2005private,Bennett1999entanglement,Faist2019thermodynamic,Wang2019resource,Faist2021thermodynamic} and resource-theoretic settings aiming to obtain a resourceful unitary with an axiomatic choice of free processes~\cite{liu2019resourcetheoriesquantumchannels,Liu2020operational,Takagi2020application,Gour2020dynamical,Gour2021entanglement,Regula2021one-shot,Kim2021oneshot,Regula2021fundamental,Fang2022nogo,hayashi2025generalizedquantumsteinslemma,bergh2025generalizedquantumsteinslemma}, whose physical implementability has recently been put into question~\cite{Tajima2025Gibbs}.  
Therefore, the exact characterization of distilling resourceful unitaries with physically justified free processes has been missing and awaited. 
Furthermore, previous works have primarily focused on unitary distillation, and very little is known about the distillation of projective measurements---another important building block that can be considered to be another form of ``pure'' dynamical resource~\cite{Buscemi2005clean}---except for a specific setting that does not take into account physical restrictions on the available operations in the distillation process~\cite{Linden2025how}. 
In light of this, characterizing the performance of distilling coherent unitaries and measurements using processes that respect the energy conservation law would not only solve the concrete problem in this physically interesting setting but also offer a novel development of resource distillation in general.

Here, we accomplish this by characterizing the optimal scaling of the rates of channel and measurement distillation in the asymptotic regime.
We first consider channel distillation, conversions from $n$ copies of coherent non-unitary channels into $m$ copies of coherent unitaries and examine the performance of conversions.
We prove that (i) distillation is impossible if $\lim_{n\to\infty} m/\sqrt{n} > 0$, whereas (ii) one can distill almost all inputs into unitaries if $\lim_{n\to\infty} m/\sqrt{n} = 0$, providing a sharp scaling bound $m = o\pab{\sqrt{n}}$ serving as the precise condition for distillation.
Interestingly, this threshold follows the \emph{square-root} scaling law, in a stark contrast to the scaling laws observed in other settings of resource distillation with linear~\cite{Bennett1996purification,Lloyd1997capacity,Devetak2005private,Holevo1998capacity,Schumacher1997sending,Bennett1999entanglement,Devetak2005distillation,Horodecki2006quantum,Winter2016operational,Faist2019thermodynamic,Wang2019resource,Liu2020operational,wills2024constantoverheadmagicstatedistillation,hayashi2025generalizedquantumsteinslemma,Lami2025solution,Hayashi2025generalized,bergh2025generalizedquantumsteinslemma} and an arbitrary sublinear~\cite{Marvian2020coherence} scaling in $n$.
We also establish a framework for measurement distillation and evaluate the distillation rate into projective measurements.
We find that, despite the structural difference between unitaries and measurements, the necessary and sufficient condition for measurement distillation coincides with that of the unitary distillation---the scaling law with a sharp square-root threshold.
To the best of our knowledge, this is the first tight characterization of the measurement distillation under physical constraints.

\textit{\textbf{Channel manipulation by covariant operation.---}}
We consider a quantum system $S$ associated with a Hamiltonian $H_{S}$.
We define a \emph{covariant} channel (CPTP map) $\Lambda$ as a channel commuting with time translations as $\U_{t} \circ \Lambda = \Lambda \circ \U_{t}$ for all $t$, where $\U_{t}(\cdot) \coloneqq \e{-i H_{S} t} (\cdot) \e{i H_{S} t}$.
Covariant channels are those that respect energy conservation of the system; any covariant channel $\Lambda$ can be implemented as $\Lambda(\rho_{S}) = \Tr_{E}\bab{U_{SE} (\rho_{S} \otimes \sigma_{E}) U_{SE}^{\dag}}$ with an incoherent environmental state $\sigma_{E}$ and an energy-conserving unitary $U_{SE}$ such that $[U_{SE}, H_{S} \otimes I_{E} + I_{S} \otimes H_{E}] = 0$.
Since a covariant operation cannot create coherence from scratch, a channel capable of generating coherence---which we call \emph{coherent channels}---serves as a precious resource.
This perspective is naturally captured by the framework of quantum resource theories~\cite{Chitambar2019quantum,Gour2025quantum}, which formalize the quantification and manipulation of such precious objects under given physical constraints. 
Specifically, coherence over energy eigenstates is treated in the resource theory of asymmetry~\cite{Bartlett2007reference, Gour2008resource} as the case of $U(1)$ and $\mathbb{R}$ time-translation symmetry~\cite{Marvian2012symmetry}.
Remark that the coherence we consider in this study is unspeakable coherence~\cite{Marvian2016how} considering superposition of energy eigenstates of distinct energies as resources, which is distinct from speakable coherence~\cite{Baumgratz2014quantifying} that considers any superposition between orthogonal basis states as a resource.

\begin{figure}[t]
    \centering
    \includegraphics[width=\linewidth]{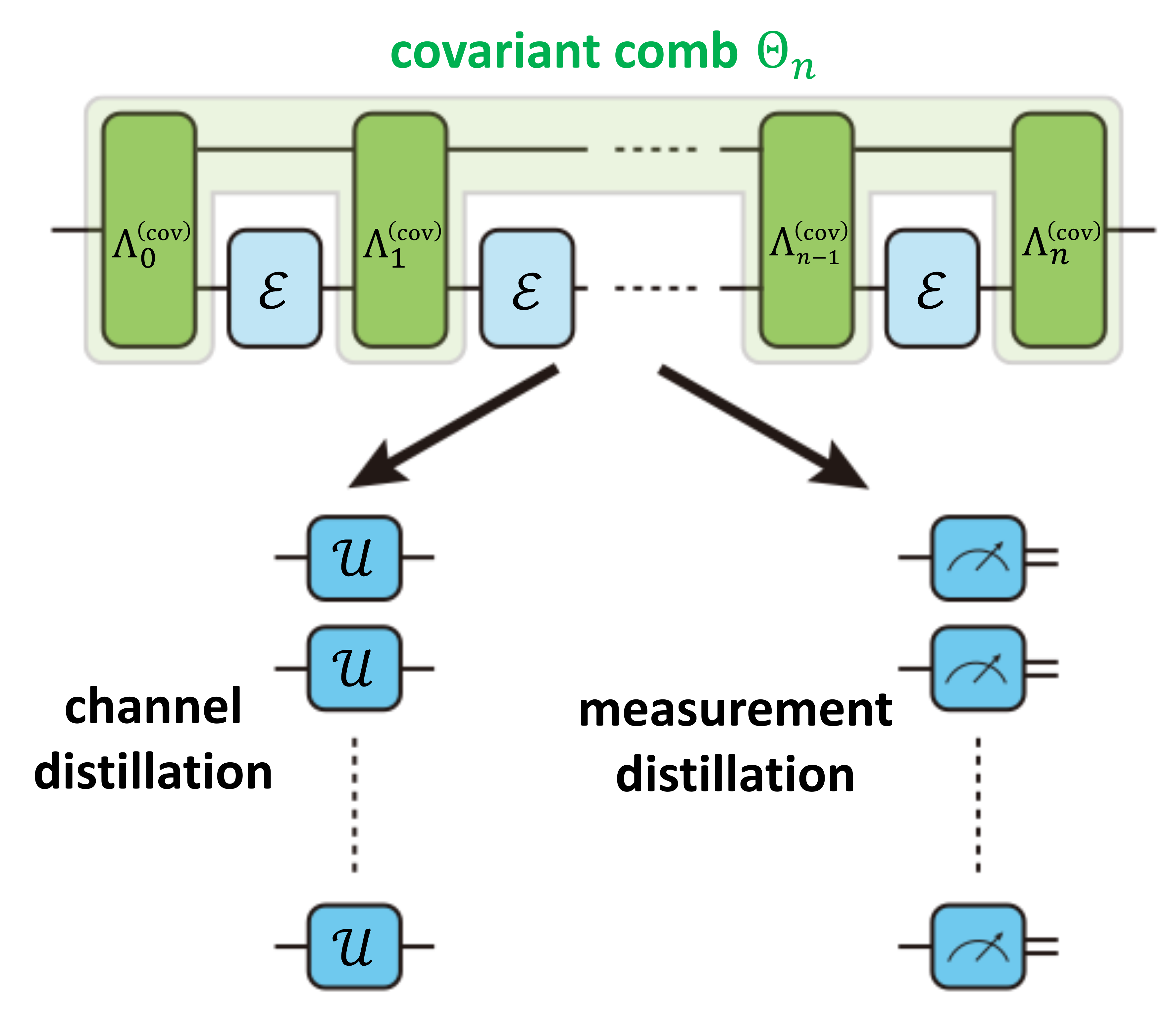}
    \caption{\textbf{Schematic of a covariant comb and asymptotic distillation tasks.}
    The covariant comb is constructed from intermediate channels $\Lambda_{i}^{(\cov)}$ that commute with time translations.
    Inserting $n$ instances of an input channel $\E$ into the covariant comb yields a target operation.
    The upper path illustrates channel distillation into a unitary channel $\U$.
    The lower path illustrates measurement distillation into a projective measurement $\M_{\{P_{k}\}_{k}}$.}
    \label{fig:1}
\end{figure}

The physical channel conversion can generally be described by quantum combs~\cite{Chiribella2008quantum,Chiribella2009theoretical}.
A quantum comb $\Theta$ hosts $n$ input channels $\E_{1}, \dots, \E_{n}$ with an ordered network of intermediate operations $\Lambda_{i}$ and quantum memory systems $R_{i}$, formulated as $\Theta(\E_{1}, \dots, \E_{n}) \coloneqq \Lambda_{n} \circ (\id_{R_{n}} \otimes \, \E_{n}) \circ \Lambda_{n-1} \circ (\id_{R_{n-1}} \otimes \, \E_{n-1}) \circ \dots \circ \Lambda_{0}$.
To respect energy conservation, we put a physical constraint on every intermediate channel $\Lambda_i$ to be a covariant channel, which we call a \emph{covariant comb} (see \cref{fig:1}).
\begin{dfn}[Covariant comb]\label{thm:main.comb}
    A quantum comb $\Theta_{\cov}$ is \emph{covariant} if all of its component channels $\Lambda_{i}^{(\cov)}$ satisfy the covariant condition:
    $\U_{t} \circ \Lambda_{i}^{(\cov)} = \Lambda_{i}^{(\cov)} \circ \U_{t}$ for all $i$.
\end{dfn}

Following Ref.~\cite{Regula2021fundamental}, we here distinguish two types of multiple channel inputs.
One is $n$ copies of channels $\E$ without imposing a specific tensor-product structure, whose conversion is described by the aforementioned quantum comb as $\Theta(\E, \dots, \E)$.
The other is $n$ copies of channels $\E$ which are used simultaneously in the channel conversion, whose conversion is expressed as $\Lambda\circ(\id_{R} \otimes \E^{\otimes n})\circ \Lambda'$.
We write these two types of inputs by $\E^{\times n}$ and $\E^{\otimes n}$, respectively.
We refer readers to \cref{sec:setup} in the Supplemental Material for more detailed descriptions about the setting.

\textit{\textbf{Channel coherent modes.---}}
Previous studies have revealed that whether a mode (an energy gap) has nonzero coherence or not puts constraints on possible manipulations under energy conservation~\cite{Marvian2014modes,Shiraishi2024arbitrary,Kondra2024coherence}.
To paraphrase this observation in the setting of asymptotic channel distillation, we extend the concepts of \emph{coherent modes}~\cite{Marvian2014modes} and the set of \emph{resonant coherent modes}~\cite{Takagi2022correlation,Shiraishi2024arbitrary} for quantum channels.
The $k$-mode ($k \in \R$) of a channel $\E$ is defined by
\begin{equation}
    \E^{(k)} \coloneqq \lim_{T\to\infty}\frac{1}{2T} \int_{-T}^{T} \odif{t} \ \e{i k t} \ \U_{t} \circ \E \circ {\U_{t}}^{\dag}. \label{eq:main.k-mode}
\end{equation}
The mode $k$ corresponds to an energy difference of two energy levels of the Choi matrix $J_{\E}$ which satisfies $\braket[3]{i}{J_{\E}}{j} \neq 0$ and $E_{i} - E_{j} = k$ (see \cref{sec:coherent modes} in the Supplemental Material).

We next define the set of resonant coherent modes $\calC(\E)$ of a channel $\E$ as the set of all linear combinations of coherent modes with integer coefficients:
\begin{equation}
    \calC(\E) \coloneqq \set{\sum_{i} n_{i} k_{i}}{n_{i} \in \Z, \ \E^{(k_{i})} \neq 0}. \label{eq:main.C}
\end{equation}
The set $\calC(\E)$ can be understood as a set of coherent modes in the asymptotic setting $\E^{\times n}$ with $n\to \infty$.
Namely, we can construct coherence on mode $\sum_{i} n_{i} k_{i}$ by using sufficiently many copies of $\E$.
Conversely, if a coherent mode in the target channel cannot be obtained as a linear combination of coherent modes of the input channel, we cannot convert infinitely many copies of the input channel even to a single target channel.

Let us explain these concepts by taking examples.
If a channel $\E$ maps as $\ket{0} \mapsto \frac{3}{5} \ket{0} + \frac{4}{5} \ket{\sqrt{2}}$ and $\ket{1} \mapsto \frac{1}{\sqrt{2}}(\ket{1}-\ket{2})$, then $\calC(\E)$ contains all composite modes $x + y\sqrt{2}$ for integers $x$ and $y$.
In contrast, if a channel $\F$ possesses only a $1$-mode, then we have $\calC(\F) = \Z$ and this conversion cannot generate $\sqrt{2}$-type resonances.
Note that what matters is only whether coherence is present or absent in a given mode, and an arbitrarily small but non-zero amount of coherence suffices for our purpose.
In fact, this existential criterion serves as one condition determining whether a given asymptotic channel conversion is implementable.

\textit{\textbf{Channel distillation into unitary channels.---}}
We first consider asymptotic unitary channel distillation $\E^{\times n} \to \U^{\otimes m_{n}}$ from a non-unitary coherent channel $\E$ to a target unitary channel $\U$.
We say that $\E^{\times n}$ is distillable to $\U^{\otimes m_{n}}$ if there exists a sequence of covariant combs $\Theta_{n}$ such that the diamond-norm~\cite{Aharonov1998quantum} error $\Vab{\Theta_{n}(\E^{\times n}) - \U^{\otimes m_{n}}}_{\diamond}$ vanishes as $n \to \infty$.

The following results establish a sharp distillation boundary obeying the square-root scaling law.
We first show the converse part, prohibiting the yield scaling with $\Omega(\sqrt{n})$.

\begin{thm}\label{thm:main.channelnogo}
    Let $\E$ be a coherent full-rank channel (i.e., its Choi matrix is full-rank) and $\U$ be a coherent unitary channel.
    If one of $\calC(\E) \nsupseteq \calC(\U)$ or $\lim_{n \to \infty} m_{n} / \sqrt{n} > 0$ holds, the asymptotic covariant transformation $\E^{\times n} \to \U^{\otimes m_{n}}$ is impossible.
\end{thm}

The main idea of the proof is to reduce the capability of the unitary distillation to the implementability of the target unitary with a coherent ancillary state. 
We then lower bound the amount of required quantum Fisher information possessed by the coherent state by extending the result in Ref.~\cite{Tajima2020coherence} and show that it needs $\Omega(m_n^2)$ copies of the coherent state to secure the necessary amount of quantum Fisher information. 
In turn, assuming the $\Omega(\sqrt{n})$ yield of coherent unitary distillation would lead to a contradiction. 
See \cref{sec:channel no-go} of the Supplemental Material for the full proof.
Note also the condition regarding the coherent modes. This reflects the natural observation that covariant combs cannot create resonant coherent modes from scratch. 

The significance of \cref{thm:main.channelnogo} is substantiated by the following result, showing that the bound in \cref{thm:main.channelnogo} is tight. In other words, any yield scaling with $o(\sqrt{n})$ is achievable.

\begin{thm}\label{thm:main.channelgo}
    Let $\E$ be a coherent non-unitary channel and $\U$ be a coherent unitary channel.
    If both $\calC(\E) \supseteq \calC(\U)$ and $\lim_{n \to \infty} m_{n} / \sqrt{n} = 0$ hold, there exists an asymptotic covariant transformation $\E^{\times n} \to \U^{\otimes m_{n}}$.
\end{thm}

We remark that the condition $\calC(\E) \supseteq \calC(\U)$ in \cref{thm:main.channelnogo,thm:main.channelgo} is satisfied for almost all channels $\E$, and this condition matters only for measure-zero sets of channels on the boundary in the space of all channels.
We prove \cref{thm:main.channelgo} in \cref{sec:channel go} of the Supplemental Material, where we provide an explicit distillation protocol. Our protocol first creates a noisy coherent state using the input channel $\E$, distills coherent states from it with an arbitrary sublinear rate by the protocol in Ref.~\cite{Marvian2020coherence}, and implements the target unitaries by using the distilled coherent states as an ancillary coherent reservoir, as described in \cref{sec:Aberg} of the Supplemental Material. 
We particularly show that the unitary implementation at the last step is successful if the number of copies of the target unitaries is no larger than the square root of the coherent ancillary states.
We also note that, since $\E^{\times n}$ contains $\E^{\otimes n}$ as a special case, \cref{thm:main.channelnogo} also prohibits $\E^{\otimes n} \to \U^{\otimes m_{n}}$ with $m_n=\Omega(\sqrt{n})$.
On the other hand, our protocol in \cref{thm:main.channelgo} realizes the transformation with tensor-product inputs, i.e., $\E^{\otimes n} \to \U^{\otimes m_{n}}$, which automatically implies the achievability of $\E^{\times n} \to \U^{\otimes m_{n}}$. This ensures that the variants of \cref{thm:main.channelnogo,thm:main.channelgo} where $\E^{\times n}$ is replaced with $\E^{\otimes n}$ also hold.

\cref{thm:main.channelnogo,thm:main.channelgo} establish matching converse and achievable bounds on the distillation rate for coherent channels, yielding a complete characterization of the transformation: the conversion is asymptotically possible if and only if $m/\sqrt{n} \to 0$, and impossible otherwise.
This stands out in the context of resource distillation, because other resource-theoretic settings typically show linear distillation rates.
The notable exception previously found was the case of coherent \emph{state} distillation, which comes with an arbitrary sublinear rate $o(n)$~\cite{Marvian2020coherence}. 
Our results find that this irregular scaling gets changed to $o(\sqrt{n})$ when lifted to unitary distillation, showcasing the further peculiarity of quantum coherence, together with other seemingly counterintuitive properties~\cite{Takagi2019skew,Takagi2022correlation,Shiraishi2024arbitrary,Kondra2024coherence}.

We also remark on the distinction between axiomatic and operational definitions of free quantum combs.
As resource distillation is the process under the given physical constraint, the available free processes should faithfully reflect this restriction. 
Nevertheless, because of the difficulty in analyzing those operationally motivated free processes, one typically chooses a larger set of free processes known as resource non-generating operations, which are axiomatically defined and mathematically more tractable.
However, such axiomatic free processes do not guarantee the presence of their physical implementation, and in fact, there has been an increasing understanding that they cannot be implemented under plausible physical settings~\cite{Bennett1999quantum,Heimendahl_2022,Tajima2025Gibbs,kwon2025nonstabilizernessmagicclassicallysimulatable}.
Therefore, although such a framework still provides valid converse bounds~\cite{Regula2021fundamental}, exact performance characterization in combination with achievable bounds does not fully reflect the physical constraints of interest. 
Departing from these previous approaches, our theorem provides a necessary and sufficient condition even though the allowed operations are defined operationally, which is another notable feature of our result.

\textit{\textbf{Measurement distillation into projective measurements.---}}
We next consider asymptotic coherent measurement distillation under energy conservation.
We describe a POVM $\{Q_{k}\}_{k}$ as the measurement channel from a quantum state to a classical state (measurement outcome) as $\M_{\{Q_{k}\}_{k}}(\rho) \coloneqq \sum_{k} \Tr(Q_{k} \rho)\ketbra{k}{k}$, where $\{\ketbra{k}{k}\}_{k}$ is a basis of a classical memory register.
In this description, the quantum state after measurement is discarded.

Measurement distillation is naturally motivated by considering the setting where one is only given access to imperfect measurements but wishes to make an ideal projective measurement.
Although there has been some resource-theoretic analysis on measurements~\cite{Takagi2019general,Guff2021resource}, the performance of measurement distillation under physical constraints has still not been characterized. 
One major reason why measurement distillation has been little studied lies in the difficulty of the analysis. 
Many techniques developed for unitary distillation cannot be readily applied because of the structural difference between unitary and measurement channels.
We overcome this difficulty by leveraging the peculiar properties specific to quantum coherence.

\begin{figure}
    \centering
    \includegraphics[width=\linewidth]{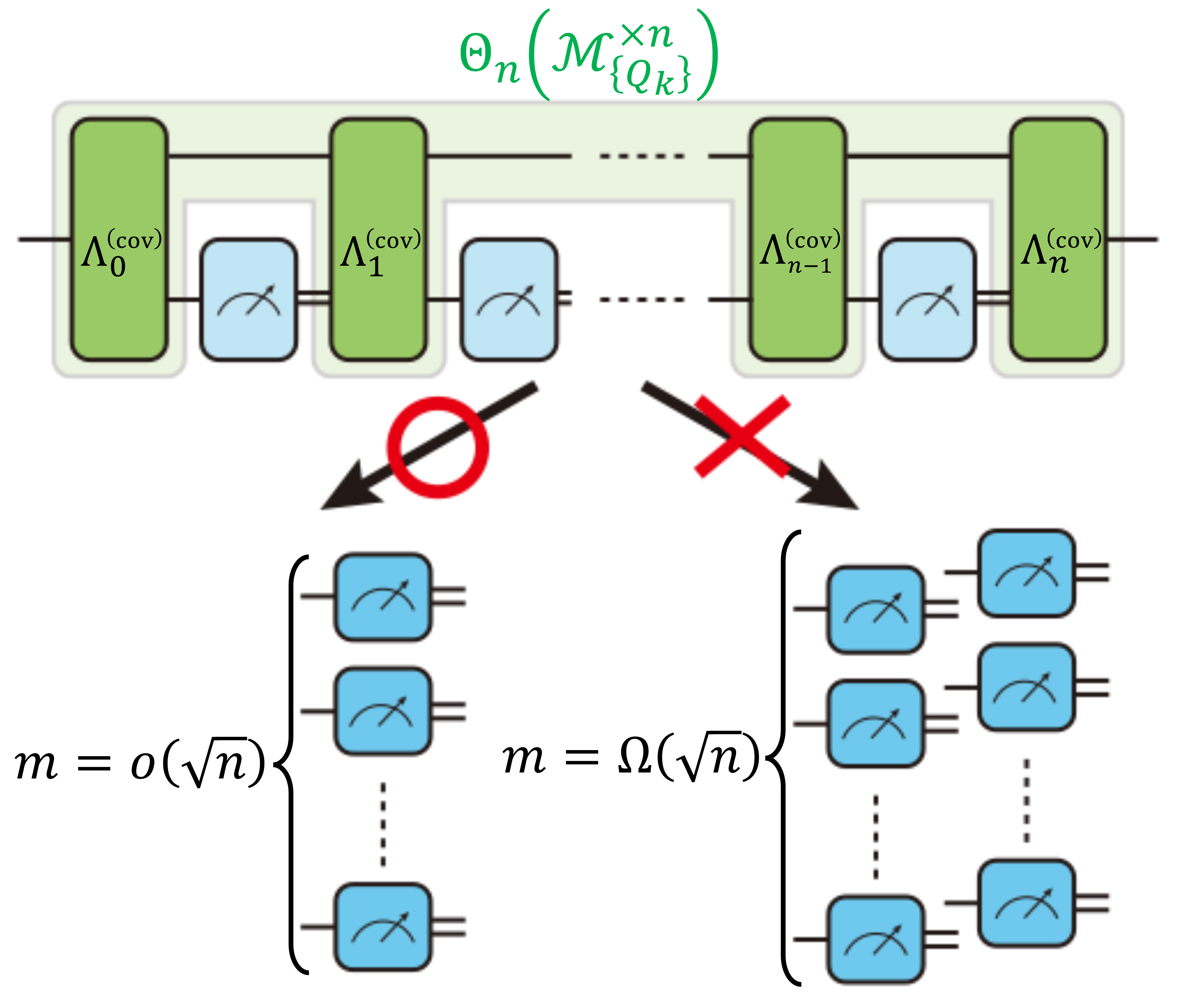}
    \caption{\textbf{Schematic of asymptotic measurement distillation and results under energy conservation.}
    While the general task converts general channels into projective measurement channels, this diagram illustrates a free comb distilling $n$ instances of a non-projective measurement into $m$ projective measurements.
    Under energy conservation, this transformation is possible if $m = o(\sqrt{n})$ and impossible if $m = \Omega(\sqrt{n})$.}
    \label{fig:2}
\end{figure}

Let us begin by proposing a general framework of asymptotic measurement transformation under a physical constraint, and we then evaluate the distillation rate to a projective measurement under energy conservation within this framework.
Our framework has already been explained partially: a measurement is formalized as a quantum-to-classical channel, and we treat measurement transformations as channel transformations.
Here, a constraint is imposed on possible quantum combs.
We in particular define the asymptotic measurement distillation as the conversion of non-projective POVM (positive operator valued measure) channels into projective measurement channels using free quantum combs (\cref{fig:2}).

In our framework, we consider a projective measurement that cannot be directly implemented by a free comb as the target resource to distill, which is justified by considering that they underlie many quantum information processing tasks. 
Furthermore, the projective, rank-1 projectors have been shown to have an advantage over other measurements under a pre- and post-processing setting~\cite{Buscemi2005clean}, which supports our choice of target measurement channels.

We investigate measurement distillation under the energy-conservation law, i.e., using covariant combs.
We remark that the statements presented below do not restrict the initial object to a non-projective POVM channel; rather, our results can be extended to any quantum channel that is not a projective measurement channel.
We first show the converse bound, showing that---similarly to the case of unitary distillation---the yield scaling as $\Omega(\sqrt{n})$ cannot be achieved.
\begin{thm}\label{thm:main.measurementnogo}
    Let $\E$ be a full-rank channel (i.e., its Choi matrix is full-rank) and $\M_{\{P_{k}\}_{k}}$ be a projective measurement channel whose output system is equipped with the trivial Hamiltonian $H = I$.
    If $\calC(\E) \nsupseteq \calC\pab{\M_{\{P_{k}\}_{k}}}$ or $\lim_{n \to \infty} m_{n} / \sqrt{n} > 0$, the asymptotic covariant transformation $\E^{\times n} \to \M_{\{P_{k}\}_{k}}^{\otimes m_{n}}$ is impossible.
\end{thm}

We stress that, despite the similarity to the case of unitary distillation, this result cannot be obtained as a consequence of \cref{thm:main.channelnogo} because, besides the natural implementation by a coherent unitary followed by an incoherent measurement, there can be many other implementations of the coherent projective measurement as a quantum channel. 
In fact, we prove \cref{thm:main.measurementnogo} by a different technique based on the cost analysis of measurement implementation with the help of an ancillary coherent state, where we improve the result in Ref.~\cite{Tajima2022universal} to show our claim. 
The full proof is given in \cref{sec:measurement no-go} of the Supplemental Material.

The following result shows that the above converse bound is tight.

\begin{thm}\label{thm:main.measurementgo}
    Let $\E$ be a quantum channel which is not a projective measurement channel, and $\M_{\{P_{k}\}_{k}}$ be a projective measurement channel.
    If $\calC(\E) \supseteq \calC\pab{\M_{\{P_{k}\}_{k}}}$ and $\lim_{n \to \infty} m_{n} / \sqrt{n} = 0$, there exists an asymptotic covariant transformations of $\E^{\times n} \to \M_{\{P_{k}\}_{k}}^{\otimes m_{n}}$.
\end{thm}
We prove this by providing an explicit protocol that implements a coherent unitary and then makes an incoherent measurement. 
Although the argument is similar to the one for \cref{thm:main.channelgo}, extra care is needed to precisely characterize the condition on resonant coherent modes, where one needs to choose the ``least coherent'' unitary to realize the implementation of the projective measurements with non-rank-1 projectors.
The full proof can be found in \cref{sec:measurement go} of the Supplemental Material.

Remarkably, \cref{thm:main.measurementnogo,thm:main.measurementgo} provide the sharp square-root rate threshold, being identical to the case of unitary distillation despite the difference in the structure of the target resource.

\textit{\textbf{Conclusions.---}}
We derived the optimal asymptotic distillation rates of coherent unitaries and measurements under the constraint of energy conservation.
Our results reveal a common square-root scaling law governing the distillation of both types of resources. 
This square-root scaling represents a qualitatively new conversion rate that, to our knowledge, has not been reported in other resource-theoretic settings.
We also introduced a rigorous framework for asymptotic measurement distillation and showed that measurements obey the same square-root scaling. 

Our results raise several interesting open problems. 
First, we treated only the asymptotic channel distillation from non-unitary to unitary, and thus the transformation from unitary to unitary and dilution from unitary to non-unitary under energy conservation have been left as open problems.
Another important question is whether the agreement of the channel distillation rate and the measurement distillation rate persists in other resource theories.

Many of the previous studies on channel resource theories aimed at general results, resulting in relatively weak bounds and potentially overlooking the possibility that other resource theories also admit scaling laws stricter than linear.
This elucidates the importance of the investigation of channels in specific resource theories, which may discover other examples showing sublinear transformation rates and would provide more fine-grained insights into the landscape of dynamical resource transformation.

\textit{\textbf{Acknowledgments.---}}
We thank Mizuki Sanatani, Shun Umekawa, Koki Ono, and Hiroyasu Tajima for fruitful discussions.
N.S.\ is supported by JST ERATO Grant Number JPMJER2302, Japan.
R.T.\ is supported by JSPS KAKENHI Grant Number JP23K19028, JP24K16975, 
JP24H00943,
JP25K00924, JP26H02015, the Japan Science and Technology Agency (JST) CREST Grant No.\ JPMJCR23I3, NEXUS Grant Number JPMJNX26C2, RIKEN iTHEMS, RIKEN Pioneering Project `Mathematical foundation of quantum information' (PI Yasuyuki Kawahigashi)

\let\oldaddcontentsline\addcontentsline
\renewcommand{\addcontentsline}[3]{}
\bibliography{myref}
\let\addcontentsline\oldaddcontentsline

\clearpage
\widetext
\appendix

\setcounter{figure}{0}
\renewcommand{\thefigure}{S.\arabic{figure}}
\renewcommand{\thesubsection}{\thesection.\arabic{subsection}}
\renewcommand{\thesubsubsection}{\thesubsection.\alph{subsubsection}}
\setcounter{page}{1}
\numberwithin{equation}{section}

\begin{center}
{\large \bf Supplemental Material\\  \vspace{0.2cm} ``Asymptotic distillation of channels and measurements with quantum coherence''}\\
\vspace*{0.5cm}
Hiroaki Shimeno, Naoto Shiraishi, and Ryuji Takagi  \\
\vspace*{0.1cm}
{\it Department of Basic Science, The University of Tokyo} 
\end{center}

\setcounter{tocdepth}{3}
\setcounter{secnumdepth}{3}
\tableofcontents

\newpage
\section{General setups}\label{sec:setup}
\subsection{Notations}
In this paper, capital letters $A, B, \dots$ denote both physical systems and their corresponding Hilbert spaces.
We adopt the convention that unprimed letters ($A, B, \dots$) denote the input and output systems of the input channel, while primed letters ($A', B', \dots$) denote those of the output channel. 
For a quantum channel $\Lambda$, we denote its (unnormalized) Choi matrix by $J_{\Lambda}$ and its normalized Choi matrix (Choi state) by $\widetilde{J}_{\Lambda}$; we also denote the unnormalized maximally entangled state by $\Omega$ and the normalized one by $\Phi$.

We summarize the notations used in this paper as follows.

\begin{table}[htbp]
    \centering
    \caption{List of symbols}
    \begin{tabular}{|c|l|}
        \hline
        $A, B, \dots$ & Both physical systems and their corresponding Hilbert spaces for input channels \\ \hline
        $A', B', \dots$ & Both physical systems and their corresponding Hilbert spaces for output channels \\ \hline
        $C, C'$ & Both classical register systems and their corresponding Hilbert spaces \\ \hline
        $\L(A,B)$ & The set of all linear operators from $A$ to $B$ \\ \hline
        $\L(A)$ & The set of all linear operators from $A$ to itself \\ \hline
        $\L(A \to B)$ & The set of all linear operators from $\L(A)$ to $\L(B)$ \\ \hline
        $\L((A \to B) \to (A' \to B'))$ & The set of all linear operators from $\L(A \to B)$ to $\L(A' \to B')$ \\ \hline
        $\L(\{A_{i} \to B_{i}\}_{i=1}^{n} \to (A' \to B'))$ & The set of all multi-linear operators from $\L(A_{1} \to B_{1}) \times \dots \times \L(A_{n} \to B_{n})$ to $\L(A' \to B')$ \\ \hline
        $\E, \F, \dots$ & A quantum channel \\ \hline
        $\U, \V$ & A unitary channel \\ \hline
        $U_{t}, \U_{t}$ & A time-translation operator and channel: $\U_{t}(\rho) \coloneqq U_{t} \, \rho \, U_{t}^{\dag} = \e{-iHt} \, \rho \, \e{iHt}$ \\ \hline
        $\E^{\times n}$ & $n$ uses of channel $\E$ without imposing a tensor-product structure \\ \hline
        $\{Q_{k}\}_{k}$ & A POVM (positive operator valued measure) \\ \hline
        $\M_{\{Q_{k}\}_{k}}$ & A measurement channel: $\M_{\{Q_{k}\}_{k}}(\rho) \coloneqq \sum_{k} \Tr(Q_{k} \rho) \ketbra{k}{k}$ \\ \hline
        $\Lambda_{\cov}$ & A covariant channel \\ \hline
        $\Theta_{\cov}$ & A covariant comb \\ \hline
        $\Vab{\cdot}_{\diamond}$ & A diamond norm: $\Vab{\Lambda}_{\diamond} \coloneqq \sup_{R,\, \Vab{X_{AR}}_{1}=1} \Vab{(\Lambda \otimes \id_{R})(X_{AR})}_{1}$ \\ \hline
        $\freeF_{\sym}$ & The set of symmetric states \\ \hline
        $\freeO_{\cov}$ & The set of covariant channels \\ \hline
        $\freeS_{\cov}$ & The set of covariant combs \\ \hline
        $\F_{\rho}(H)$ & The SLD quantum Fisher information \\ \hline
        $\rho^{(k)}$ & The $k$-mode of a state $\rho$ \\ \hline
        $\E^{(k)}$ & The $k$-mode of a channel $\E$ \\ \hline
        $\D(\rho)$ & The modes of asymmetry of a state $\rho$ \\ \hline
        $\D(\E)$ & The modes of asymmetry of a channel $\E$ \\ \hline
        $\calC(\rho)$ & The set of resonant coherent modes of a state $\rho$ \\ \hline
        $\calC(\E)$ & The set of resonant coherent modes of a channel $\E$ \\ \hline
        $J_{\E}$ & The unnormalized Choi state of a channel $\E$\\ \hline
        $\widetilde{J}_{\E}$ & The normalized Choi state of a channel $\E$\\ \hline
        $\Omega$ & The unnormalized maximally entangled state: $\ket{\Omega}_{AA} \coloneqq \sum_{i} \ket{i}_{A} \otimes \ket{i}_{A}$ \\ \hline
        $\Phi$ & The normalized maximally entangled state: $\ket{\Phi}_{AA} \coloneqq \ket{\Omega}_{AA} / \sqrt{d_{A}}$ \\ \hline
        $\Delta(X)$ & The difference between the maximum and minimum eigenvalues of $X$ \\ \hline
        $\mathcal{A}_{H}(U)$ & The degree of non-commutativity between $U$ and the conserved quantity $H$ \\ \hline
    \end{tabular}
    \label{tab:list_of_sysbols}
\end{table}

\subsection{Diamond norm}
In this paper, we measure channel errors by the diamond norm~\cite{Aharonov1998quantum}, which quantifies a worst-case output trace norm over all input operators, including possible correlations with an ancilla.
Detailed properties of the diamond norm are seen in, e.g., the textbook by \textcite[Sec.~3.3]{Kitaev1997quantum}.

\begin{definition}{Diamond norm}{}
For a linear map $\Lambda \in \L(A \to B)$, its diamond norm is defined by
\begin{equation}
    \Vab{\Lambda}_{\diamond} \coloneqq \sup_{R: \dim R < \infty} \sup_{\substack{X_{AR} \in \L(AR) \\ \Vab{X_{AR}}_{1} = 1}} \Vab{(\Lambda \otimes \id_{R})(X_{AR})}_{1}.
\end{equation}
\end{definition}

Remark that $X_{AR}$ runs over all possible linear operators on $AR$ with $\Vab{X_{AR}}_{1} = 1$, not restricted to density matrices.
Using the diamond norm, we measure the distance between two quantum channels $\Lambda, \, \Upsilon \in \L(A \to B)$ by $\Vab{\Lambda - \Upsilon}_{\diamond}.$
Some references use the normalized convention $\frac{1}{2}\Vab{\Lambda-\Upsilon}_{\diamond}$ to match the trace-distance normalization.
In this paper, we use the unnormalized form without the factor $\frac{1}{2}$.

To compute the diamond norm, we need to take the maximization over all possible reference systems $R$, which appears intractable.
Fortunately, the following reduction theorem allows us to restrict the maximization to a much smaller set.
Its proof is presented in, e.g., \textcite[Prop.~3.9]{Kitaev1997quantum} and \textcite[Thm.~3.53]{Watrous2018theory}.

\begin{proposition}{}{setup.diamond.operator}
Let $\Lambda \in \L(A \to B)$.
Then the ancillary system in the definition of the diamond norm may be chosen to be isomorphic to $A$.
In addition, the supremum is attained by an operator of the form $X_{AA} = \ketbra{u}{v}$.
Namely, the diamond norm is given by
\begin{equation}
    \Vab{\Lambda}_{\diamond} = \max_{\substack{\ket{u}, \ket{v} \in A \otimes A \\ \vab{\ket{u}} = \vab{\ket{v}} = 1}} \Vab{(\Lambda \otimes \id_{A})(\ketbra{u}{v})}_{1},
\end{equation}
where the second $A$ denotes an ancillary system isomorphic to the input system.

If $\Lambda$ is Hermitian preserving (i.e., $X = X^{\dag} \implies \Lambda(X) = \Lambda(X)^{\dag}$), one can further take $u = v$, i.e., $X_{AA} = \ketbra{v}{v}$:
\begin{equation}
    \Vab{\Lambda}_{\diamond} = \max_{\substack{\ket{u}\in A\otimes A\\ \vab{\ket{u}}=1}} \Vab{(\Lambda\otimes\id_A)(\ketbra{u}{u})}_{1}.
\end{equation}
\end{proposition}

Since the difference of two channels is Hermitian preserving, the distance $\Vab{\Lambda - \Upsilon}_{\diamond}$ of two channels $\Lambda$ and $\Upsilon$ can be optimized over pure states with $R \simeq A$.

\subsection{Quantum super-operation}

While quantum channels are treated as maps that transform quantum states, in several problems, the natural objects of study are the \emph{channels themselves}, as seen in tasks such as adaptive channel discrimination \cite{Harrow2010adaptive}, communication via the quantum switch \cite{Ebler2018enhanced}, quantum learning of unitaries \cite{Bisio2010optimal}, and benchmarking and characterization of quantum memories and temporal correlations \cite{Pollock2018nonmarkovian}.
To treat channels as dynamical objects, we must employ higher-order transformations of quantum channels, called \emph{quantum super-operations}, that describe the process of transforming one quantum channel into another.
In this subsection, we briefly review the formalism of super-operations, covering both 1-slot transformations (\emph{superchannels}) and their $n$-slot generalizations (especially \emph{quantum combs}), alongside a structural classification of these processes.
More detailed mathematical treatments of quantum super-operations can be found in a recent review \cite{Taranto2025higherorder}.

To describe a physical process transforming a single quantum channel into another, we first introduce the concept of a superchannel \cite{Chiribella2008quantum,Chiribella2008transforming}.
Let $A$ and $B$ be the input and output systems of the input channel, respectively, and let $A'$ and $B'$ be the input and output systems of the output channel.
Here, the set of linear maps from $\L(A \to B)$ to $\L(A' \to B')$ is denoted by $\L((A \to B) \to (A' \to B'))$.

\begin{definition}{Superchannel (\textcite{Chiribella2008quantum,Chiribella2008transforming})}{}
    A map $\Theta \in \L((A \to B) \to (A' \to B'))$ is a (deterministic) superchannel if, for any ancillary system $R$ and any input CPTP map $\E_{AR \to BR} \in \L(AR \to BR)$, the output $(\id_{R \to R} \otimes \Theta) (\E_{AR \to BR}) \in \L(A'R \to B'R)$ is a CPTP map, where $\id_{R \to R}$ is the identity superchannel.
\end{definition}

Since quantum channels are characterized as CPTP maps, superchannels admit an equivalent characterization as completely CP-preserving and TP-preserving linear maps~\cite{Chiribella2008transforming,Gour2019comparison}.
Precisely, we have an equivalent circuit implementation of a superchannel in terms of pre-processing and post-processing channels.
Its proof is provided in \textcite[Thm.~1]{Chiribella2008transforming}.

\begin{proposition}{Implementation of superchannels}{superchannel.Stinespring}
    A map $\Theta \in \L((A \to B) \to (A' \to B'))$ is a superchannel if and only if there exist a finite-dimensional memory system $R$ and quantum channels $\Lambda_{\text{pre}} \in \L(A' \to RA)$ and $\Lambda_{\text{post}} \in \L(RB \to B')$ such that, for every linear map $\E \in \L(A \to B)$,
    \begin{equation}
        \Theta(\E) = \Lambda_{\text{post}} \circ (\id_{R} \otimes \E) \circ \Lambda_{\text{pre}}.
    \end{equation}
    We have an alternative expression with the Stinespring dilation, where there exist isometric channels $\V \in \L(A' \to RA)$ and $\W \in \L(RB \to B'R')$ for some ancillary system $R'$, such that
    \begin{equation}
        \Theta(\E) = \Tr_{R'}\bab{\W \circ (\id_{R} \otimes \E) \circ \V}.
    \end{equation}
\end{proposition}

\begin{figure}[htbp]
    \centering
    \includegraphics[width=0.3\linewidth]{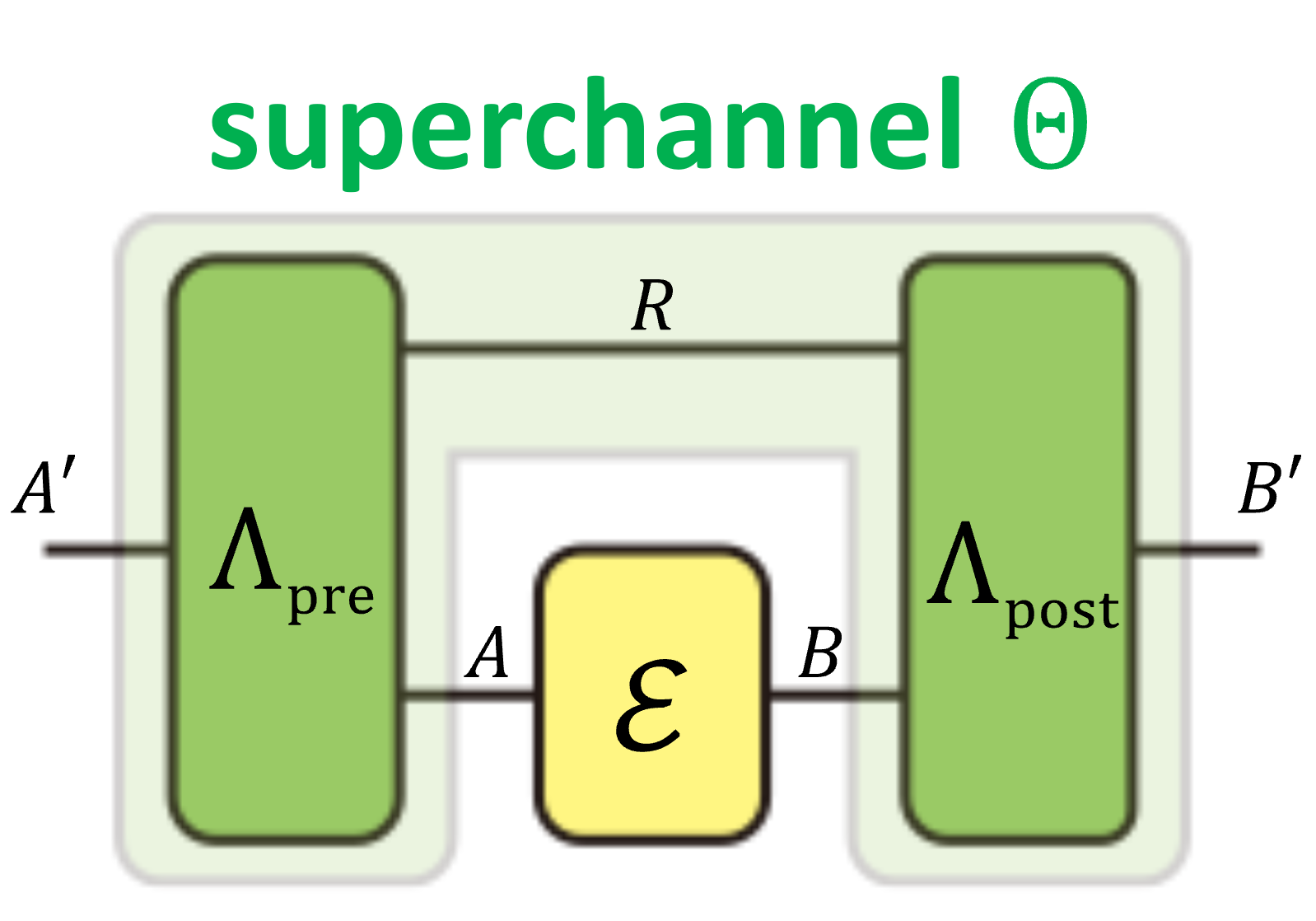}
    \caption{\textbf{Implementation of a deterministic superchannel $\Theta$ acting on an input channel $\E$.}
    The implementation of a superchannel with a pre-processing channel $\Lambda_{\text{pre}}$ and a post-processing channel $\Lambda_{\text{post}}$ connected to a quantum memory system $R$, as formulated in \cref{thm:superchannel.Stinespring}.}
    \label{fig:Realization_of_superchannel}
\end{figure}

We now extend the concept of a (1-slot) superchannel to super-operations with $n$ slots.
In particular, we focus on {\it quantum combs}.
Here, we denote by $\L(\{A_{i} \to B_{i}\}_{i=1}^{n} \to (A' \to B'))$ the set of linear super-operations from $n$ linear maps $\E_{i} \in \L(A_{i} \to B_{i})$ to a linear map in $\L(A' \to B')$.

\begin{figure}[htbp]
    \centering
    \includegraphics[width=0.6\linewidth]{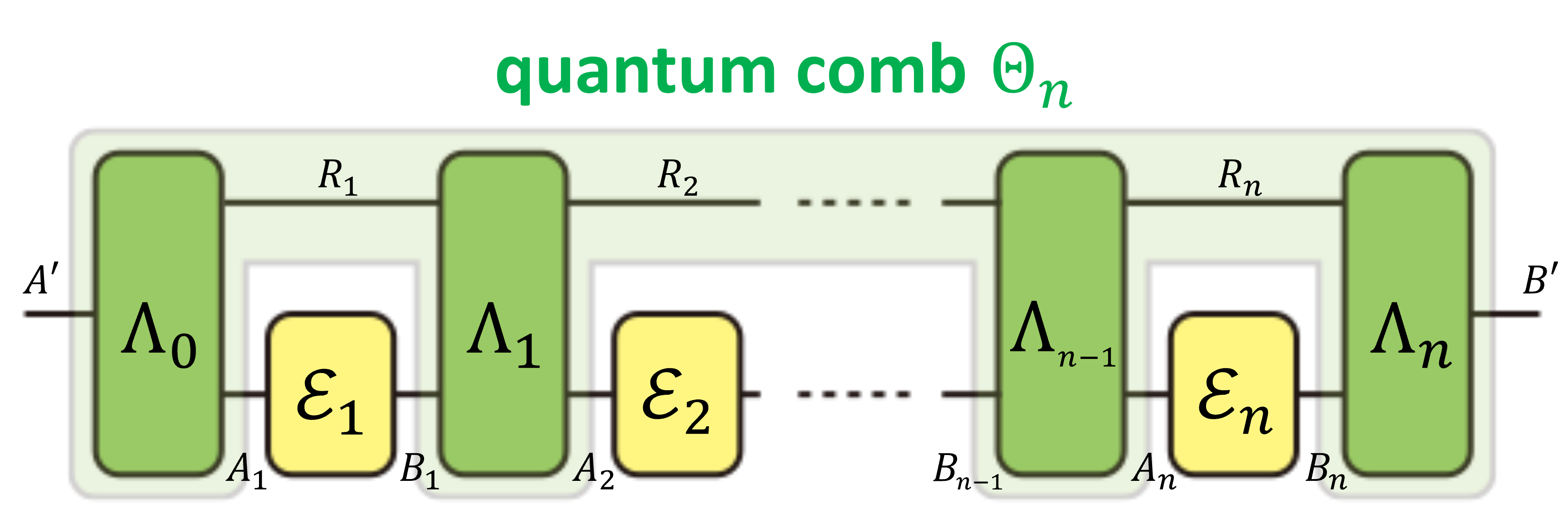}
    \caption{\textbf{Implementation of an $n$-slot quantum comb $\Theta_{n}$.} The process consists of a sequence of channels $\{\Lambda_{i}\}_{i=0}^{n}$ connected via auxiliary systems $\{R_{i}\}_{i}$, where the input channels $\{\E_{i}\}_{i=1}^{n}$ are inserted into the slots between each transformation.}
    \label{fig:Realization_of_quantum_comb}
\end{figure}

\begin{definition}{$n$-slot quantum comb (\textcite{Chiribella2008quantum})}{superchannel.comb}
    We construct an ($n$-slot) quantum comb $\Theta_{n} \in \L(\{A_{i} \to B_{i}\}_{i=1}^{n} \to (A' \to B'))$ for a sequence of linear maps $\E_{i} \in \L(A_{i} \to B_{i})$ in the following manner: 
    We employ systems $\{R_{i}\}_{i = 1}^{n}$ with finite-dimensional Hilbert spaces and $n+1$ quantum channels $\Lambda_{0} \in \L(A' \to A_{1}R_{1})$, $\Lambda_{i} \in \L(B_{i}R_{i} \to A_{i + 1}R_{i + 1}) \ (i = 1, \dots, n - 1)$, and $\Lambda_{n} \in \L(B_{n}R_{n} \to B')$.
    The quantum comb is constructed as (see \cref{fig:Realization_of_quantum_comb})
    \begin{equation}
        \Theta_{n}(\E_{1}, \dots, \E_{n}) = \Lambda_{n} \circ (\id_{R_{n}} \otimes , \E_{n}) \circ \Lambda_{n-1} \circ (\id_{R_{n-1}} \otimes , \E_{n-1}) \circ \dots \circ \Lambda_{0}.
    \end{equation}
    
    When all input linear maps to the quantum comb are the same $\E$, we denote it as $\Theta(\E^{\times n}) \coloneqq \Theta(\underbrace{\E,\dots,\E}_{n})$.
\end{definition}

We note that super-operations can be classified according to the causal structure allowed among the input channel uses.
We here exhibit three representative classes: parallel strategies, adaptive strategies (quantum combs), and general strategies, including those with indefinite causal order.

\begin{definition}{Classification of Super-operations}{}
    Let $\Theta_{n}$ be a multi-slot super-operation acting on $n$ channels.
    \begin{enumerate}
        \item \textbf{Parallel strategies} \cite{Chiribella2008transforming}: $\Theta_{n}$ is parallel if all input channels are applied simultaneously or independently, and signaling between different slots is not allowed.
        That is, there exists a superchannel $\Theta'$ such that it can be written as:
        \begin{equation}
            \Theta_{n}^{\text{parallel}}(\E_{1}, \dots, \E_{n}) \coloneqq \Theta'(\E_{1} \otimes \dots \otimes \E_{n}).
        \end{equation}
        \item \textbf{Adaptive strategies} \cite{Chiribella2008quantum}: $\Theta_{n}$ is adaptive if it satisfies \cref{thm:superchannel.comb}, meaning it is a quantum comb.
        \item \textbf{General strategies} \cite{Oreshkov2012quantum}: $\Theta_{n}$ is a general super-operation involving an indefinite causal order if it maps any sequence of quantum channels to a valid probability distribution, even in the absence of a global causal order.
    \end{enumerate}
\end{definition}

In this work, we consider super-operations within the framework of definite causal order, namely superchannels and quantum combs.

\subsection{Channel resource theory of asymmetry}\lb{setup.CRTA.remark}

Quantum resource theory is a framework for characterizing which transformations can or cannot be implemented under given constraints, and for quantifying the resourcefulness of states and channels.
Its importance is illustrated by concrete resource theories, such as entanglement as a resource for nonclassical communication \cite{Bennett1996mixedstate,Horodecki2009quantum}, magic as a resource for universal fault-tolerant computation \cite{Bravyi2005universal,Veitch2014resource}, and asymmetry, also known as unspeakable coherence \cite{Gour2008resource,Bartlett2007reference,Marvian2012symmetry}.
For broader perspectives on resource-theoretic frameworks, see reviews \cite{Chitambar2019quantum} and recent overviews \cite{Gour2025quantum} for further details.

At the level of general structure, a state resource theory is specified by a pair $(\freeF,\freeO)$, where $\freeF$ is the set of free states which we freely use without any cost and $\freeO$ is the set of free operations.
The minimal consistency condition is that free operations map free states to free states.
In a channel resource theory, one further needs to employ free super-operations, and a channel resource theory is specified by a triple $(\freeF,\freeO,\freeS)$; free states, free operations, and free super-operations.

Throughout this paper, we examine the channel resource theory of asymmetry, which is defined by a triple $(\freeF,\freeO,\freeS)$ as follows.

\begin{definition}{Channel resource theory of asymmetry for $\R$ group}{def.RT.asymmetry}
    The channel resource theory of asymmetry  for $\R$ group is the triple $(\freeF_{\sym}, \freeO_{\cov}, \freeS_{\cov})$ specified by:
    \begin{enumerate}
        \item \textbf{Symmetric states}: A state $\rho_{\sym} \in \L(S)$ is a symmetric state on $S$ if
        \begin{equation}
            \forall t \in \R,\quad \U_{t}(\rho_{\sym}) = \rho_{\sym},
        \end{equation}
        where $\U_{t}(\cdot) \coloneqq \e{-iHt} (\cdot) \e{iHt}$ is the time translation channel and $H \in \L(S)$ is the Hamiltonian.
        We denote the set of symmetric states on $S$ by $\freeF_{\sym}(S)$ and its union over all possible systems by $\freeF_{\sym} = \bigsqcup_{S} \freeF_{\sym}(S)$, which we take as the set of free states.
        \item \textbf{Covariant operations}: A channel $\Lambda_{\cov} \in \L(A \to B)$ is covariant if
        \begin{equation}
            \forall t \in \R,\quad \Lambda_{\cov} \circ \U_{t}^{A} = \U_{t}^{B} \circ \Lambda_{\cov},
        \end{equation}
        where $\U_{t}^{X}$ is the time translation channel of system $X$.
        We denote the set of covariant channels from $A$ to $B$ by $\freeO_{\cov}(A \to B)$, and its union over all possible systems by $\freeO_{\cov} = \bigsqcup_{A,B} \freeO_{\cov}(A \to B)$, which we take as the set of free operations.
        \item \textbf{Covariant combs}: An $n$-slot comb $\Theta_{n,\cov} \in \L(\{A_i \to B_i\}_{i=1}^{n} \to (A' \to B'))$ is covariant if it admits an implementation whose component channels are all covariant. Namely, there exist memory systems $R_1,\ldots,R_n$ and covariant channels $\Bab{\Lambda_{i}^{(\cov)}}_{i = 0}^{n}$ from $B_iR_i$ to $A_{i+1}R_{i+1}$
        such that
        \begin{gather}
            \Theta_{n,\cov}(\E_{1}, \ldots, \E_{n}) = \Lambda_{n}^{(\cov)} \circ (\id_{R_{n}} \otimes \E_{n}) \circ \Lambda_{n-1}^{(\cov)} \circ (\id_{R_{n-1}} \otimes \E_{n-1}) \circ \cdots \circ \Lambda_{0}^{(\cov)},            
        \end{gather}
        where we identify $B_0R_0=A'$ and $A_{n+1}R_{n+1}=B'$.
          We denote the set of covariant combs from $\{A_{i} \to B_{i}\}_{i = 1}^{n}$ to $A' \to B'$ by $\freeS_{\cov}(\{A_i \to B_i\}_{i=1}^{n} \to (A' \to B'))$, and its union over all possible systems by $\freeS_{\cov} = \bigsqcup_{n} \bigsqcup_{\{A_i, B_i\}_{i=1}^{n}, A', B'} \freeS_{\cov}(\{A_i \to B_i\}_{i=1}^{n} \to (A' \to B'))$, which we take as the set of free super-operations.
    \end{enumerate}
\end{definition}

We here briefly explain the difference between $U(1)$ and $\R$ time-translation symmetries.
We write the Hamiltonian as $H = \sum_{a} E_{a} \ketbra{E_{a}}{E_{a}}$ and the time translation operator as $U_{t} = \e{-i H t}$.

The set of operators $\{ \U_{t}\}$ with $t \in \R$ forms a group, which serves as the symmetry imposed on this system.
In the most general setting, this group is $\R$, which is a non-compact group.
In this case, we do not have a finite period in time $t$.
On the other hand, when all relevant energy gaps are commensurate, i.e., when the spectrum can be written on an affine lattice
\begin{equation}
    E_{n} = n E + E_{0} \qquad (n \in \Z),
\end{equation}
there exists a finite period $\tau = 2\pi/E$ and $\U_{t + \tau} = \U_{t}$, and in this case the group formed by $\{ \U_{t}\}$ is $U(1)$.
If incommensurate gaps are present, such a finite $\tau$ does not exist, and the appropriate symmetry remains $\R$.

In this paper, we formulate results for the case with $\R$; the $U(1)$ case is recovered when the above commensurate condition holds.

\bigskip

For quantum channels, \textcite[Thm.~1]{Marvian2020coherence} proved the equivalence among covariance, covariant Stinespring realizability, and completely resource non-generation for asymmetry.
Based on the equivalence observed for channels, we now formulate the corresponding super-operation-level conjecture.

\begin{conjecture}{Conjecture of the equivalence of covariant super-operations}{}
    Let $\Theta$ be a super-operation.
    The following three classes are conjectured to be equivalent:
    \begin{enumerate}
        \item covariant Stinespring realizability (our definition of the free comb):
        \begin{gather}
            \Theta_{n}(\E_{1}, \ldots, \E_{n}) = \Lambda_{n}^{(\cov)} \circ (\id_{R_{n}} \otimes \E_{n}) \circ \Lambda_{n-1}^{(\cov)} \circ (\id_{R_{n-1}} \otimes \E_{n-1}) \circ \cdots \circ \Lambda_{0}^{(\cov)}, \\
            \forall i, \ \forall t \in \R, \quad \Lambda_{i}^{(\cov)}\circ \U_{t}^{B_{i}R_{i}} = \U_{t}^{A_{i+1}R_{i+1}} \circ \Lambda_{i}^{(\cov)}.
        \end{gather}
        \item covariance:
        \begin{equation}
            \forall t \in \R, \quad \Theta_{n}\pab{\U_{t} \circ \E_{1} \circ \U_{t}^{\dag}, \ldots, \U_{t} \circ \E_{n} \circ \U_{t}^{\dag}} = \U_{t} \circ \Theta_{n}(\E_{1}, \ldots, \E_{n}) \circ \U_{t}^{\dag},
        \end{equation}
        \item completely resource non-generating:
        \begin{equation}
            \forall R,\ \forall \Lambda_{\cov} \in \freeO_{\cov}(AR \to BR), \quad (\Theta \otimes \id_{R \to R})(\Lambda_{\cov}) \in \freeO_{\cov},
        \end{equation}
    \end{enumerate}
\end{conjecture}

\vskip\baselineskip

To quantify asymmetry in a way that is directly useful for conversion bounds, we introduce the (SLD) quantum Fisher information.
In particular, the quantum Fisher information gives a standard asymmetry monotone for one-parameter symmetry groups and has a key additive structure.

\begin{definition}{Quantum Fisher information}{}
    Let $X \in \L(\H)$ be Hermitian and $\rho = \sum_{i} p_{i} \ketbra{i}{i} \in \L(\H)$ be a spectral decomposition of a quantum state $\rho$.
    The (SLD) quantum Fisher information is
    \begin{equation}
        \F_{\rho}(X) \coloneqq 2 \sum_{i,j} \frac{(p_{i} - p_{j})^{2}}{p_{i} + p_{j}} \vab{\braket[3]{i}{X}{j}}^{2}.
    \end{equation}
\end{definition}

Its key properties are the tensor-product additivity:
\begin{equation}
    \F_{\rho \otimes \sigma}(X \otimes I + I \otimes Y) = \F_{\rho}(X) + \F_{\sigma}(Y), \label{eq:RT.RTA.QFI.additivity}
\end{equation}
and the monotonicity under covariant channels:
\begin{equation}
    \F_{\Lambda_{\cov}(\rho)}(Y) \leq \F_{\rho}(X).
\end{equation}

\newpage
\section{Coherent modes}\label{sec:coherent modes}

To state our results, we introduce coherent modes for states and channels.
This mode decomposition is based on the fact that a coherence between two energy levels is labeled by the corresponding energy difference, which determines how this coherence transforms under time translation.
When we treat quantum states, we build on the mode formalism of Refs.~\cite{Marvian2014modes,Takagi2022correlation,Shiraishi2024arbitrary}, and then formulate the analogous structure for quantum channels.

Let $H = \sum_{a} E_{a} \ketbra{E_{a}}{E_{a}}$ be the Hamiltonian and expand a quantum state in the energy basis.
Here, $U_{t} \coloneqq \e{-i H t}$ denotes the time-translation unitary generated by $H$.
The action of $U_{t}$ transforms an off-diagonal term $\braket[3]{E_a}{\rho}{E_b}$ as
\begin{equation}
    \braket[3]{E_a}{U_{t} \rho U_{t}^{\dag}}{E_b} = \e{-i \Delta E t} \braket[3]{E_a}{\rho}{E_b},
\end{equation}
where  $\Delta E \coloneqq E_a - E_b$ is the energy gap between these two energy eigenstates.
The decomposition based on $\Delta E$ leads to the notion of {\it coherent modes}, i.e., Fourier components of the orbit $\Bab{U_{t} \rho U_{t}^{\dag}}_{t}$.
Under covariant transformations, the output can have only those modes that are generated from the input modes.
For many copies, the generated modes are integer combinations of the single-copy modes, which motivates the resonant coherent-mode set $\calC$.
The distinction between the $U(1)$ and $\R$ settings is summarized in Sec.~\ref{setup.CRTA.remark}.

Based on this mode-based viewpoint, we derive a necessary condition for channel conversion by covariant combs.

\subsection{Definitions}

\subsubsection{Coherent modes}
We first define the coherent mode of a state for the $U(1)$ and $\R$ groups.

\begin{definition}{State coherent mode ($U(1)$ in \textcite[Sec.~2]{Marvian2014modes})}{coherentmode.mode.def.state} 
    Let $\rho \in \L(\H)$ and $k \in \R$.
    The $k$-mode of $\rho$, denoted by $\rho^{(k)}$, is defined by
    \begin{equation}
        \rho^{(k)} \coloneqq \lim_{T\to\infty}\frac{1}{2T} \int_{-T}^{T} \odif{t} \ \e{i k t} \ U_{t} \, \rho \, U_{t}^{\dag}, \label{eq:coherentmode.R.state.def}
    \end{equation}
    where $U_{t} \coloneqq \e{-i H t}$ and $H$ is the Hamiltonian of system $\H$.
\end{definition}
This $\rho^{(k)}$ extracts the coherent components of $\rho$ whose energy-gap satisfies $E_{a} - E_{b} = k$.
\textcite{Marvian2014modes} originally introduced state coherent modes for states under $U(1)$ symmetry and, more generally, compact Lie groups.
In this paper, we consider time-translation symmetry with the group $\R$ generated by a Hamiltonian $H$.
In this setting, the energy gaps generated by the spectrum of $H$ may be incommensurate, i.e., they need not be integer multiples of a common frequency.
We use the same mode-decomposition framework in this more general setting.
The relation between the $U(1)$ and $\R$ cases is summarized in Sec.~\ref{setup.CRTA.remark}.
When the dynamics has finite period $\tau > 0$ (equivalently, the $U(1)$ case), i.e., $U_{t + \tau} = U_{t}$, \cref{eq:coherentmode.R.state.def} can be rewritten as
\begin{equation}
    \rho^{(k)} \coloneqq \lim_{T\to\infty}\frac{1}{2T} \int_{-T}^{T} \odif{t} \ \e{i k t} \ U_{t} \, \rho \, U_{t}^{\dag} = \frac{1}{\tau} \int_{0}^{\tau} \odif{t} \ \e{i k t} \ U_{t} \, \rho \, U_{t}^{\dag},
\end{equation}
which is the same as the state coherent mode for the $U(1)$ group.

Below, we summarize properties of the state coherent modes for the $\R$ group.
Most of them for the case of $U(1)$ group are claimed by \textcite[Sec.~2]{Marvian2014modes}.
The proofs of the remaining relations, together with their physical meanings, are presented in \cref{sec:coherentmode.properties.coherentmode.state}.

\begin{rebox}[List of properties of the state coherent modes]
    \begin{enumerate}
        \renewcommand{\labelenumi}{1-\arabic{enumi}.}
        \item $\rho = \sum_{k} \rho^{(k)}$. (\textcite[Sec.~2]{Marvian2014modes}) \label{eq:coherentmode.sum.t=0.state}
        \item $U_{t} \, \rho \, {U_{t}}^{\dag} = \sum_{k} \e{-ikt} \, \rho^{(k)}$. (\textcite[Eq.~(2.5)]{Marvian2014modes}) \label{eq:coherentmode.sum.state}
        \item $U_{t} \, \rho^{(k)} \, {U_{t}}^{\dag} = \e{-ikt} \, \rho^{(k)}$. (\textcite[Eq.~(2.3)]{Marvian2014modes}) \label{eq:coherentmode.k.evolution}
        \item $\sigma_{\sym} \in \freeF_{\sym} \implies \sigma_{\sym}^{(0)} \neq O \qq{and} \forall k \neq 0, \ \sigma_{\sym}^{(k)} = O.$ (\textcite[Sec.~2]{Marvian2014modes}) \label{eq:coherentmode.sym0mode}
        \item $\rho^{(k)} = \sum_{i, \alpha, \beta} \braket[3]{E_{i} + k, \alpha}{\rho}{E_{i}, \beta} \, \ketbra{E_{i} + k, \alpha}{E_{i}, \beta}$. (\textcite[Eq.~(2.2)]{Marvian2014modes}) \label{eq:coherentmode.expansion}
        \item $\rho$ is Hermitian $\implies \bab{\rho^{(k)}}^{\dag} = \rho^{(-k)}$. (\textcite[Sec.~2]{Marvian2014modes}) \label{eq:coherentmode.Hermite}
        \item $k \neq 0 \implies \Tr\rho^{(k)} = 0$. (\textcite[Sec.~2]{Marvian2014modes}) \label{eq:coherentmode.Tr=0}
        \item $(\rho \otimes \sigma)^{(K)} = \sum_{k,l: k + l = K} \rho^{(k)} \otimes \sigma^{(l)}$. (\textcite[Eq.~(2.13)]{Marvian2014modes}) \label{eq:coherentmode.tensor-product.mode.state}
        \item $\rho^{(k)} \neq O \implies \braket[1]{\rho^{(k)}, \rho^{(l)}} \propto \delta_{k,l}$. (\cref{thm:coherentmode.orthogonality})
        \item $\bigotimes_{i} \rho_{i}^{(k_{i})} \neq O \implies \sum_{\{l_{i}\}_{i}: \sum_{i} l_{i} = \sum_{i} k_{i}} \bigotimes_{i} \rho_{i}^{(l_{i})} \neq O$. (\cref{thm:coherentmode.tensor-product.mode.state.neq0})
    \end{enumerate}
\end{rebox}

\vskip\baselineskip
We next define the channel coherent mode for the same groups.
Again, this definition was proposed by \textcite[Sec.~5.A]{Marvian2014modes} in the case with compact Lie groups.
As in the state case, the channel $k$-mode $\E^{(k)}$ is the component of $\mathcal E$ that transforms with frequency $k$ under time translations:

\begin{definition}{Channel coherent mode}{coherentmode.mode.def.channel}
    Let $\E \in \L(\H_{\rmin} \to \H_{\rmout})$ and $k \in \R$.
    The $k$-mode of $\E$, denoted by $\E^{(k)}$, is defined by
    \begin{equation}
        \E^{(k)} \coloneqq \lim_{T \to \infty} \frac{1}{2T} \int_{-T}^{T} \odif{t} \ \e{i k t} \ \U^{\rmout}_{t} \circ \E \circ {\U^{\rmin}_{t}}^{\dag},
    \end{equation}
    where $\U_{t} \coloneqq U_{t} (\cdot) U_{t}^{\dag} = \e{-i H t} (\cdot) \e{i H t}$ and $H$ is the Hamiltonian.
\end{definition}

In other words, $\E^{(k)}$ is the part of $\E$ belonging to the $k$-frequency sector determined by the input and output Hamiltonians.
As with state coherent modes, channel coherent modes satisfy many structural properties.
Moreover, when the relevant time translations are periodic with a finite period, the $\mathbb R$-mode decomposition reduces to the usual $U(1)$ mode decomposition.

Below, we summarize properties of the channel coherent modes for the $\R$ group.
The proofs of relations without references are presented in \cref{sec:coherentmode.properties.coherentmode.channel}.

\begin{rebox}[List of properties of the channel coherent modes]
    \begin{enumerate}
        \renewcommand{\labelenumi}{2-\arabic{enumi}.}
        \item When $J$ denotes the Choi matrix, then $J_{\E}^{(k)} = J_{\E^{(k)}}.$ (\cref{thm:coherentmode.Choi.equivalence})
        \item Choi-Jamio{\l}kowski isomorphism for coherent modes: $\E^{(k)}(\rho) = \Tr_{\rmin} \bab{\pab{\rho^{\T} \otimes I_{\rmout}} J_{\E}^{(k)}}.$ (\cref{thm:coherentmode.Choi.isomorphism})
        \item $\E^{(k)} = O \iff J_{\E}^{(k)} = O.$ (\cref{thm:coherentmode.E0=J0})
        \item $\U_{t}^{\rmout} \circ \E \circ {\U_{t}^{\rmin}}^{\dag} = \sum_{k} \e{-ikt} \, \E^{(k)}$. (\cref{thm:coherentmode.sum})
        \item $\E = \sum_{k} \E^{(k)}$. (\textcite[Sec.~5.A]{Marvian2014modes}) \label{eq:coherentmode.sum.t=0}
        \item If $\E$ is a CP map, then $\E^{(k)} \neq O \iff \E^{(-k)} \neq O.$ (\cref{thm:coherentmode.k-and-minus-k})
        \item $\E$ is a TP map $ \implies \E^{(0)} \neq O.$ (\cref{thm:coherentmode.0inD})
        \item $\Lambda_{\cov} \in \freeO_{\cov} \implies \Lambda_{\cov}^{(0)} \neq O \qq{and} \forall k \neq 0, \ \Lambda_{\cov}^{(k)} = O.$ (\textcite[Sec.~5.A]{Marvian2014modes}) \label{eq:coherentmode.cov0mode}
        \item $(\E \otimes \F)^{(K)} = \sum_{k,l: k + l = K} \E^{(k)} \otimes \F^{(l)}.$ (\cref{thm:coherentmode.tensor-product.mode})
        \item $(\E \circ \F)^{(K)} = \sum_{k,l: k + l = K} \E^{(k)} \circ \F^{(l)}.$ (\cref{thm:coherentmode.composition.mode})
        \item $\bigotimes_{i} \E_{i}^{(k_{i})} \neq O \implies \sum_{\{l_{i}\}_{i}: \sum_{i} l_{i} = \sum_{i} k_{i}} \bigotimes_{i} \E_{i}^{(l_{i})} \neq O$. (\cref{thm:coherentmode.tensor-product.mode.neq0})
    \end{enumerate}
\end{rebox}

\subsubsection{Mode of asymmetry and the set of resonant coherent modes}
Next, we define the state and channel modes of asymmetry.

\begin{definition}{State modes of asymmetry (\textcite[Sec.~2]{Marvian2014modes})}{coherentmode.D.def.state}
    Let $\rho \in \L(\H)$ and let $H = \sum_{i,\alpha} E_{i} \ketbra{E_{i},\alpha}{E_{i},\alpha}$ be the Hamiltonian.
    The modes of asymmetry of $\rho$, denoted by $\D(\rho) = \D(\rho; H)$, is defined as the set of modes with non-zero weight:
    \begin{equation}
        \begin{split}
            \D(\rho; H) \coloneqq& \set{k}{\rho^{(k)} \neq O} \\
            =& \set{k}{\exists i, \alpha, \beta, \st \braket[3]{E_{i}+k,\alpha}{\rho}{E_{i},\beta} \neq 0} \\
            =& \set{E_{i} - E_{j}}{\exists \alpha, \beta, \st \braket[3]{E_{i},\alpha}{\rho}{E_{j},\beta} \neq 0}.
        \end{split}
    \end{equation}
\end{definition}

\begin{definition}{Channel modes of asymmetry (\textcite[Sec.~5.B]{Marvian2014modes})}{coherentmode.D.def.channel}
    Let $\E \in \L(\H_{\rmin} \to \H_{\rmout})$ and let $H_{\rmin},\, H_{\rmout}$ be the Hamiltonians of $\H_{\rmin},\, \H_{\rmout}$, respectively.
    The modes of asymmetry of $\E$, denoted by $\D(\E) = \D(\E; H_{\rmin} \to H_{\rmout})$, is defined by
    \begin{equation}
        \D(\E; H_{\rmin} \to H_{\rmout}) \coloneqq \set{k}{\E^{(k)} \neq O}.
    \end{equation}
\end{definition}

The channel modes of asymmetry $\D(\E)$ characterize the frequency support of the time-translation asymmetry of $\E$.
Equivalently, they describe the possible shifts of coherence frequency induced by the channel: a nonzero $k$-mode means that $\E$ contains a component that maps an input mode to an output mode whose frequency is shifted by $k$.
\textcite[Prop.~1]{Marvian2014modes} used modes of asymmetry to derive necessary conditions for exact one-shot transformations.

Using \cref{thm:coherentmode.E0=J0}, $\D(\E)$ can be expressed as
\begin{equation}
    \begin{split}
        \D(\E) \coloneqq& \set{k}{\E^{(k)} \neq O} \\
        =& \set{k}{J_{\E}^{(k)} \neq O} \\
        =& \D\pab{J_{\E}; I_{\rmin} \otimes H_{\rmout} - H_{\rmin}^{\T} \otimes I_{\rmout}} \\
        =& \set{\pab{-E_{b}^{\rmin} + E_{a}^{\rmout}} - \pab{-E_{d}^{\rmin} + E_{c}^{\rmout}}}{\exists \alpha, \beta, \gamma, \delta, \st 
        (\bra{E_{b},\beta} \otimes \bra{E_{a},\alpha}) J_{\E} (\ket{E_{d},\delta} \otimes \ket{E_{c},\gamma}) \neq 0} \\
        =& \set{\pab{E_{a}^{\rmout} - E_{b}^{\rmin}} - \pab{E_{c}^{\rmout} - E_{d}^{\rmin}}}{\exists \alpha, \beta, \gamma, \delta, \st \braket[3]{E_{a},\alpha}{\E(\ketbra{E_{b},\beta}{E_{d},\delta}_{\rmin})}{E_{c},\gamma}_{\rmout} \neq 0}.
    \end{split}
\end{equation}

\vskip\baselineskip
Next, we define the modes of asymmetry for multiple channels as follows.
\begin{definition}{Modes of asymmetry for multiple channels}{coherentmode.multiple-D.definition}
    Let $\E_i \in \L(A_i \to B_i) \ (i=1,\dots,n)$.
    The modes of asymmetry for multiple channels $\E_1,\dots,\E_n$, denoted by $\D(\E_1,\dots,\E_n)$, is defined by
    \begin{equation}
        \D(\E_1,\dots,\E_n) \coloneqq \set{\sum_{i=1}^{n} k_i}{k_i \in \D(\E_i)\ (i=1,\dots,n)}.
    \end{equation}
    This set is sometimes written as $\D(\E_{1}) + \dots + \D(\E_{n})$.
    Furthermore, we denote $\D(\E^{\times n}) \coloneqq \D(\underbrace{\E,\dots,\E}_{n})$.
\end{definition}
Channels, unlike states, may be combined through constructions beyond simple tensor products. This motivates defining $\D(\E_1,\dots,\E_n)$ as the largest set of modes accessible from the given channels under such general compositions.
As shown in \cref{thm:coherentmode.multiple-Choi.equivalence}, this operationally maximal definition actually coincides with the mode set generated from tensor products.

Below, we summarize properties of the channel modes of asymmetry, $\D(\E)$ and $\D(\E_1,\dots,\E_n)$.
Their proofs and physical meanings are presented in \cref{sec:coherentmode.properties.DC}.
\begin{rebox}[Properties of the channel modes of asymmetry]
    \begin{enumerate}
        \renewcommand{\labelenumi}{3-\arabic{enumi}.}
        \item If $\E$ is a CP map, then $ k \in \D(\E) \iff -k \in \D(\E).$ (Proved by \cref{thm:coherentmode.k-and-minus-k})
        \item $\E$ is a TP map $\implies 0 \in \D(\E).$ (Proved by \cref{thm:coherentmode.0inD})
        \item $\Lambda_{\cov} \in \freeO_{\cov} \implies \D(\Lambda_{\cov}) = \{0\}.$ (Proved by \hyperref[eq:coherentmode.cov0mode]{Property~2-\ref*{eq:coherentmode.cov0mode} in page~\pageref*{eq:coherentmode.cov0mode}})
    \end{enumerate}
\end{rebox}

\begin{rebox}[Properties of multiple channel modes of asymmetry]
    \begin{enumerate}
        \renewcommand{\labelenumi}{4-\arabic{enumi}.}
        \item For any permutation $\sigma$, $\D(\E_{1}, \dots, \E_{n}) = \D\pab{\E_{\sigma(1)}, \dots, \E_{\sigma(n)}}.$ (\cref{thm:coherentmode.D.permutation})
        \item $\Lambda_{j}^{(\cov)} \in \freeO_{\cov} \implies \D\pab{\E_1, \dots, \E_n, \Lambda_{1}^{(\cov)}, \dots, \Lambda_{m}^{(\cov)}} = \D(\E_1, \dots, \E_n).$ (\cref{thm:coherentmode.cov.removal})
        \item $\D(\E^{\times n}) = \D\pab{J_{\E}^{\otimes n}} = \D(\E^{\otimes n}).$ (\cref{thm:coherentmode.multiple-Choi.equivalence})
        \item Monotonicity: $\Theta_{\cov} \in \freeS_{\cov} \implies \D(\E_1, \dots, \E_{n}) \supseteq \D(\Theta_{\cov}(\E_1, \dots, \E_{n})).$ (\cref{thm:coherentmode.monotonicity})
    \end{enumerate}
\end{rebox}

\vskip\baselineskip
We next define resonant coherent modes for states and channels.

\begin{definition}{Set of resonant state coherent modes (\textcite[Eq.~(S.41)]{Takagi2022correlation}, \textcite[Def.~S.6]{Shiraishi2024arbitrary})}{coherentmode.C.def.state}
    Let $\rho \in \L(\H)$ and let $H = \sum_{i,\alpha} E_{i} \ketbra{E_{i},\alpha}{E_{i},\alpha}$ be the Hamiltonian.
    The set of resonant coherent modes of $\rho$, denoted by $\calC(\rho) = \calC(\rho; H)$, is defined by
    \begin{equation}
        \begin{split}
            \calC(\rho; H) \coloneqq& \set{\sum_{a=1}^{\vab{\D(\rho)}} n_a k_a}{n_a \in \N_{0}, \ k_{a} \in \D(\rho)} \\
            =& \set{\sum_{i,j} n_{i,j} (E_i - E_j)}{n_{i,j} \in \N_{0}, \ \exists \alpha, \beta, \st \braket[3]{E_i,\alpha}{\rho}{E_j,\beta} \neq 0},
        \end{split}
    \end{equation}
    where $\N_{0} \coloneqq \N \cup \{0\}$.
\end{definition}

\begin{definition}{Set of resonant channel coherent modes}{coherentmode.C.definition}
    Let $\E \in \L(\H_{\rmin} \to \H_{\rmout})$ and let $H_{\rmin},\, H_{\rmout}$ be the Hamiltonians of $\H_{\rmin},\, \H_{\rmout}$, respectively.
    The set of resonant coherent modes of $\E$, denoted by $\calC(\E) = \calC(\E; H_{\rmin} \to H_{\rmout})$, is defined by
    \begin{equation}
        \calC(\E; H_{\rmin} \to H_{\rmout}) \coloneqq \set{\sum_{a=1}^{\vab{\D(\E)}} n_a k_a}{n_a \in \N_{0}, \ k_{a} \in \D(\E)}.
    \end{equation}
\end{definition}

The set of resonant coherent modes can be viewed as the infinite-copy extension of the modes of asymmetry introduced above for states and channels; \textcite{Shiraishi2024arbitrary} used this viewpoint to derive necessary conditions for asymptotic coherent-state conversions.
As we will show later, the same resonant-mode argument also yields necessary conditions for channel conversion (\cref{thm:coherentmode.mode.nogoThm}).

Below, we summarize properties of the resonant channel coherent modes $\calC(\E)$, whose proofs are presented in \cref{sec:coherentmode.properties.DC}.
\begin{rebox}[Properties of resonant channel coherent modes]
    \begin{enumerate}
        \renewcommand{\labelenumi}{5-\arabic{enumi}.}
        \item $\D(\E^{\times n}) \subseteq \calC(\E).$ (\cref{thm:coherentmode.D<C})
        \item $\calC(\E_1) \subseteq \calC(\E_2) \iff \D(\E_1) \subseteq \calC(\E_2).$ (\cref{thm:coherentmode.CCDC})
    \end{enumerate}
\end{rebox}

As in \cref{thm:coherentmode.D.def.state,thm:coherentmode.C.def.state}, for a unitary operator $V \in \L(\H)$ we denote by $\D(V;H_{\rmin}\to H_{\rmout})$ and $\calC(V;H_{\rmin}\to H_{\rmout})$ the corresponding sets defined from the mode decomposition in
\begin{equation}
    V^{(k)} \coloneqq \lim_{T\to\infty}\frac{1}{2T} \int_{-T}^{T} \odif{t} \ \e{i k t} \ U_{t}^{\rmout} \, V \, \pab{U_{t}^{\rmin}}^{\dag}.
\end{equation}

\subsection{Necessary condition for channel transformation}

Here, we prove the following theorem stating that if the resonant channel coherent modes of $\F$ is not included by those of $\E$, then we cannot implement $\F$ accurately by using only $\E$'s and covariant super-operations.

\begin{theorem}{Necessary condition for channel transformation}{coherentmode.mode.nogoThm}
    Let $\E \in \L(A \to B), \, \F \in \L(A' \to B')$ be quantum channels.
    If $\calC(\E) \nsupseteq \calC(\F)$, then
    \begin{equation}
        \exists \epsilon > 0, \st \forall \{\Theta_{n}\}_{n} \subseteq \freeS_{\cov}, \ \forall n \in \N, \ \Vab{\Theta_{n}(\E^{\times n}) - \F}_{\diamond} > \epsilon.
    \end{equation}
\end{theorem}

The following proof is inspired by Ref.~\cite[Thm.~S.20]{Shiraishi2024arbitrary}.

\begin{proof}
We argue by contradiction. 
Assume, to the contrary, that $\F$ can be approximated arbitrarily well from copies of $\E$ by covariant combs, i.e.,
\begin{equation}
    \forall \epsilon > 0, \ \exists n, \ \exists \Theta_{n}\subseteq \freeS_{\cov}, \st \Vab{\Theta_{n}(\E^{\times n}) - \F}_{\diamond} \leq \epsilon.
\end{equation}
Let $\widetilde{J}$ denote normalized Choi matrices.
Then,
\begin{equation}
    \begin{split}
        \epsilon &\geq \Vab{\Theta_{n}(\E^{\times n}) - \F}_{\diamond} \\
        &= \max_{\rho, R} \Vab{\id_R \otimes \, \Theta_{n}(\E^{\times n})(\rho) - \id_R \otimes \, \F(\rho)}_{1} \\
        \Explain{\rho = \Phi} &\geq \Vab{\widetilde{J}_{\Theta_{n}(\E^{\times n})} - \widetilde{J}_{\F}}_{1}.
    \end{split}
\end{equation}
Thus, for sufficiently small $\epsilon$, some $n = n(\epsilon)$ yields that
$\calC\pab{\widetilde{J}_{\Theta_{n}(\E^{\times n})}} \supseteq \calC\pab{\widetilde{J}_{\F}}$, i.e., $\calC(\Theta_{n}(\E^{\times n})) \supseteq \calC(\F)$ due to \cref{thm:coherentmode.E0=J0}.

On the other hand, the assumption $\calC(\E) \nsupseteq \calC(\F)$ implies $\calC(\E) \nsupseteq \calC(\Theta_{n}(\E^{\times n}))$.
By \cref{thm:coherentmode.CCDC}, this implies $\calC(\E) \nsupseteq \D(\Theta_{n}(\E^{\times n}))$, and by \cref{thm:coherentmode.D<C} we have
\begin{equation}
    \D(\E) \nsupseteq \D(\Theta_{n}(\E^{\times n})).
\end{equation}
This contradicts the monotonicity of channel modes of asymmetry $\D$ under covariant super-operations (\cref{thm:coherentmode.monotonicity}).
\end{proof}

\subsection{Proof of properties of coherent modes and modes of asymmetry}
In this subsection, we provide the postponed proofs of the properties of coherent modes and modes of asymmetry.

\subsubsection{Properties of state coherent modes} \label{sec:coherentmode.properties.coherentmode.state}

The following lemma guarantees that the coherent-mode decomposition forms an orthogonal decomposition in operator space, like a Fourier-series expansion.

\begin{lemma}{}{coherentmode.orthogonality}
    Let $\rho \in \L(\H)$.
    If $\rho^{(k)} \neq O$ then the Hilbert-Schmidt inner product satisfies
    \begin{equation}
        \braket[1]{\rho^{(k)}, \rho^{(l)}}_{\mathrm{HS}} \coloneqq \Tr \bab{{\rho^{(k)}}^{\dag} \rho^{(l)}} = \Vab{\rho^{(k)}}_{\mathrm{HS}}^{2} \delta_{k,l} \propto \delta_{k,l}.
    \end{equation}
\end{lemma}

\begin{proof}
We expand each coherent-mode component according to \hyperref[eq:coherentmode.expansion]{Property~1-\ref*{eq:coherentmode.expansion}} (in page~\pageref*{eq:coherentmode.expansion}) and use the orthonormality of the energy basis, which leads to
\begin{equation}
    \begin{split}
        \Tr \bab{{\rho^{(k)}}^{\dag} \rho^{(l)}} &= \sum_{\substack{i,j, \\ \alpha,\beta,\gamma,\delta}} \overline{\braket[3]{E_{i} + k, \alpha}{\rho}{E_{i}, \beta}} \braket[3]{E_{j} + l, \gamma}{\rho}{E_{j}, \delta} \, \braket{E_{j}, \delta}{E_{i}, \beta} \braket{E_{i} + k, \alpha}{E_{j} + l, \gamma} \\
        &= \sum_{\substack{i,j, \\ \alpha,\beta,\gamma,\delta}} \overline{\braket[3]{E_{i} + k, \alpha}{\rho}{E_{i}, \beta}} \braket[3]{E_{j} + l, \gamma}{\rho}{E_{j}, \delta} \delta_{j,i} \delta_{\delta,\beta} \delta_{E_{i} + k, E_{j} + l} \delta_{\alpha,\gamma} \\
        &= \sum_{i,\alpha,\beta,\gamma,\delta} \overline{\braket[3]{E_{i} + k, \alpha}{\rho}{E_{i}, \beta}} \braket[3]{E_{i} + l, \gamma}{\rho}{E_{i}, \delta} \delta_{\delta,\beta} \delta_{k,l} \delta_{\alpha,\gamma} \\
        &= \sum_{i,\alpha,\beta} \vab{\braket[3]{E_{i} + k, \alpha}{\rho}{E_{i}, \beta}}^2 \delta_{k,l} \\
        &= \Vab{\rho^{(k)}}_{\mathrm{HS}}^{2} \delta_{k,l}.
    \end{split}
\end{equation}
\end{proof}

The following proposition guarantees that if each subsystem has a specific mode $k_{i}$, then the composite system has the mode corresponding to their sum, $\sum_{i} k_{i}$.
This fact implies that a composition of multiple subsystems enlarges the set of modes that can be accessed.

\begin{proposition}{}{coherentmode.tensor-product.mode.state.neq0}
    For all $\rho_{i} \in \L(\H_{i})$, $\bigotimes_{i} \rho_{i}^{(k_{i})} \neq O$ implies
    \begin{equation}
         \bab{\bigotimes_{i} \rho_{i}}^{\pab{\sum_{i} k_{i}}} = \sum_{\{l_{i}\}_{i}: \sum_{i} l_{i} = \sum_{i} k_{i}} \bigotimes_{i} \rho_{i}^{(l_{i})} \neq O.
    \end{equation}
\end{proposition}

\begin{proof}
The first relation is easily shown by repeated use of \hyperref[eq:coherentmode.tensor-product.mode.state]{Property~1-\ref*{eq:coherentmode.tensor-product.mode.state}} (in page~\pageref*{eq:coherentmode.tensor-product.mode.state}):
\begin{equation}
    \bab{\bigotimes_{i} \rho_{i}}^{\pab{\sum_{i} k_{i}}} = \sum_{\{l_{i}\}_{i}: \sum_{i} l_{i} = \sum_{i} k_{i}} \bigotimes_{i} \rho_{i}^{(l_{i})}.
\end{equation}

To prove the second relation, its suffices to show that the Hilbert--Schmidt inner product of $\bigotimes_{i} \rho_{i}^{(k_{i})}$ and $\bab{\bigotimes_{i} \rho_{i}}^{\pab{\sum_{i} k_{i}}}$ is nonzero, which is demonstrated as 
\begin{equation}
    \begin{split}
        \Tr\bab{\pab{\bigotimes_{i} \rho_{i}^{(k_{i})}}^{\dag} \sum_{\{l_{i}\}_{i}: \sum_{i} l_{i} = \sum_{i} k_{i}} \bigotimes_{i} \rho_{i}^{(l_{i})}}
        &= \Tr\bab{\pab{\bigotimes_{i} \rho_{i}^{(k_{i})}}^{\dag} \bigotimes_{i} \rho_{i}^{(k_{i})}} + \Tr\bab{\pab{\bigotimes_{i} \rho_{i}^{(k_{i})}}^{\dag} \sum_{\substack{\{l_{i}\}_{i}: \sum_{i} l_{i} = \sum_{i} k_{i} \\ \{l_{i}\}_{i} \neq \{k_{i}\}_{i}}} \bigotimes_{i} \rho_{i}^{(l_{i})}} \\
        \Explain{\text{Orthogonality (\cref{thm:coherentmode.orthogonality})}} &= \prod_{i} \Tr\bab{\pab{\rho_{i}^{(k_{i})}}^{\dag} \rho_{i}^{(k_{i})}} + \sum_{\substack{\{l_{i}\}_{i}: \sum_{i} l_{i} = \sum_{i} k_{i} \\ \{l_{i}\}_{i} \neq \{k_{i}\}_{i}}} 0 \\
        &\propto \prod_{i} \delta_{k_{i},k_{i}} \ (\neq 0).
    \end{split}
\end{equation}
\end{proof}

\subsubsection{Properties of channel coherent modes} \label{sec:coherentmode.properties.coherentmode.channel}

From here on, we discuss properties of coherent modes for quantum channels.
We first show the fact that the mode decomposition of a channel and taking its Choi operator are commutable, which serves as a starting point to prove other properties of coherent modes.
This proposition allows us to reduce the analysis of mode properties of quantum channels to the analysis of state properties carried by their Choi operators.

\begin{proposition}{}{coherentmode.Choi.equivalence}
    We consider a super operator $\E \in \L(\H_{\rmin} \to \H_{\rmout})$ with an input space $\H_{\rmin}$ and an output space $\H_{\rmout}$ with Hamiltonians $H_{\rmin}$ and $H_{\rmout}$, respectively.
    Let $\{\ket{i,\alpha}\}_{i,\alpha}$ be a basis of the input space $\H_{\rmin}$.
    We define the Hamiltonian on the product space $\H_{\rmin} \otimes \H_{\rmout}$ as $H_{\rmtot} \coloneqq I_{\rmin} \otimes H_{\rmout} - H_{\rmin}^{\T} \otimes I_{\rmout}$, where the transposition is taken in the basis $\{\ket{i,\alpha}\}_{i,\alpha}$ of $\H_{\rmin}$.

    Let $\ket{\Omega} \coloneqq \sum_{i,\alpha} \ket{i,\alpha} \otimes \ket{i,\alpha}$ be the (unnormalized) maximally entangled state.
    We denote the (unnormalized) Choi matrix of $\Lambda \in \L(\H_{\rmin} \to \H_{\rmout})$ with this entangled state by $J_{\Lambda} \in \L(\H_{\rmin} \otimes \H_{\rmout})$.
    
    Then for each $k$, we have
    \begin{equation}
        J_{\E}^{(k)} = J_{\E^{(k)}}.
    \end{equation}
\end{proposition}

\begin{proof}

Recalling the definition of the Choi matrix $J_{\E} \coloneqq \id \otimes \, \E (\Omega)$, we compute the $k$-mode super operator $\E^{(k)}$ as
\begin{equation}
    \begin{split}
        J_{\E^{(k)}} &= \id \otimes \, \E^{(k)} (\Omega) \\
        &= \lim_{T\to\infty}\frac{1}{2T} \int_{-T}^{T} \odif{t} \ \e{i k t} \ \id \otimes \bab{\U^{\rmout}_{t} \circ \E \circ {\U^{\rmin}_{t}}^{\dag}} (\Omega) \\
        &= \lim_{T\to\infty}\frac{1}{2T} \int_{-T}^{T} \odif{t} \ \e{i k t} \ \id \otimes \bab{\U^{\rmout}_{t} \circ \E} \pab{\id \otimes \, {\U^{\rmin}_{t}}^{\dag} (\Omega)} \\
        \Explain{I \otimes U \ket{\Omega} = U^{\T} \otimes I \ket{\Omega}} &= \lim_{T\to\infty}\frac{1}{2T} \int_{-T}^{T} \odif{t} \ \e{i k t} \ {{\U^{\rmin}_{t}}^{\dag}}^{\T} \otimes \bab{\U^{\rmout}_{t} \circ \E} (\Omega) \\
        &= \lim_{T\to\infty}\frac{1}{2T} \int_{-T}^{T} \odif{t} \ \e{i k t} \ \overline{{\U^{\rmin}_{t}}} \otimes \bab{\U^{\rmout}_{t} \circ \E} (\Omega).
    \end{split}
\end{equation}
The unitary representation $U_{t}^{\rmtot}$ of $\H_{\rmin} \otimes \H_{\rmout}$ satisfies
\begin{equation}
    U_{t}^{\rmtot} = \e{- i H_{\rmtot} t} = \e{i H_{\rmin}^{\T} t} \otimes \e{- i H_{\rmout} t} = \e{i \overline{H_{\rmin}} t} \otimes \e{- i H_{\rmout} t} = \overline{U_{t}^{\rmin}} \otimes U_{t}^{\rmout}. \label{eq:coherentmode.ChoiU}
\end{equation}
Hence, one obtains
\begin{equation}
    \begin{split}
        J_{\E}^{(k)} &= \lim_{T\to\infty}\frac{1}{2T} \int_{-T}^{T} \odif{t} \ \e{i k t} \ \overline{\U_{t}^{\rmin}} \otimes \U_{t}^{\rmout} (J_{\E}) \\
        &= \lim_{T\to\infty}\frac{1}{2T} \int_{-T}^{T} \odif{t} \ \e{i k t} \ \overline{\U_{t}^{\rmin}} \otimes \U_{t}^{\rmout} (\id_{\rmin} \otimes \E (\Omega)) \\
        &= \lim_{T\to\infty}\frac{1}{2T} \int_{-T}^{T} \odif{t} \ \e{i k t} \ \overline{{\U^{\rmin}_{t}}} \otimes \bab{\U^{\rmout}_{t} \circ \E} (\Omega) \\
        &= J_{\E^{(k)}}.
    \end{split}
\end{equation}
\end{proof}

Hereafter, we agree to denote the Hamiltonian of the Choi matrix as $H_{\rmtot} \coloneqq I_{\rmin} \otimes H_{\rmout} - H_{\rmin}^{\T} \otimes I_{\rmout}$.

Using this correspondence, the Choi-Jamio{\l}kowski isomorphism also holds for each mode.

\begin{corollary}{Choi-Jamio{\l}kowski isomorphism for coherent modes}{coherentmode.Choi.isomorphism}
    For $\E^{(k)} \in \L(\H_{\rmin} \to \H_{\rmout})$ with the Choi matrix $J_{\E}^{(k)}$, the Choi-Jamio{\l}kowski isomorphism holds for coherent modes:
    \begin{equation}
        \E^{(k)}(\rho) = \Tr_{\rmin} \bab{\pab{\rho^{\T} \otimes I_{\rmout}} J_{\E}^{(k)}}. \label{eq:coherentmode.isomorphism}
    \end{equation}
\end{corollary}

\begin{proof}
This follows from $J_{\E}^{(k)} = J_{\E^{(k)}}$ (\cref{thm:coherentmode.Choi.equivalence}) and the Choi-Jamio{\l}kowski isomorphism for linear maps applied to $\E^{(k)}$.
\end{proof}

Next, we show that the presence or absence of a channel mode is equivalent to the presence or absence of the corresponding mode in its Choi operator.

\begin{proposition}{}{coherentmode.E0=J0}
    For all $\E \in \L(\H_{\rmin} \to \H_{\rmout})$ and all $k \in \R$, we have
    \begin{equation}
        \E^{(k)} = O \iff J_{\E}^{(k)} = O.
    \end{equation}
\end{proposition}

To prove this, we use the following lemma.

\begin{lemma}{}{coherentmode.isomorphism.0}
    Let $X \in \L(\H_{\rmin} \otimes \H_{\rmout})$.
    If any $\rho_{\rmin} \in \L(\H_{\rmin})$ satisfies $\Tr_{\rmin} \bab{\pab{\rho_{\rmin} \otimes I_{\rmout}} X} = O_{\rmout}$, then $X=O$.
\end{lemma}

\begin{proof}
Multiplying the equality by an arbitrary $\sigma_{\rmout} \in \L(\H_{\rmout})$, we have
\begin{equation}
    O_{\rmout} = \sigma_{\rmout} \cdot \Tr_{\rmin} \bab{\pab{\rho_{\rmin} \otimes I_{\rmout}} X} = \Tr_{\rmin} \bab{\pab{I_{\rmin} \otimes \sigma_{\rmout}} \pab{\rho_{\rmin} \otimes I_{\rmout}} X} = \Tr_{\rmin} \bab{\pab{\rho_{\rmin} \otimes \sigma_{\rmout}} X}.
\end{equation}
Its trace reads
\begin{equation}
    \Tr \bab{\pab{\rho_{\rmin} \otimes \sigma_{\rmout}} X} = 0. \label{eq:coherentmode.isomorphism.proof}
\end{equation}
We choose $\rho_{\rmin}, \sigma_{\rmout}$ to basis $E_{i}^{\rmin}, E_{j}^{\rmout}$ of $\L(\H_{\rmin}), \L(\H_{\rmout})$ and define $E_{\mu} \coloneqq E_{i}^{\rmin} \otimes E_{j}^{\rmout}$.
Since $\{E_{\mu}\}_{\mu}$ is a basis of $\L(\H_{\rmin} \otimes \H_{\rmout})$, we have
\begin{equation}
    X = \sum_{\mu} \Tr(E_{\mu} X) E_{\mu}.
\end{equation}
Therefore, from \cref{eq:coherentmode.isomorphism.proof}, we get $X = \sum_{\mu} 0 \cdot E_{\mu} = O$.
\end{proof}

\begin{proof}[Proof of \cref{thm:coherentmode.E0=J0}]
If $J_{\E}^{(k)} = O$, then \cref{thm:coherentmode.Choi.isomorphism} gives
\begin{gather}
    \forall \rho \in \L(\H_{\rmin}), \ \E^{(k)}(\rho) = \Tr_{\rmin} \bab{\pab{\rho^{\T} \otimes I_{\rmout}} \cdot O} = O,
\end{gather}
which directly means
\eq{
\E^{(k)} = O.
}

Conversely if $\E^{(k)} = O$, then 
\begin{equation}
    \forall \rho \in \L(\H_{\rmin}), \ \Tr_{\rmin} \bab{\pab{\rho^{\T} \otimes I_{\rmout}} J_{\E}^{(k)}} = O.
\end{equation}
which implies $J_{\E}^{(k)} = O$ owing to \cref{thm:coherentmode.isomorphism.0}.
\end{proof}

The time evolution of channels also admits an expansion analogous to the mode decomposition of states.

\begin{proposition}{}{coherentmode.sum}
    Any $\E \in \L(\H_{\rmin} \to \H_{\rmout})$ satisfies
    \begin{equation}
        \U_{t}^{\rmout} \circ \E \circ {\U_{t}^{\rmin}}^{\dag} = \sum_{k} \e{-ikt} \, \E^{(k)}.
    \end{equation}
\end{proposition}

\begin{proof}
Since $U_{t}^{\rmtot} = \overline{U_{t}^{\rmin}} \otimes U_{t}^{\rmout}$ (\cref{eq:coherentmode.ChoiU}), we have
\begin{equation}
    \begin{split}
        \U_{t}^{\rmout} \circ \E \circ {\U_{t}^{\rmin}}^{\dag}(\rho_{\rmin}) &= \U_{t}^{\rmout} \circ \E \pab{{\U_{t}^{\rmin}}^{\dag}(\rho_{\rmin})} \\
        \Explain{\text{Choi-Jamio{\l}kowski isomorphism}} &= \U_{t}^{\rmout} \pab{\Tr_{\rmin} \bab{\pab{{{\U_{t}^{\rmin}}^{\dag}(\rho_{\rmin})}^{\T} \otimes I_{\rmout}} J_{\E}}} \\
        &= \Tr_{\rmin} \bab{\id_{\rmin} \otimes \, \U_{t}^{\rmout} \pab{\pab{{{\U_{t}^{\rmin}}^{\dag}(\rho_{\rmin})}^{\T} \otimes I_{\rmout}} J_{\E}}} \\
        &= \Tr_{\rmin} \bab{\pab{I_{\rmin} \otimes U_{t}^{\rmout}} \pab{{U_{t}^{\rmin}}^{\T} \, \rho_{\rmin}^{\T} \, \overline{U_{t}^{\rmin}} \otimes I_{\rmout}} J_{\E} \pab{I_{\rmin} \otimes {U_{t}^{\rmout}}^{\dag}}} \\
        \Explain{\text{Cyclicity of the partial trace for } \H_{\rmin}} &= \Tr_{\rmin} \bab{\pab{\rho_{\rmin}^{\T} \otimes I_{\rmout}} \pab{\overline{U_{t}^{\rmin}} \otimes U_{t}^{\rmout}} J_{\E} \pab{{U_{t}^{\rmin}}^{\T} \otimes {U_{t}^{\rmout}}^{\dag}}} \\
        \Explain{\text{\cref{eq:coherentmode.ChoiU}}} &= \Tr_{\rmin} \bab{\pab{\rho_{\rmin}^{\T} \otimes I_{\rmout}} \, U_{t}^{\rmtot} \, J_{\E} \, {U_{t}^{\rmtot}}^{\dag}} \\
        \Explain{\text{\hyperref[eq:coherentmode.sum.state]{Property~1-\ref*{eq:coherentmode.sum.state}} (in page~\pageref*{eq:coherentmode.sum.state})}} &= \Tr_{\rmin} \bab{\pab{\rho_{\rmin}^{\T} \otimes I_{\rmout}} \sum_{k} \e{-ikt} \, J_{\E}^{(k)}} \\
        &= \sum_{k} \e{-ikt} \, \Tr_{\rmin} \bab{\pab{\rho_{\rmin}^{\T} \otimes I_{\rmout}} J_{\E}^{(k)}} \\
        \Explain{\text{\cref{thm:coherentmode.Choi.isomorphism}}} &= \sum_{k} \e{-ikt} \, \E^{(k)}(\rho_{\rmin}).
    \end{split}
\end{equation}
\end{proof}

A completely positive map has a symmetric property on nonzero modes.

\begin{proposition}{}{coherentmode.k-and-minus-k}
    Let $\E \in \L(\H_{\rmin} \to \H_{\rmout})$ be completely positive and let $k \in \R$.
    Then we have
    \begin{equation}
        \E^{(k)} \neq O \iff \E^{(-k)} \neq O.
    \end{equation}
\end{proposition}

This is a consequence of the Hermiticity of the Choi operator: if a channel has a positive mode, it necessarily has the corresponding negative mode as well.

\begin{proof}
Since $\E$ is CP, the Choi matrix $J_{\E}$ is positive semidefinite (in particular Hermitian).
\hyperref[eq:coherentmode.Hermite]{Property~1-\ref*{eq:coherentmode.Hermite}} (in page~\pageref*{eq:coherentmode.Hermite}) suggests $J_{\E}^{(-k)} = \bab{J_{\E}^{(k)}}^{\dag}$.
Hence, combining \cref{thm:coherentmode.E0=J0} ($\E^{(k)} \neq O \iff J_{\E}^{(k)} \neq O$), we arrive at the desired result.
\end{proof}

We next show that a trace-preserving channel always has a zero mode, which indicates that a quantum channel always contains a time-invariant component.

\begin{proposition}{}{coherentmode.0inD}
    If $\E \in \L(\H_{\rmin} \to \H_{\rmout})$ is trace-preserving, we have
    \begin{equation}
        \E^{(0)} \neq O.
    \end{equation}
\end{proposition}

\begin{proof}
By the definition of channel coherent modes (\cref{thm:coherentmode.mode.def.channel}) and the TP property, we have
\begin{equation}
    \begin{split}
        \Tr\bab{\E^{(0)}(\rho)} &= \lim_{T\to\infty}\frac{1}{2T} \int_{-T}^{T} \odif{t} \ \Tr\bab{\U^{\rmout}_{t} \circ \E \circ {\U^{\rmin}_{t}}^{\dag} (\rho)} \\
        &= \lim_{T\to\infty}\frac{1}{2T} \int_{-T}^{T} \odif{t} \, \Tr\rho \\
        &= \Tr\rho \ (\neq 0),
    \end{split}
\end{equation}
so $\E^{(0)} \neq O$.
\end{proof}

As in the case for a tensor-product state, a mode of a tensor-product channel is constructed as a sum of the modes of the individual channels.

\begin{proposition}{}{coherentmode.tensor-product.mode}
    Any $\E \in \L(A_1 \to B_1)$ and $\F \in \L(A_2 \to B_2)$ satisfies
    \begin{equation}
        (\E \otimes \F)^{(K)} = \sum_{k,l: k + l = K} \E^{(k)} \otimes \F^{(l)}.
    \end{equation}
\end{proposition}

\begin{proof}
Using $\U^{X_1 X_2}_{t} = \U^{X_1}_{t} \otimes \U^{X_2}_{t}$, we have
\begin{equation}
    \begin{split}
        \U^{B_1 B_2}_{t} \circ (\E \otimes \F) \circ {\U^{A_1 A_2}_{t}}^{\dag} &= \pab{\U^{B_1}_{t} \circ \E \circ {\U^{A_1}_{t}}^{\dag}} \otimes \pab{\U^{B_2}_{t} \circ \F \circ {\U^{A_2}_{t}}^{\dag}} \\
        \Explain{\text{\cref{thm:coherentmode.sum}}} &= \pab{\sum_{k} \e{-ikt} \, \E^{(k)}} \otimes \pab{\sum_{l} \e{-ilt} \ \F^{(l)}} \\
        &= \sum_{k,l} \e{-i (k + l) t} \ \E^{(k)} \otimes \F^{(l)} \\
        &= \sum_{K} \e{-iKt} \bab{\sum_{k,l: k + l = K} \E^{(k)} \otimes \F^{(l)}}.
    \end{split}
\end{equation}
Next, applying \cref{thm:coherentmode.sum} to $\E \otimes \F$, we have
\begin{equation}
    \U^{B_1 B_2}_{t} \circ (\E \otimes \F) \circ {\U^{A_1 A_2}_{t}}^{\dag} = \sum_{K} \e{-iKt} \, (\E \otimes \F)^{(K)}
\end{equation}
for all $t \in \R$.
Therefore, we arrive at
\begin{equation}
    (\E \otimes \F)^{(K)} = \sum_{k,l: k + l = K} \E^{(k)} \otimes \F^{(l)}.
\end{equation}
\end{proof}

We shall show a kind of additivity of channel modes.

\begin{proposition}{}{coherentmode.composition.mode}
    Any $\E \in \L(B \to C)$ and $\F \in \L(A \to B)$ satisfies
    \begin{equation}
        (\E \circ \F)^{(K)} = \sum_{k,l: k + l = K} \E^{(k)} \circ \F^{(l)}.
    \end{equation}
\end{proposition}

\begin{proof}
Using ${\U^{B}_{t}}^{\dag} \circ \U^{B}_{t} = \id_{B}$,
\begin{equation}
    \begin{split}
        \U^{C}_{t} \circ (\E \circ \F) \circ {\U^{A}_{t}}^{\dag} &= \pab{\U^{C}_{t} \circ \E \circ {\U^{B}_{t}}^{\dag}} \circ \pab{\U^{B}_{t} \circ \F \circ {\U^{A}_{t}}^{\dag}} \\
        \Explain{\text{\cref{thm:coherentmode.sum}}} &= \pab{\sum_{k} \e{-ikt} \, \E^{(k)}} \circ \pab{\sum_{l} \e{-ilt} \ \F^{(l)}} \\
        &= \sum_{k,l} \e{-i (k + l) t} \ \E^{(k)} \circ \F^{(l)} \\
        &= \sum_{K} \e{-iKt} \bab{\sum_{k,l: k + l = K} \E^{(k)} \circ \F^{(l)}}.
    \end{split}
\end{equation}
Now, the desired relation directly follows in the same way as in the proof of \cref{thm:coherentmode.tensor-product.mode}.
\end{proof}

Finally, we discuss a proposition claiming that nonzero modes combine additively under tensor products.
Namely, if individual channels carry modes $k_i$, then their tensor product carries the total mode $\sum_i k_i$.
This nonvanishing statement is nontrivial because, even when several decompositions yield the same total mode, the contribution from the chosen modes is shown to be never canceled accidentally.

\begin{proposition}{}{coherentmode.tensor-product.mode.neq0}
    For all $\E_{i} \in \L(A_{i} \to B_{i})$, if $\bigotimes_i \E_i^{(k_i)}\neq O$ holds, then
    \begin{equation}
        \bab{\bigotimes_i \E_i}^{(\sum_i k_i)}\neq O.
    \end{equation}
\end{proposition}

\begin{proof}
Owing to \cref{thm:coherentmode.E0=J0}, it suffices to derive
\begin{equation}
    \bab{J_{\bigotimes_{i} \E_{i}}}^{\pab{\sum_{i} k_{i}}}\neq O.
\end{equation}
This relation is directly confirmed by using \cref{thm:coherentmode.tensor-product.mode.state.neq0,thm:coherentmode.Choi.equivalence} and the multiplicativity of the Choi matrix $J_{\Lambda} \otimes J_{\Gamma} = J_{\Lambda \otimes \Gamma}$ as
\begin{equation}
    \bab{J_{\bigotimes_{i} \E_{i}}}^{\pab{\sum_{i} k_{i}}} = \bab{\bigotimes_{i} J_{\E_{i}}}^{\pab{\sum_{i} k_{i}}} = \sum_{\{l_{i}\}_{i}: \sum_{i} l_{i} = \sum_{i} k_{i}} \bigotimes_{i} J_{\E_{i}}^{(l_{i})} \neq O.
\end{equation}
\end{proof}

\subsubsection{Properties of modes of asymmetry and a set of resonant coherent modes} \label{sec:coherentmode.properties.DC}

Here, we prove properties of the modes of asymmetry $\D$ and a set of resonant coherent modes $\calC$.

First, the asymmetry modes of multiple channels do not depend on the order of the arguments.

\begin{lemma}{}{coherentmode.D.permutation}
    For all $\E_{i} \in \L(A_{i} \to B_{i})$ and any permutation $\sigma$ of $\{1,\dots,n\}$,
    \begin{equation}
        \D(\E_1,\dots,\E_n) = \D\pab{\E_{\sigma(1)}, \dots, \E_{\sigma(n)}}.
    \end{equation}
\end{lemma}

\begin{proof}
Follows directly from the definition of the multiple channel modes of asymmetry (\cref{thm:coherentmode.multiple-D.definition}) and $\sum_{i=1}^{n} k_i = \sum_{i=1}^{n} k_{\sigma(i)}$.
\end{proof}

The addition of covariant channels does not affect the set of modes of asymmetry, since a covariant channel has only zero modes.
This is also consistent with the intuition that covariant operations do not increase resources.

\begin{lemma}{}{coherentmode.cov.removal}
    For all $\E_{i} \in \L(A_{i} \to B_{i})$ and $\Lambda_{j}^{(\cov)} \in \freeO_{\cov}(C_{j} \to D_{j})$,
    \begin{equation}
        \D\pab{\E_1, \dots, \E_n, \Lambda_{1}^{(\cov)}, \dots, \Lambda_{m}^{(\cov)}} = \D(\E_1, \dots, \E_n).
    \end{equation}
\end{lemma}

\begin{proof}
Since the set of the modes of asymmetry of a covariant channel consists of only 0; $\D\pab{\Lambda_j^{(\cov)}}=\{ 0\}$, we have
\begin{equation}
    \begin{split}
        \D\pab{\E_1, \dots, \E_n, \Lambda_1^{(\cov)}, \dots, \Lambda_m^{(\cov)}} &= \set{\sum_{i=1}^{n} k_i + \sum_{j=1}^{m} l_j}{k_i \in \D(\E_i), \ l_j \in \D\pab{\Lambda_j^{(\cov)}}} = \D(\E_1, \dots, \E_n).
    \end{split}
\end{equation}
\end{proof}

The following proposition shows that the adaptive strategy ($\E^{\times n}$) and the parallel strategy ($\E^{\otimes n}$) are equivalent in terms of modes of asymmetry.

\begin{proposition}{}{coherentmode.multiple-Choi.equivalence}
    For all $\E \in \L(\H_{\rmin} \to \H_{\rmout})$,
    \begin{equation}
        \D(\E^{\times n}) = \D\pab{J_{\E}^{\otimes n}} = \D(\E^{\otimes n}).
    \end{equation}
\end{proposition}

\begin{proof}
Since the parallel strategy is a subset of the adaptive strategy, the inclusion $\D(\E^{\times n}) \supseteq \D(\E^{\otimes n})$ is immediate.

The reverse inclusion $\D(\E^{\times n}) \subseteq \D(\E^{\otimes n})$ is shown as
\begin{equation}
    \begin{split}
        \D(\E^{\times n}) &= \set{\sum_{i=1}^{n} k_i}{i = 1,\dots,n, \ \E^{(k_{i})} \neq O} \\
        &= \set{\sum_{i=1}^{n} k_i}{\bigotimes_{i=1}^{n} \E^{(k_{i})} \neq O} \\
        \Explain{\text{\cref{thm:coherentmode.tensor-product.mode.neq0}}} &\subseteq \set{\sum_{i=1}^{n} k_i}{\bab{\E^{\otimes n}}^{\pab{\sum_{i} k_i}} \neq O} \\
        &= \D(\E^{\otimes n}).
    \end{split}
\end{equation}
\end{proof}

The following proposition shows that the set of modes of asymmetry of multiple copies of a channel remains in the set of resonant coherent modes of this channel.

\begin{proposition}{}{coherentmode.D<C}
    For all $\E \in \L(\H_{\rmin} \to \H_{\rmout})$ and $n \in \N$,
    \begin{equation}
        \D(\E^{\times n}) \subseteq \calC(\E).
    \end{equation}
\end{proposition}

\begin{proof}
This relation directly follows from the definition of the modes of asymmetry and resonant coherent modes (\cref{thm:coherentmode.multiple-D.definition,thm:coherentmode.C.definition}):
\begin{equation}
           \D(\E^{\times n}) = \set{\sum_{a=1}^{\vab{\D(\E)}} n_a k_a}{n_a \in \N_{0}, \ k_{a} \in \D(\E),\ \sum_{a} n_a = n} 
        \subseteq \set{\sum_{a=1}^{\vab{\D(\E)}} n_a k_a}{n_a \in \N_{0}, \ k_{a} \in \D(\E)} 
        = \calC(\E).
    \end{equation}
\end{proof}

The next proposition states that, to verify the inclusion $\calC(\E_1)\subseteq \calC(\E_2)$, it suffices to check the generators $\D(\E_1)$ instead of $\calC(\E_1)$.

\begin{proposition}{}{coherentmode.CCDC}
    For all $\E_{1} \in \L(A_{1} \to B_{1})$ and $\E_{2} \in \L(A_{2} \to B_{2})$, $\calC(\E_1) \subseteq \calC(\E_2)$ holds if and only if $\D(\E_1) \subseteq \calC(\E_2)$ holds.
\end{proposition}

\begin{proof}
Since $\D(\E) \subseteq \calC(\E)$ by definition, $\calC(\E_1) \subseteq \calC(\E_2) \implies \D(\E_1) \subseteq \calC(\E_2)$ is immediate.
Thus, it suffices to show $\D(\E_1) \subseteq \calC(\E_2) \implies \calC(\E_1) \subseteq \calC(\E_2)$.

We prove it by contradiction.
Assume, to the contrary, that both $\calC(\E_1) \nsubseteq \calC(\E_2)$ and $\D(\E_1) \subseteq \calC(\E_2)$ holds.
The first relation $\calC(\E_1) \nsubseteq \calC(\E_2)$ means that
\begin{equation}
    \exists \{n_a\}_{a} \subseteq \N_{0}, \ \exists \{k_{1,a}\}_{a} \subseteq \calC(\E_1), \st \sum_{a} n_a k_{1,a} \notin \calC(\E_2). \label{eq:coherentmode.CCDC}
\end{equation}
On the other hand, the definition of $\calC(\E_{1})$ reads
\begin{equation}
    \forall k_{1,a} \in \calC(\E_1), \ \exists \Bab{n_b^{(a)}}_{b} \subseteq \N_{0}, \ \exists \Bab{k_{1,b}^{(a)}}_{b} \subseteq \D(\E_1), \st k_{1,a} = \sum_{b} n_b^{(a)} k_{1,b}^{(a)}.
\end{equation}
Using the second relation $\D(\E_1) \subseteq \calC(\E_2)$ in the assumption, for any $\{n_a\}_{a} \subseteq \N_{0}$ and $\{k_{1,a}\}_{a} \subseteq \calC(\E_1)$ we have
\begin{equation}
    \sum_{a} n_a k_{1,a} = \sum_{a} n_a \sum_{b} n_b^{(a)} k_{1,b}^{(a)} = \sum_{a} n_a \sum_{b} n_b^{(a)} \sum_{c} m_c^{(a,b)} l_{2,c}^{(a,b)} = \sum_{a} \sum_{b} \sum_{c} n_a n_b^{(a)} m_c^{(a,b)} l_{2,c}^{(a,b)} \in \calC(\E_2),
\end{equation}
which contradicts \cref{eq:coherentmode.CCDC}.
Here, we introduce $l_{2,c}^{(a,b)}$ and expand $k_{1,b}^{(a)}$ such that
\begin{equation}
    \forall k_{1,b}^{(a)} \in \D(\E_1), \ \exists \Bab{m_c^{(a,b)}}_{c} \subseteq \N_{0}, \ \exists \Bab{l_{2,c}^{(a,b)}}_{c} \subseteq \D(\E_2), \st k_{1,b}^{(a)} = \sum_{c} m_c^{(a,b)} l_{2,c}^{(a,b)}.
\end{equation}
\end{proof}

Finally, we show that the set of modes of asymmetry is monotone under free super-operations.
In other words, free super-operations (covariant combs) alone cannot create a new mode that is absent from the input channels.

\begin{theorem}{monotonicity of channel modes of asymmetry}{coherentmode.monotonicity}
    For all covariant comb $\Theta_{\cov}$,
    \begin{equation}
        \D(\E_1, \dots, \E_{n}) \supseteq \D(\Theta_{\cov}(\E_1, \dots, \E_{n})).
    \end{equation}
\end{theorem}

We prove this theorem using several lemmas.
We begin by establishing monotonicity under tensor products.

\begin{lemma}{Monotonicity of $\D$ for one tensor product}{coherentmode.tensor-product.monotonicity}
    For all linear maps $\E$ and $\F$,
    \begin{equation}
        \D(\E, \F) \supseteq \D(\E \otimes \F).
    \end{equation}
\end{lemma}

This means that any mode obtained through tensor product can always be expressed as a sum of modes possessed by individual channels; no new mode is generated.

\begin{proof}
Using \cref{thm:coherentmode.tensor-product.mode}, we have
\begin{equation}
    \begin{split}
        \D(\E \otimes \F) =& \set{K}{(\E \otimes \F)^{(K)} \neq O} \\
        \Explain{\text{\cref{thm:coherentmode.tensor-product.mode}}} =& \set{K}{\sum_{k,l: k + l = K} \E^{(k)} \otimes \F^{(l)} \neq O} \\
        \Explain{\textstyle \sum_{i} \Lambda_{i} \otimes \Gamma_{i} \neq O \implies \exists i, \st \Lambda_{i} \otimes \Gamma_{i} \neq O} \subseteq& \set{K}{k + l = K,\ \E^{(k)} \otimes \F^{(l)} \neq O} \\
        =& \set{k + l}{\E^{(k)} \neq O,\ \F^{(l)} \neq O} \\
        =& \D(\E, \F).
    \end{split}
\end{equation}
\end{proof}
This result can be extended to the case of multiple channels.

\begin{corollary}{Monotonicity of $\D$ for single tensor product in $n$-systems}{coherentmode.tensor-product.monotonicity.n-body}
    For all linear maps $\E_{i}$,
    \begin{equation}
        \D (\E_1,\dots,\E_{n-1},\E_n,\E_{n+1}) \supseteq \D (\E_1,\dots,\E_{n-1},\E_n \otimes \E_{n+1}).
    \end{equation}
\end{corollary}

\begin{proof}
By \cref{thm:coherentmode.multiple-D.definition},
\begin{equation}
    \begin{split}
        \D (\E_1,\dots,\E_{n-1},\E_n,\E_{n+1}) =& \D(\E_1) + \dots + \D(\E_{n-1}) + \D(\E_n, \E_{n+1}) \\
        \Explain{\text{\cref{thm:coherentmode.tensor-product.monotonicity}}} \supseteq& \D(\E_1) + \dots + \D(\E_{n-1}) + \D(\E_n \otimes \E_{n+1}) \\
        =& \D (\E_1,\dots,\E_{n-1},\E_n \otimes \E_{n+1}).
    \end{split}
\end{equation}
\end{proof}

The monotonicity of the modes of asymmetry also holds for composition.

\begin{lemma}{Monotonicity of $\D$ for single composition}{coherentmode.composition.monotonicity}
    For all linear maps $\E$ and $\F$,
    \begin{equation}
        \D(\E, \F) \supseteq \D(\E \circ \F).
    \end{equation}
\end{lemma}

\begin{proof}
This is shown in the same manner as the proof of \cref{thm:coherentmode.tensor-product.monotonicity}, by using \cref{thm:coherentmode.composition.mode} and related results.
\end{proof}

\begin{corollary}{Monotonicity for single composition in $n$-systems}{coherentmode.composition.monotonicity.n-body}
    Let $\E_{i}$ be linear maps.
    Then the following holds.
    \begin{equation}
        \D (\E_1,\dots,\E_{n-1},\E_n,\E_{n+1}) \supseteq \D (\E_1,\dots,\E_{n-1},\E_n \circ \E_{n+1}).
    \end{equation}
\end{corollary}

\begin{proof}
As in the proof of \cref{thm:coherentmode.tensor-product.monotonicity.n-body}, this follows from \cref{thm:coherentmode.multiple-D.definition,thm:coherentmode.composition.monotonicity}.
\end{proof}

Using the above results, we prove \cref{thm:coherentmode.monotonicity}.

\begin{proof}[Proof of \cref{thm:coherentmode.monotonicity}]
By definition of covariant comb, $\Theta_{\cov}$ can be written using some covariant channels $\{\Lambda_{i}\}_{i=0}^{n} \subseteq \freeO_{\cov}$ as
\begin{equation}
    \Theta_{\cov}(\E_1, \dots, \E_n) \coloneqq \Lambda_{n} \circ (\id_{R_{n}} \otimes \, \E_{n}) \circ \Lambda_{n-1} \circ \dots \circ \Lambda_{1} \circ (\id_{R_{1}} \otimes \, \E_{1}) \circ \Lambda_{0}.
\end{equation}
Therefore,
\begin{equation}
    \begin{split}
        \D(\Theta_{\cov}(\E_1, \dots, \E_{n})) =& \D(\Lambda_{n} \circ (\id_{R_{n}} \otimes \, \E_{n}) \circ \Lambda_{n-1} \circ \dots \circ \Lambda_{1} \circ (\id_{R_{1}} \otimes \, \E_{1}) \circ \Lambda_{0}) \\
        \Explain{\text{\cref{thm:coherentmode.composition.monotonicity.n-body}}} \subseteq& \D(\Lambda_{n}, \id_{R_{n}} \otimes \, \E_{n}, \Lambda_{n-1}, \dots, \Lambda_{1}, \id_{R_{1}} \otimes \, \E_{1}, \Lambda_{0}) \\
        \Explain{\text{\cref{thm:coherentmode.tensor-product.monotonicity.n-body}}} \subseteq& \D(\Lambda_{n}, \id_{R_{n}}, \E_{n}, \Lambda_{n-1}, \dots, \Lambda_{1}, \id_{R_{1}}, \E_{1}, \Lambda_{0}) \\
        \Explain{\text{\cref{thm:coherentmode.cov.removal}}} =& \D(\E_{n}, \dots, \E_{1}) \\
        \Explain{\text{\cref{thm:coherentmode.D.permutation}}} =& \D(\E_{1}, \dots, \E_{n}).
    \end{split}
\end{equation}
\end{proof}

\newpage
\section{Approximating a coherent unitary channel with a many-body ladder system} \label{sec:Aberg}

In this section, we introduce a protocol for approximating a unitary channel by using ladder systems as auxiliary systems.
To this end, we extend the method introduced by \textcite{Aberg2014catalytic}, which approximates target systems with $U(1)$ symmetry (i.e., its energy level spacings are integer multiples of a fixed value) by using an infinite-dimensional ladder, to the case with arbitrary energy spectra by using only finite-dimensional many-body ladders.
This approximation protocol plays a key role in our main results.

\subsection{Background and main theorem}

Under $U(1)$ symmetry or $\R$-translation symmetry, a coherent unitary channel $\V$ generally cannot be implemented on the target system alone by covariant operations.
However, by supplying a suitable coherent auxiliary state and applying a global covariant channel, one can approximate the desired action on the target system with arbitrary precision.

This strategy---approximating a desired operation under some symmetry by employing an auxiliary system---has a long history \cite{Aharonov1967charge, Bartlett2007reference, Ozawa2002conservative, Kitaev2004superselection, Aberg2014catalytic, Korzekwa2016extraction}.
Among these works, we focus on the infinite-ladder construction proposed by \textcite{Aberg2014catalytic}.
In \AA berg's construction, the auxiliary system is an infinite ladder with equally spaced energy levels.
Each transition of the target system is accompanied by an opposite shift of the auxiliary ladder, which compensates for the target energy change.
In this way, the global operation respects energy conservation while its reduced action on the target approximates the desired unitary channel.

\AA berg's construction is tailored to the case where the target Hamiltonian has commensurate energy gaps: all energy differences are integer multiples of a common energy unit.
Then each energy change of the target can be compensated by an integer shift of a single equally spaced auxiliary ladder.
This approach is no longer possible for a generic Hamiltonian, whose energy gaps may be incommensurate.
In such a case, one ladder spacing cannot represent all required energy changes.
Here we overcome this limitation by using multiple ladders, which applies to arbitrary finite-dimensional target Hamiltonians.

The following theorem is the main claim of this section.
Its counterpart to the single-ladder case is shown in \textcite[Sec.~2]{Aberg2014catalytic}.

\begin{theorem}{Approximation of a unitary channel using multiple ladders}{Aberg.extended.main}
    Let $\V = V \, (\cdot) \, V^{\dag} \in \L(S \to S)$ be a coherent unitary channel.
    For any positive constant $\epsilon > 0$, there exist a finite-dimensional system $E$, a coherent state $\eta_E \in \L(E)$ on $E$, and a covariant channel $\Lambda_{\cov}: \L(S) \times \L(E) \to \L(S)$ such that
    \begin{equation}
        \Vab{\V - \Lambda_{\cov}(\cdot;\eta_E)}_{\diamond} \le \epsilon.
    \end{equation}
    Moreover, when $S$, $H_{\rmin}$, $H_{\rmout}$, and $\epsilon$ are fixed, one can choose a single pair $(E,\eta_E)$ that approximates any unitary channel $\V$.
    In other words, $E$ and $\eta_E$ can be taken independently of the particular target $\V\in \L(S \to S)$.
\end{theorem}

\begin{figure}[htbp]
    \centering
    \includegraphics[width=\linewidth]{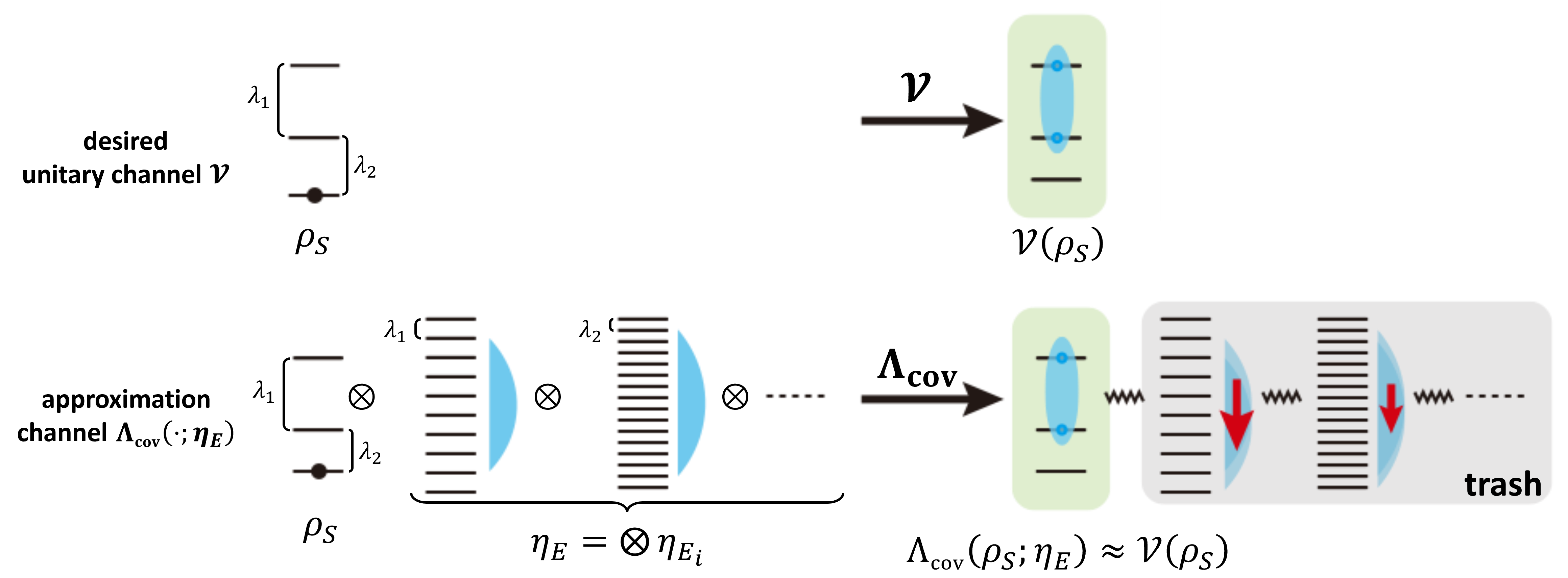}
    \caption{\textbf{Conceptual sketch of the main theorem.} (Top) State transformation under the target unitary channel $\V$. (Bottom) Approximation by a covariant channel: We employ a broad coherent auxiliary state $\eta_E$ and apply a covariant channel $\Lambda_{\cov}$ that respects the conservation law on the total system. The back-action on $E$ compensates the energy change in the target system, which maintains the energy conservation of the global operation.}
    \label{fig:Aberg.main-theorem}
\end{figure}

This theorem shows that one can approximate the desired unitary while preserving the total energy by absorbing the target-system energy change into back-action on the auxiliary (see \cref{fig:Aberg.main-theorem}).
When the auxiliary state $\eta_E$ has a broad support, the change in $\eta_E$ after the operation is small, which reduces the approximation error.

Our construction is based on the same core idea as \textcite{Aberg2014catalytic}, but differs in scope and its technical implementation:
\begin{itemize}
    \item \textbf{Target Hamiltonian}: \AA berg's model covers only Hamiltonians with all energy differences as integer multiples of a common energy unit (the $U(1)$ case). Our construction applies to Hamiltonians with arbitrary real spectra.
    \item \textbf{Number of auxiliary systems}: \AA berg uses only a single ladder. We use multiple ladders (a finite tensor product of ladders) to adopt general energy changes. The number of ladders is finite and can be bounded by $\dim(S)^2$.
    \item \textbf{Dimension of Hilbert space of auxiliary systems}: \AA berg uses a two-sided infinite ladder and a semi-infinite ladder.
    We approximate a given channel with finite-dimensional ladders.
\end{itemize}

\subsection{Construction of ladder systems and covariant channels} \label{sec:Aberg.ELambda.construction}

We write the spectral decompositions of the input and output Hamiltonians of $S$ as
\begin{gather}
    H_{\rmin} = \sum_{k=1}^{d_S} \lambda_k^{(\rmin)} \ketbra{\phi_k}{\phi_k},\\
    H_{\rmout} = \sum_{k'=1}^{d_S} \lambda_{k'}^{(\rmout)} \ketbra{\psi_{k'}}{\psi_{k'}},
\end{gather}
where we denoted $d_S \coloneqq \dim S$.

For later convenience, we shift $H_{\rmout}$ by a constant in the following manner.
Take indices $k_0,k'_0$ such that $\braket[3]{\psi_{k'_0}}{V}{\phi_{k_0}}\neq 0$.
Since $V$ is a coherent unitary, such indices always exist.
Then we replace the output Hamiltonian $H_{\rmout}$ by $H'$ such that
\begin{equation}
    H' \coloneqq \sum_{k'=1}^{d_S} \lambda'_{k'}\ketbra{\psi_{k'}}{\psi_{k'}},\qq{}
    \lambda'_{k'}\coloneqq \lambda_{k'}^{(\rmout)}-\pab{\lambda_{k'_0}^{(\rmout)}-\lambda_{k_0}^{(\rmin)}}. \label{eq:Aberg.Hamiltonian.shift}
\end{equation}
After this replacement of the origin, $V$ always has 0-mode as its resonant coherent mode: $0\in\calC\pab{V;H_{\rmin}\to H'}$.
This replacement is covariant because it shifts all energies by the same constant.

In the remainder of this subsection, we construct a suitable auxiliary system $E$ and a covariant channel emulating the desired unitary channel $\V$.
Roughly speaking, we construct auxiliary systems $E_i$ with ladder-like energy levels, whose energy level spacings meet all possible energy changes induced by $\V$.
To this end, we first construct a set of real numbers $K_V$, which determines the energy level spacings of ladders, and then construct a covariant channel $\Lambda_{SE}$ by using partial isometries $W_{\boldsymbol{\xi}}$ and $P_{\boldsymbol{\xi}}$.
The last two subsections of this section are devoted to evaluating the error of the constructed channel from the desired unitary channel $\V$.

\bigskip

Before constructing ladders, we define a set of integer-linearly independent numbers $K_V=\{\kappa_i\}_i$ associated with $V$.

\begin{definition}{Construction of a set of integer-linearly independent numbers associated with $V$ and corresponding nonzero coefficients}{Aberg.Kc.construction}
    Consider a Hamiltonian after replacement \cref{eq:Aberg.Hamiltonian.shift}.
    Associated with this Hamiltonian, we define a set of real numbers $K_V=\{\kappa_i\}_i\subseteq \R\setminus\{0\}$ in the following recursive procedure:
    \begin{enumerate}
        \item We first fix $k_\star,k'_\star$ satisfying $\braket[3]{\psi_{k'_\star}}{V}{\phi_{k_\star}}\neq 0$ and $\lambda'_{k'_\star}\neq \lambda_{k_\star}^{(\rmin)}$. 
        Then, denote their nonzero energy difference $\lambda'_{k'_\star}-\lambda_{k_\star}^{(\rmin)}$ by $\kappa_1$ and initialize the set $K_V$ by $K_V\coloneqq\{\kappa_1\}$.
        \item Iterate over all pairs $(k,k')\neq(k_\star,k'_\star)$ with $\braket[3]{\psi_{k'}}{V}{\phi_k}\neq 0$, update $K_V$ according to the following rule:
        If $\lambda'_{k'}-\lambda_k^{(\rmin)}$ cannot be expressed as an integer linear combination of the present $K_V$ (i.e., $\sum_{i=1}^{\vab{K_V}}c_i^{(V)}\kappa_i$ with an integer tuple $\Bab{c_i^{(V)}}_{i=1}^{\vab{K_V}}\subseteq\Z$), then define
        $\kappa_{\vab{K_V}+1}\coloneqq\lambda'_{k'}-\lambda_k^{(\rmin)}$ and add $\kappa_{\vab{K_V}+1}$ to $K_V$.
    \end{enumerate}

    We also define integers $c_i^{(V)}(k\to k')$ for each $i=1,\dots,\vab{K_V}$ and $k,k'=1,\dots,d$ such that (i) if $\braket[3]{\psi_{k'}}{V}{\phi_k}\neq 0$, then we expand this value by $K_V$ with integer coefficients as
    \begin{gather}
        \lambda'_{k'}-\lambda_k^{(\rmin)}=\sum_{i=1}^{\vab{K_V}}c_i^{(V)}(k\to k')\kappa_i,\label{eq:Aberg.Kc.construction.c-equation}
    \end{gather}
    and define $c_i^{(V)}(k\to k')$ for each $i$ as this expansion coefficient,
    (ii)  if $\braket[3]{\psi_{k'}}{V}{\phi_k} = 0$, then we define $c_i^{(V)}(k\to k')\coloneqq 0$ for all $i$.

\end{definition}

The set $K_V$ characterizes energy changes induced by $V$ from $H_{\rmin}$ to $H_{\rmout}$, which is connected to the set of coherent modes (\cref{sec:coherent modes}) as $\calC(V;H_{\rmin}\to H_{\rmout})=\operatorname{span}_{\Z}K_V$.
For example, if $V$ is the Hadamard gate and both input and output spectra are $\{0,1\}$, the change set $\{-1,0,1\}$ is generated by $\{1\}$, so $K_V=\{1\}$.
If the spectra are $\{0,1\}$ and $\{0,\sqrt{2}\}$, then the changes are $\{-1,0,\sqrt{2}-1,\sqrt{2}\}$, so one can take $K_V=\{-1,\sqrt{2}\}$.
We note that this choice of $K_V$ is not unique:
Choices such as $K=\{1,\sqrt{2}\}$ or $K=\{\sqrt{2}-1,\sqrt{2}\}$ also generate $\{-1,0,\sqrt{2}-1,\sqrt{2}\}$. 
This arbitrariness does not matter to the subsequent arguments, and any $K_V$ satisfying $\calC(V;H_{\rmin}\to H_{\rmout})=\operatorname{span}_{\Z}K_V$ leads to the same results.

We put several remarks on the arbitrariness in choosing $K_V$.
First, if $c_{\rmmax}^{(V)}\le 0$, we can replace $K_V$ and $\Bab{c_i^{(V)}(k\to k')}_{i,k,k'}$ such that $c_{\rmmax}^{(V)}\coloneqq\max_{i,k,k'}c_i^{(V)}(k\to k')>0$ and $c_{\rmmin}^{(V)}\coloneqq\min_{i,k,k'}c_i^{(V)}(k\to k')<0$ by flipping the sign of one $\kappa_i$ and corresponding positive coefficients by their negatives.
A similar replacement exists for $c_{\rmmin}^{(V)}\ge 0$.

For the single pair $(E,\eta_E)$ statement in \cref{thm:Aberg.extended.main}, remove the $V$-dependent condition $\braket[3]{\psi_{k'}}{V}{\phi_k}\neq 0$ from the above construction and define a set $K$ by considering all $k,k'$. Redefine $K$ and $\Bab{c_i^{(V)}(k\to k')}_{i,k,k'}$ so that $c_{\rmmax}^{(V)}>0$ and $c_{\rmmin}^{(V)}<0$.

The tensor products of systems accompany the following scaling behaviors of $K_V$ and $c$:
\begin{proposition}{Tensor-product scaling of $K_V$, $c_{\rmmax}^{(V)}$, and $c_{\rmmin}^{(V)}$}{Aberg.Kc.construction.many-body-remark}
    For any $m\in\N$, the corresponding quantities for $V^{\otimes m}$ are
    \begin{gather}
        K_{V^{\otimes m}}=K_V, \\
        c_{\rmmax}^{\pab{V^{\otimes m}}}=m c_{\rmmax}^{(V)}, \\
        c_{\rmmin}^{\pab{V^{\otimes m}}}=m c_{\rmmin}^{(V)}.
    \end{gather}
\end{proposition}

Now, extending the ladder system introduced by \textcite[Sec.~4]{Aberg2014catalytic} to multiple ladder settings, we construct ladder systems $E_i$ and their composition $E$.
For later use, we also define their infinite-dimensional counterparts $E_i^{(\infty)}$ and $E^{(\infty)}$.

\begin{definition}{Construction of multiple ladder systems}{Aberg.E.construction}
    Let $L\in\N$, and let $K_V = \{\kappa_{i}\}_{i}, c_{\rmmax}^{(V)}, c_{\rmmin}^{(V)}$ be those defined in \cref{thm:Aberg.Kc.construction}.
    For each $i=1,\dots,\vab{K_V}$, we define a ladder system $E_i=E_i(L)$ with $\pab{L+c_{\rmmax}^{(V)}-c_{\rmmin}^{(V)}+1}$-dimensional orthonormal basis
    $\{\ket{a_{i,j}}\}_{j=-c_{\rmmax}^{(V)}}^{L-c_{\rmmin}^{(V)}}$, whose Hamiltonian is $H_i=\kappa_i\sum_{j=-c_{\rmmax}^{(V)}}^{L-c_{\rmmin}^{(V)}}j\ketbra{a_{i,j}}{a_{i,j}}$.
    We define their composite ladder system $E$ as $E\coloneqq\bigotimes_{i=1}^{\vab{K_V}}E_i$, whose Hamiltonian is expressed as $H_E\coloneqq\sum_{i=1}^{\vab{K_V}}H_i\otimes I_{\bar{i}}$.

    Correspondingly, we define an infinite-dimensional ladder system $E_i^{(\infty)}$ with basis $\{\ket{a_{i,j}}\}_{j\in\Z}$, whose Hamiltonian is given by
    $H_i^{(\infty)}=\kappa_i\sum_{j\in\Z}j\ketbra{a_{i,j}}{a_{i,j}}$.
   Their composite ladder system is again defined as
    $E^{(\infty)}\coloneqq\bigotimes_{i=1}^{\vab{K_V}}E_i^{(\infty)}$
    with Hamiltonian
    $H_E^{(\infty)}\coloneqq\sum_{i=1}^{\vab{K_V}}H_i^{(\infty)}\otimes I_{\bar{i}}$.
\end{definition}

As seen below, $L$ determines the maximal width available for the coherent auxiliary state.
For each $i$, $E_i$ is an $\pab{L+c_{\rmmax}^{(V)}-c_{\rmmin}^{(V)}+1}$-level ladder system with equal energy level spacing $\kappa_i$.
Their tensor product $E$ generally has non-equal energy level spacings, which allow us to represent general energy changes of arbitrary $V$.
The systems $E_i^{(\infty)}$ and $E^{(\infty)}$ are obtained by extending the bounded index range $\bab{-c_{\rmmax}^{(V)},L-c_{\rmmin}^{(V)}}$ to $\Z$.

We next introduce partial isometries, with which we build the desired covariant channels.
We first consider partial isometries on infinite-dimensional ladder systems, and then introduce those on finite-dimensional ladder systems as their restrictions.

\begin{definition}{Construction of operators $W_{\bm\xi}$ and $P_{\bm\xi}$}{Aberg.WP.construction}
    For a $\vab{K_V}$-dimensional integer vector $\bm\xi=(\xi_1,\dots,\xi_{\vab{K_V}})\in\Z^{\vab{K_V}}$, we define partial isometries $W_{\bm\xi},P_{\bm\xi}\in\L\pab{SE^{(\infty)}}$ as
    \begin{gather}
        W_{\bm\xi} \coloneqq \sum_{k,k'=1}^{d_S} \ketbra{\psi_{k'}}{\psi_{k'}} V \ketbra{\phi_k}{\phi_k} \otimes \bigotimes_{i=1}^{\vab{K_V}} \ketbra{a_{i,\xi_i-c_i^{(V)}(k\to k')}}{a_{i,\xi_i}}, \\
        P_{\bm\xi} \coloneqq I_S \otimes \bigotimes_{i=1}^{\vab{K_V}} \ketbra{a_{i,\xi_i}}{a_{i,\xi_i}}.
    \end{gather}
\end{definition}

$W_{\bm\xi}$ changes the energy of the target system from $\lambda_k^{(\rmin)}$ to $\lambda'_{k'}$, while changing the energy of each auxiliary system from $\sum_i\kappa_i\xi_i$ to $\sum_i\kappa_i\pab{\xi_i-c_i^{(V)}(k\to k')}$.
By construction, the energy change in the auxiliary system is equal to the minus of the energy change in the target system
\begin{equation}
    -\sum_i\kappa_ic_i^{(V)}(k\to k')=-\pab{\lambda'_{k'}-\lambda_k^{(\rmin)}},
\end{equation}
which confirms the energy conservation of the entire system.
Namely, $W_{\bm\xi}$ mimics $V$ under the energy conservation condition by using auxiliary ladder systems for absorbing back-action.
$P_{\bm\xi}$ is the projector onto the subspace where the auxiliary state is $\bigotimes_i\ket{a_{i,\xi_i}}$.

We naturally regard the operators $W_{\bm\xi},P_{\bm\xi}\in\L\pab{SE^{(\infty)}}$ defined in \cref{thm:Aberg.WP.construction} for $\bm\xi \in \bab{0,L}^{\vab{K_V}}$ and $\bm\xi \in \bab{-c_{\rmmax}^{(V)},L-c_{\rmmin}^{(V)}}^{\vab{K_V}}$ as operators in $\L(SE)$ by restricting their domain.

Using these partial isometries, we define channels on $SE$ and $SE^{(\infty)}$.

\begin{definition}{Construction of covariant channels (The single-ladder counterpart of this construction is given in \textcite[Sec.~2.3]{Aberg2014catalytic})}{Aberg.channel.construction}
    We first define Kraus operators $K_1, K_{2,k}\ (k=1,\dots,d_S)$ on $SE$ as
    \begin{gather}
        K_1 \coloneqq \sum_{\bm\xi \in [0, L]^{\vab{K_V}}} W_{\bm\xi}, \\
        K_{2,k} \coloneqq \ketbra{\psi}{\phi_k} \sum_{\bm\xi \in \bab{-c_{\rmmax}^{(V)}, L -c_{\rmmin}^{(V)}}^{\vab{K_V}} \setminus [0, L]^{\vab{K_V}}} P_{\bm\xi},
    \end{gather}
    where $\psi$ is an eigenstate of $H_{\rmout}$.

    Similarly to $K_1$, we also define a Kraus operator $K'$ on $SE^{(\infty)}$ as
    \begin{equation}
        K'\coloneqq\sum_{\bm\xi\in\Z^{\vab{K_V}}}W_{\bm\xi}=\sum_{k,k'=1}^{d_S}\ketbra{\psi_{k'}}{\psi_{k'}}V\ketbra{\phi_k}{\phi_k}\otimes\bigotimes_{i=1}^{\vab{K_V}}\Delta_i^{-c_i^{(V)}(k\to k')}.
    \end{equation}
    Here $\Delta_i\coloneqq\sum_{j\in\Z}\ketbra{a_{i,j+1}}{a_{i,j}}$ is the one-step raising shift operator.

    Using these Kraus operators, we define quantum channels $\Lambda_{SE}\in\L(SE\to S)$ and $\Lambda_{SE^{(\infty)}}\in\L\pab{SE^{(\infty)}\to S}$ as
    \begin{gather}
        \Lambda_{SE}\coloneqq\Tr_E\bab{K_1(\cdot)K_1^{\dag}+\sum_{k=1}^{d_S}K_{2,k}(\cdot)K_{2,k}^{\dag}},\\
        \Lambda_{SE^{(\infty)}}\coloneqq\Tr_{E^{(\infty)}}\bab{K'(\cdot)K'^{\dag}}.
    \end{gather}
\end{definition}

The fact that these operators are indeed Kraus operators is shown later.

\begin{figure}[htbp]
    \centering
    \includegraphics[width=0.8\linewidth]{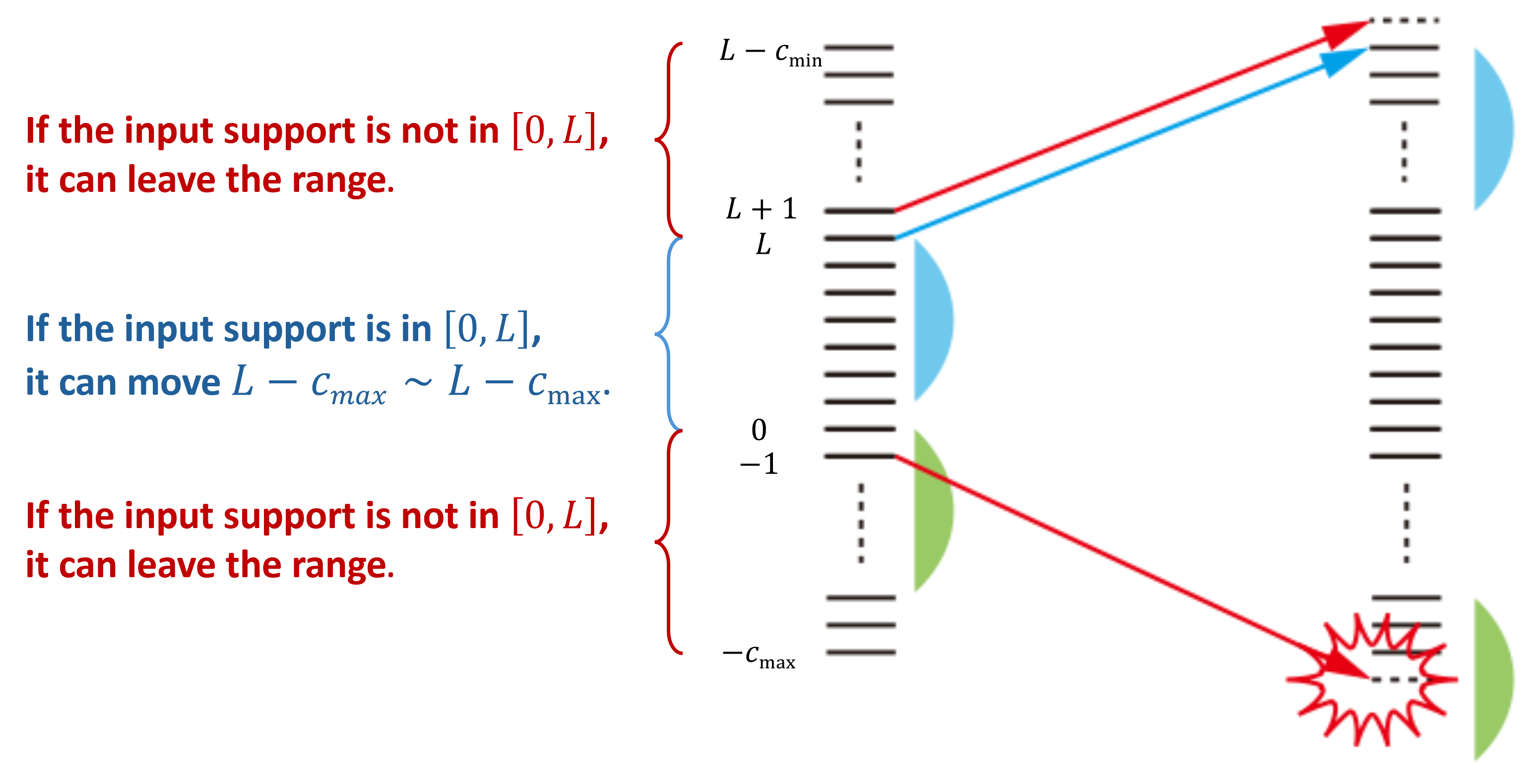}
    \caption{\textbf{Action of Kraus operators in the finite-dimensional ladder system.} Since the auxiliary system $E$ has upper/lower bounds of energy levels, $L-c_{\rmmin}^{(V)}$ and $-c_{\rmmax}^{(V)}$. If the support of the input state is in the central region $[0,L]$ (blue), applying the energy shift corresponding to the target transition ($K_1$) keeps the auxiliary output inside the allowed range. 
    On the other hand, if the support of the input state sits near an edge of energy levels (red), the same shift leads to a state out of the range, which answers why we introduce $K_{2,k}$.}
    \label{fig:Aberg.channel.construction}
\end{figure}

Intuitively, $K_1$ realizes the same action as $V$ on the target system $S$ when the auxiliary input is supported in $[0,L]$.
Because $E$ is finite-dimensional, its spectrum has upper/lower bounds; if one applied the $V$-type shift to all inputs without $K_{2,k}$, the output could leave the allowed ladder range (see \cref{fig:Aberg.channel.construction}).
Such effects at both (top and bottom) ends of the energy levels are truncated by $K_{2,k}$, which also plays the role to satisfy the completeness condition.

$K'$ is the infinite-dimensional extension of $K_1$.
In this case, since there is no spectral boundary, the counterpart of $K_{2,k}$ is unnecessary.

We comment on the difference between $\Lambda_{SE}$ and $\Lambda_{SE^{(\infty)}}$.
The infinite-dimensional map $\Lambda_{SE^{(\infty)}}$ is mathematically easy to treat because no boundary condition appears, which simplifies the error analysis below.
However, since physical systems have maximum and minimum energies, an infinite ladder is not physically implementable.
In order to implement only auxiliary systems with finite-dimensional Hilbert spaces, we employ $\Lambda_{SE}$ built on $E$.
Although $\Lambda_{SE}$ requires additional care due to the truncation, we show below that for suitable auxiliary states $\eta_E$ these two maps coincide (\cref{thm:Aberg.channel.construction.equivalence}).

We show that the maps above are covariant channels.

\begin{lemma}{}{Aberg.channel.construction.CPTP}
    The maps $\Lambda_{SE}$ and $\Lambda_{SE^{(\infty)}}$ defined in \cref{thm:Aberg.channel.construction} are both CPTP and covariant.
\end{lemma}

\begin{proof}
The covariant property is immediate from the construction.
Thus, it remains to verify the CPTP property, i.e., that $K_1,K_{2,k}$ are Kraus operators and $K'$ is an isometry.

We first establish the orthogonality of $W_{\bm\xi},P_{\bm\xi}$:
    \begin{gather}
        W_{\bm\eta}^{\dag}W_{\bm\xi}=\delta_{\bm\xi,\bm\eta}P_{\bm\xi},\\
        P_{\bm\eta}^{\dag}P_{\bm\xi}=\delta_{\bm\xi,\bm\eta}P_{\bm\xi}.
    \end{gather}
The former relation for $W_{\bm\xi}$ is shown as
\begin{equation}
    \begin{split}
        W_{\bm{\eta}}^{\dag} W_{\bm{\xi}} &= \sum_{k,k',l,l'} \ketbra{\phi_{l}}{\phi_{l}} V^{\dag} \ket{\psi_{l'}} \delta_{l',k'} \bra{\psi_{k'}} V \ketbra{\phi_{k}}{\phi_{k}} \otimes \bigotimes_{i=1}^{\vab{K_{V}}} \ket{a_{i, \eta_{i}}} \delta_{\eta_{i} - c_{i}(l \to l'), \xi_{i} - c_{i}(k \to k')} \bra{a_{i, \xi_{i}}} \\
        \Explain{\text{(A)}} &= \sum_{k,k',l} \ketbra{\phi_{l}}{\phi_{l}} V^{\dag} \ketbra{\psi_{k'}}{\psi_{k'}} V \ketbra{\phi_{k}}{\phi_{k}} \otimes \bigotimes_{i=1}^{\vab{K_{V}}} \ket{a_{i, \eta_{i}}} \delta_{\eta_{i}, \xi_{i} - d_{i}(k \to l)} \bra{a_{i, \xi_{i}}} \\
        \Explain{\text{Completeness}} &= \sum_{k,l} \ketbra{\phi_{l}}{\phi_{l}} V^{\dag} V \ketbra{\phi_{k}}{\phi_{k}} \otimes \bigotimes_{i=1}^{\vab{K_{V}}} \ket{a_{i, \eta_{i}}} \delta_{\eta_{i}, \xi_{i} - d_{i}(k \to l)} \bra{a_{i, \xi_{i}}} \\
        \Explain{V^{\dag} V = I} &= \sum_{k,l} \ket{\phi_{l}} \delta_{l,k} \bra{\phi_{k}} \otimes \bigotimes_{i=1}^{\vab{K_{V}}} \ket{a_{i, \eta_{i}}} \delta_{\eta_{i}, \xi_{i} - d_{i}(k \to l)} \bra{a_{i, \xi_{i}}} \\
        \Explain{\text{(B)}} &= \sum_{k} \ketbra{\phi_{k}}{\phi_{k}} \otimes \bigotimes_{i=1}^{\vab{K_{V}}} \ket{a_{i, \eta_{i}}} \delta_{\eta_{i}, \xi_{i}} \bra{a_{i, \xi_{i}}} \\
        &= \delta_{\bm{\eta}, \bm{\xi}} \cdot I_{S} \otimes \bigotimes_{i=1}^{\vab{K_{V}}} \ketbra{a_{i, \xi_{i}}}{a_{i, \xi_{i}}} \\
        &= \delta_{\bm{\xi}, \bm{\eta}} P_{\bm{\xi}}.
    \end{split}
\end{equation}
Here, in (A) we defined $d_i(k\to l)\coloneqq c_i^{(V)}(k\to k')-c_i^{(V)}(l\to k')$.
In (B), we used the relation $d_i(k\to k)=0$, which comes from
\begin{equation}
    \sum_{i=1}^{\vab{K_V}}d_i(k\to k)\kappa_i=\pab{\lambda'_{k'}-\lambda_k^{(\rmin)}}-\pab{\lambda'_{k'}-\lambda_k^{(\rmin)}}=0
\end{equation}
and integer linear independence of $\{\kappa_i\}$.

The latter relation for $P_{\bm\xi}$ is shown as
\begin{equation}
    \begin{split}
        P_{\bm{\eta}}^{\dag} P_{\bm{\xi}} &= I_{S} \otimes \bigotimes_{i=1}^{\vab{K_{V}}}\delta_{\eta_{i}, \xi_{i}}  \ket{a_{i, \eta_{i}}} \bra{a_{i, \xi_{i}}}
        = \delta_{\bm{\eta}, \bm{\xi}} \cdot I_{S} \otimes \bigotimes_{i=1}^{\vab{K_{V}}} \ketbra{a_{i, \xi_{i}}}{a_{i, \xi_{i}}} 
        = \delta_{\bm{\xi}, \bm{\eta}} P_{\bm{\xi}}.
    \end{split}
\end{equation}

Using this orthogonality, we first show that $K_1,K_2$ are Kraus operators, namely, satisfy the completeness condition as
\begin{equation}
    \begin{split}
        K_{1}^{\dag} K_{1} + \sum_{k=1}^{d_{S}} K_{2,k}^{\dag} K_{2,k} &= \sum_{\bm{\xi}, \bm{\eta} \in [0,L]^{\vab{K_{V}}}} W_{\bm{\eta}}^{\dag} W_{\bm{\xi}} + \pab{\sum_{k=1}^{d_{S}} \ketbra{\phi_{k}}{\phi_{k}}} \pab{\sum_{\bm{\xi}, \bm{\eta} \in \bab{-c_{\rmmax}^{(V)}, L - c_{\rmmin}^{(V)}}^{\vab{K_{V}}} \setminus [0,L]^{\vab{K_{V}}}} P_{\bm{\eta}}^{\dag} P_{\bm{\xi}}} \\
        \Explain{\text{Orthogonality}} &= \sum_{\bm{\xi} \in [0,L]^{\vab{K_{V}}}} P_{\bm{\xi}} + \sum_{\bm{\xi} \in \bab{-c_{\rmmax}^{(V)}, L - c_{\rmmin}^{(V)}}^{\vab{K_{V}}} \setminus [0,L]^{\vab{K_{V}}}} P_{\bm{\xi}} \\
        &= \sum_{\bm{\xi} \in \bab{-c_{\rmmax}^{(V)}, L - c_{\rmmin}^{(V)}}^{\vab{K_{V}}}} P_{\bm{\xi}} \\
        &= I_{SE}.
    \end{split}
\end{equation}

We next show that $K'$ is isometry:
\begin{equation}
    \begin{split}
        K'^{\dag}K' &= \sum_{\bm{\xi},\bm{\eta}\in\Z^{\vab{K_V}}}W_{\bm\eta}^{\dag}W_{\bm\xi} = \sum_{\bm\xi\in\Z^{\vab{K_V}}}P_{\bm\xi}= I_{SE^{(\infty)}}.
    \end{split}
\end{equation}
In the second equality, we used the orthogonality.
Hence both $\Lambda_{SE}$ and $\Lambda_{SE^{(\infty)}}$ are CPTP and covariant.
\end{proof}

These two channels, $\Lambda_{SE}$ and $\Lambda_{SE^{(\infty)}}$, can be regarded as equivalent in the following sense.
Its single-ladder counterpart is seen in \textcite[Suppl.~Lem.~7]{Aberg2014catalytic}.

\begin{proposition}{Condition for equivalence of $\Lambda_{SE}$ and $\Lambda_{SE^{(\infty)}}$}{Aberg.channel.construction.equivalence}
    Let $\sigma\in\L(E)\subseteq\L\pab{E^{(\infty)}}$ be a quantum state.
    We define the projector
    $P_{[0,L]}\in\L(E)\subseteq\L\pab{E^{(\infty)}}$ as
    \begin{equation}
        P_{[0,L]}\coloneqq\sum_{\bm\xi\in[0,L]^{\vab{K_V}}}\bigotimes_{i=1}^{\vab{K_V}}\ketbra{a_{i,\xi_i}}{a_{i,\xi_i}}.
    \end{equation}
    If $\sigma$ is supported on $[0,L]$, i.e., $P_{[0,L]}\sigma P_{[0,L]}=\sigma$, then we have
    \begin{equation}
        \Lambda_{SE}(\cdot\otimes\sigma)=\Lambda_{SE^{(\infty)}}(\cdot\otimes\sigma).
    \end{equation}
\end{proposition}

Recalling that $K_2$ acts nontrivially only when the auxiliary input is not supported in $[0,L]$, we find that the proposition states the coincidence of $\Lambda_{SE}$ and $\Lambda_{SE^{(\infty)}}$ when such cases are absent.
Hence, for states supported in $[0,L]$, one can obtain results of the finite-dimensional case through the analyses of the simpler infinite-dimensional case.

\begin{proof}
Since both right bras of $W_{\bm\xi}$ and $P_{\bm\xi}$ are $\bra{a_{i,\xi_i}}$, we find
\begin{equation}
    K_1\pab{I_S\otimes P_{[0,L]}} = \sum_{\bm\xi\in[0,L]^{\vab{K_V}}}W_{\bm\xi}\pab{I_S\otimes P_{[0,L]}} = \sum_{\bm\xi\in\Z^{\vab{K_V}}}W_{\bm\xi}\pab{I_S\otimes P_{[0,L]}} = K'\pab{I_S\otimes P_{[0,L]}},
\end{equation}
where we used $\sum_{\bm\xi\in\Z^{\vab{K_V}}\setminus[0,L]^{\vab{K_V}}} W_{\bm\xi}\pab{I_S\otimes P_{[0,L]}}=O $ in the second equality.
Similarly, we have
\begin{equation}
    K_{2,k}\pab{I_S\otimes P_{[0,L]}}=\ketbra{\psi}{\phi_k}\sum_{\bm\xi\in\bab{-c_{\rmmax}^{(V)},L-c_{\rmmin}^{(V)}}^{\vab{K_V}}\setminus[0,L]^{\vab{K_V}}}P_{\bm\xi}\pab{I_S\otimes P_{[0,L]}}=O.
\end{equation}

Using these relations and $P_{[0,L]}\sigma P_{[0,L]}=\sigma$, we arrive at the desired result:
\begin{equation}
    \begin{split}
        \Lambda_{SE}(\cdot \otimes \sigma) &= \Lambda_{SE}\pab{\cdot \otimes P_{[0,L]} \sigma P_{[0,L]}} \\
        &= \Tr_E \bab{K_1 \pab{\cdot\otimes P_{[0,L]}}(\cdot\otimes\sigma) \pab{\cdot\otimes P_{[0,L]}} K_1^{\dag} + \sum_{k=1}^{d_S} K_{2,k} \pab{\cdot\otimes P_{[0,L]}}(\cdot\otimes\sigma) \pab{\cdot\otimes P_{[0,L]}} K_{2,k}^{\dag}} \\
        &= \Tr_{E^{(\infty)}} \bab{K' \pab{\cdot\otimes P_{[0,L]}}(\cdot\otimes\sigma) \pab{\cdot\otimes P_{[0,L]}} K'^{\dag}} \\
        &= \Lambda_{SE^{(\infty)}}\pab{\cdot \otimes P_{[0,L]} \sigma P_{[0,L]}} \\
        &= \Lambda_{SE^{(\infty)}}(\cdot \otimes \sigma).
    \end{split}
\end{equation}
\end{proof}

\subsection{Error estimation}

We now show that the approximation error between the constructed channel and the target unitary channel $\V$ is arbitrarily small.

\begin{proposition}{Error bound for the approximation channel}{Aberg.error-bound}
    Let $\Lambda_{SE}\in\L(SE\to S)$ be the covariant channel defined in \cref{thm:Aberg.channel.construction}, and let $\eta_E\in\L(E)$ be a quantum state.
    Suppose that $\eta_E$ satisfies (1) the support of $\eta_E$ is on $[0, L]^{\vab{H_V}}$ (i.e., $P_{[0,L]}\eta_EP_{[0,L]}=\eta_E$), and (2) for any set of integers $\{m_i\}_{i=1}^{\vab{K_V}}$ with $\vab{m_i}\le c_{\rmmax}^{(V)}-c_{\rmmin}^{(V)}$,
    \begin{equation}
        \Tr\bab{\pab{\bigotimes_{i=1}^{\vab{K_V}}\Delta_i^{m_i}}\eta_E}\ge 1-\delta
    \end{equation}
    is satisfied with some $\delta\ge 0$.
    Then, we have the following error bound:
    \begin{equation}
        \Vab{\Lambda_{SE}(\cdot\otimes\eta_E)-\V}_{\diamond}\le 2\sqrt{\delta}.
    \end{equation}
\end{proposition}

Thus, our task boils down to finding a good state $\eta_E$ satisfying the above two conditions.

\bigskip

Before going to the proof, it is worth comparing our bound with the bound of \AA berg.
\textcite[Suppl.~Prop.~1]{Aberg2014catalytic} gives the following alternative bound for a single-ladder case:
\begin{equation}
    \Vab{\Lambda_{SE}(\cdot\otimes\eta_E)-\V}_{\diamond}\le (\dim S)^3\delta.
\end{equation}
That bound converges faster in $\delta$, but its prefactor depends on $\dim S$.
Since we finally apply this bound to asymptotic settings with growing target dimension (e.g., $S=A'^{\otimes m}$), we need a bound with a prefactor independent of $\dim S$.
Our bound $2\sqrt\delta$ is independent of the dimension and thus remains useful for our purpose.

\begin{proof}
Using \cref{thm:Aberg.channel.construction.equivalence},
\begin{equation}
    \begin{split}
        \Vab{\Lambda_{SE}(\cdot\otimes\eta_E)-\V}_{\diamond}&=\Vab{\Lambda_{SE^{(\infty)}}(\cdot\otimes\eta_E)-\V}_{\diamond}\\
        \Explain{\text{\cref{thm:setup.diamond.operator}}} &= \max_{\ket\chi_{\widetilde SS}}\Vab{\id_{\widetilde S}\otimes\Lambda_{SE^{(\infty)}}\pab{\ketbra\chi\chi_{\widetilde SS}\otimes\eta_E}-\id_{\widetilde S}\otimes\V(\ketbra\chi\chi_{\widetilde SS})}_{1}\\
        \Explain{\text{Fuchs-van de Graaf inequality}} &\le 2\sqrt{1-\min_{\ket\chi_{\widetilde SS}}\Fid\pab{\id_{\widetilde S}\otimes\Lambda_{SE^{(\infty)}}\pab{\ketbra\chi\chi_{\widetilde SS}\otimes\eta_E},\id_{\widetilde S}\otimes\V(\ketbra\chi\chi_{\widetilde SS})}^{2}}\\
        \Explain{\Fid(\rho, \ketbra{\psi}{\psi}) = \sqrt{\braket[3]{\psi}{\rho}{\psi}}} &\le 2\sqrt{1-\min_{\ket\chi_{\widetilde SS}}\braket[3]{\chi}{(I_{\widetilde S}\otimes V^{\dag})\cdot\id_{\widetilde S}\otimes\Lambda_{SE^{(\infty)}}\pab{\ketbra\chi\chi_{\widetilde SS}\otimes\eta_E}\cdot(I_{\widetilde S}\otimes V)}{\chi}_{\widetilde SS}}.
    \end{split}
\end{equation}

Using \cref{thm:Aberg.WP.construction,thm:Aberg.channel.construction} and taking the Schmidt decomposition $\ket\chi_{\widetilde SS}=\sum_i\sqrt{p_i}\ket{\widetilde\chi_i,\chi_i}$, the quantity being minimized is bounded from below as
\begin{equation}
    \begin{split}
        &\braket[3]{\chi}{(I_{\widetilde S}\otimes V^{\dag})\cdot\id_{\widetilde S}\otimes\Lambda_{SE^{(\infty)}}\pab{\ketbra\chi\chi_{\widetilde SS}\otimes\eta_E}\cdot(I_{\widetilde S}\otimes V)}{\chi}\\
        =&\sum_{k,k',l,l'}\bra\chi(I\otimes V^{\dag})\ketbra{\psi_{k'}}{\psi_{k'}}V\ket{\phi_k}\braket{\phi_k}{\chi}\braket{\chi}{\phi_l}\bra{\phi_l}V^{\dag}\ketbra{\psi_{l'}}{\psi_{l'}}(I\otimes V)\ket\chi\cdot\Tr\bab{\pab{\bigotimes_{i=1}^{\vab{K_V}}\Delta_i^{-c_i^{(V)}(k\to k')+c_i^{(V)}(l\to l')}}\eta_E}\\
        \ge& (1-\delta)\sum_{k,k',l,l'}\bra\chi(I\otimes V^{\dag})\ketbra{\psi_{k'}}{\psi_{k'}}V\ket{\phi_k}\braket{\phi_k}{\chi}\braket{\chi}{\phi_l}\bra{\phi_l}V^{\dag}\ketbra{\psi_{l'}}{\psi_{l'}}(I\otimes V)\ket\chi \\
        =&(1-\delta)\sum_{i,j}p_ip_j\braket[3]{\chi_i}{V^{\dag}V}{\chi_i}\braket[3]{\chi_j}{V^{\dag}V}{\chi_j} \\
        =&1-\delta,
    \end{split}
\end{equation}
which is a lower bound independent of $\ket{\chi}$.
Here, in the third line we used the assumption (2) in the proposition, and in the fourth line we used the orthogonality and completeness of $\ket{\psi_k}$ and $\ket{\phi_k}$.
Hence we have
\begin{equation}
    \Vab{\Lambda_{SE}(\cdot\otimes\eta_E)-\V}_{\diamond}
    \le 2\sqrt{1-\min_{\ket\chi_{\widetilde SS}}(1-\delta)}
    =2\sqrt\delta.
\end{equation}
\end{proof}

\subsection{Construction of a coherent state} \label{sec:Aberg.eta.construction}

We now construct a suitable coherent state $\eta_E^{(L)}$ satisfying the assumptions in \cref{thm:Aberg.error-bound}, which completes the proof of \cref{thm:Aberg.extended.main}.

\begin{definition}{Construction of coherent state $\eta_E^{(L)}$ (\textcite{Stoler1985binomial})}{Aberg.eta.construction}
    Let $L\in\N$ be the value used in \cref{thm:Aberg.E.construction}.
    We define
    $\eta_E^{(L)}=\ketbra{\eta_E^{(L)}}{\eta_E^{(L)}}\in\L(E)$
    as
    \begin{gather}
        \ket{\eta_E^{(L)}}\coloneqq\bigotimes_{i=1}^{\vab{K_V}}\ket{\eta_{E_i}^{(L)}},\\
        \ket{\eta_{E_i}^{(L)}}\coloneqq\frac{1}{2^{L/2}}\sum_{j=0}^{L}\sqrt{\binom{L}{j}}\ket{a_{i,j}},
    \end{gather}
    where $\binom{L}{j} \coloneqq \frac{L!}{j!(L-j)!}$ is a binomial coefficient.
\end{definition}

By construction, this state has a binomial distribution over $[0,L]$ on each $E_i$.
The following proposition confirms that this $\eta_E^{(L)}$ indeed satisfies the assumptions in \cref{thm:Aberg.error-bound}.

\begin{proposition}{}{Aberg.state.construction.trace-bound}
    Take any integers $m_i\ (i=1,\dots,\vab{K_V})$ satisfying $\vab{m_i}\le c_{\rmmax}^{(V)}-c_{\rmmin}^{(V)}$.
    For sufficiently large $L$, we have
    \begin{equation}
        \Tr\bab{\pab{\bigotimes_{i=1}^{\vab{K_V}}\Delta_i^{m_i}}\eta_E^{(L)}}\ge 1-\frac{2\vab{K_V}\pab{c_{\rmmax}^{(V)}-c_{\rmmin}^{(V)}}}{\sqrt L}.
    \end{equation}
    Here $\Delta_i$ is the shift operator defined in \cref{thm:Aberg.channel.construction}.
\end{proposition}

Following the proof technique shown in \textcite[Eqs.~(S.25)--(S.29)]{Takagi2022correlation}, we shall prove this proposition.
First, owing to the symmetry, we can assume $m_i\ge 0$ without loss of generality.
Then, we transform the left-hand side as
\begin{equation}
    \Tr\bab{\pab{\bigotimes_{i=1}^{\vab{K_V}}\Delta_i^{m_i}}\eta_E^{(L)}} =\prod_{i=1}^{\vab{K_V}}\Tr\bab{\Delta_i^{m_i}\eta_{E_i}^{(L)}} =\prod_{i=1}^{\vab{K_V}}\braket[3]{\eta_{E_i}^{(L)}}{\Delta_i^{m_i}}{\eta_{E_i}^{(L)}}. \lb{Aberg-state-ev-mid1}
\end{equation}
Each factor $ \braket[3]{\eta_{E_i}^{(L)}}{\Delta_i^{m_i}}{\eta_{E_i}^{(L)}}$ is calculated as
\begin{equation}
    \begin{split}
        \braket[3]{\eta_{E_i}^{(L)}}{\Delta_i^{m_i}}{\eta_{E_i}^{(L)}}
        &=\braket[3]{\eta_{E_i}^{(L)}}{\pab{\sum_{j\in\Z}\ketbra{a_{i,j+m_i}}{a_{i,j}}}}{\eta_{E_i}^{(L)}} \\
        &=\frac{1}{2^L}\sum_{k,l=0}^L\sqrt{\binom{L}{k}\binom{L}{l}}\braket{a_{i,l}}{a_{i,k+m_i}} \\
        \Explain{\text{Orthogonality}} &=\frac{1}{2^L}\sum_{k,l=0}^L\sqrt{\binom{L}{k}\binom{L}{l}}\delta_{l,k+m_i} \\
        &=\frac{1}{2^L}\sum_{k=0}^{L-m_i}\sqrt{\binom{L}{k+m_i}\binom{L}{k}}.        
    \end{split}
\end{equation}
This term is bounded from below as
\begin{align}
\frac{1}{2^L}\sum_{k=0}^{L-m_i}\sqrt{\binom{L}{k+m_i}\binom{L}{k}} &=\frac{1}{2^L}\Bab{\sum_{k=0}^{\left\lfloor\frac{L-m_i}{2}\right\rfloor}\sqrt{\binom{L}{k+m_i}\binom{L}{k}}+\sum_{k=\left\lfloor\frac{L-m_i}{2}\right\rfloor+1}^{L-m_i}\sqrt{\binom{L}{k+m_i}\binom{L}{k}}} \notag \\
        \Explain{\text{Monotonicity of binomial coefficients}} &\ge\frac{1}{2^L}\Bab{\sum_{k=0}^{\left\lfloor\frac{L-m_i}{2}\right\rfloor}\binom{L}{k}+\sum_{k=\left\lfloor\frac{L-m_i}{2}\right\rfloor+1}^{L-m_i}\binom{L}{k+m_i}} \notag \\
        &=\frac{1}{2^L}\Bab{\sum_{k=0}^{\left\lfloor\frac{L-m_i}{2}\right\rfloor}\binom{L}{k}+\sum_{k=\left\lfloor\frac{L-m_i}{2}\right\rfloor+m_i+1}^{L}\binom{L}{k}} \notag \\
        &=\frac{1}{2^L}\Bab{\sum_{k=0}^{L}\binom{L}{k}-\sum_{k=\left\lfloor\frac{L-m_i}{2}\right\rfloor+1}^{\left\lfloor\frac{L-m_i}{2}\right\rfloor+m_i}\binom{L}{k}} \notag \\
        &\ge\frac{1}{2^L}\Bab{2^L-\sum_{k=\left\lfloor\frac{L-m_i}{2}\right\rfloor+1}^{\left\lfloor\frac{L-m_i}{2}\right\rfloor+m_i}\binom{L}{\left\lfloor\frac{L}{2}\right\rfloor}} \notag \\
        &=1-\frac{m_i}{2^L}\binom{L}{\left\lfloor\frac{L}{2}\right\rfloor}.    
\end{align}

The binomial coefficient $\binom{L}{\lfloor L/2\rfloor}$ is evaluated by using Stirling's formula.

\begin{lemma}{Stirling's formula}{}
    Let $n\in\N$.
    Then, $n!$ is approximated as
    \begin{equation}
        n!=\sqrt{2\pi n}\pab{\frac{n}{e}}^n\pab{1+\varepsilon_n},
    \end{equation}
    where $\varepsilon_n=\order{1/n}$.
\end{lemma}

We shall bound the binomial coefficients from above by $\frac{2^{L+1}}{\sqrt L}$ for sufficiently large $L$.
We show it separately for even and odd $L$.

(i) For even $L$ satisfying $\varepsilon_{L/2}\ge 0$ and $1+\varepsilon_L\le\sqrt{\pi/2}$, we evaluate the binomial coefficients as
\begin{equation}
    \binom{L}{\left\lfloor\frac{L}{2}\right\rfloor} =\frac{L!}{\pab{\frac{L}{2}!}^2} =\sqrt{\frac{2}{\pi L}}\cdot2^L\cdot\frac{1+\varepsilon_L}{\pab{1+\varepsilon_{L/2}}^2}
    \le\frac{2^L}{\sqrt L}. \lb{binomial-even}
\end{equation}

(ii) For odd $L=2l+1\ (l\in\N)$ satisfying $\varepsilon_l\ge 0$ and $1+\varepsilon_{2l}\le\sqrt{\pi/2}$, using the relation \eqref{binomial-even} for $L=2l$ we evaluate the binomial coefficients as
\begin{equation}
    \binom{L}{\left\lfloor\frac{L}{2}\right\rfloor}=\binom{2l+1}{l} = \frac{2l+1}{l+1}\binom{2l}{l} < \frac{2^{L+1}}{\sqrt L}.
\end{equation}

For later evaluation, we also introduce the following lemma:

\begin{lemma}{}{Aberg.state.construction.trace-bound.proof.inequality2}
    Let $X,X'$ be real numbers with $0<X<X'$, and let $\{x_i\}_i$ be nonnegative real values satisfying $\sum_i x_i=X$.
    Then we have
    \begin{equation}
        \prod_i\pab{1-\frac{x_i}{X'}}\ge 1-\frac{X}{X'}.
    \end{equation}
\end{lemma}

\begin{proof}[Proof of \cref{thm:Aberg.state.construction.trace-bound.proof.inequality2}]
Since the following inequality holds for $p,q\in[0,1)$,
\begin{equation}
    (1-p)(1-q)=1-(p+q)+pq\ge 1-(p+q),
\end{equation}
we obtain the desired relation by applying this inequality repeatedly:
\begin{equation}
    \prod_i\pab{1-\frac{x_i}{X'}}\ge\pab{1-\sum_i\frac{x_i}{X'}}\prod_{j\neq1}1=1-\frac{X}{X'}.
\end{equation}
\end{proof}

Using these bounds, we evaluate the right-hand side of Eq.~\eqref{Aberg-state-ev-mid1} as
\begin{equation}
    \begin{split}
        \prod_{i=1}^{\vab{K_V}}\braket[3]{\eta_{E_i}^{(L)}}{\Delta_i^{m_i}}{\eta_{E_i}^{(L)}} 
        &\ge\prod_{i=1}^{\vab{K_V}}\bab{1-\frac{\vab{m_i}}{2^L}\binom{L}{\left\lfloor\frac{L}{2}\right\rfloor}} \ge\prod_{i=1}^{\vab{K_V}}\pab{1-\frac{2\vab{m_i}}{\sqrt L}} \ge 1-\frac{2\vab{K_V}\pab{c_{\rmmax}^{(V)}-c_{\rmmin}^{(V)}}}{\sqrt L}.
    \end{split}
\end{equation}
In the last inequality, we used \cref{thm:Aberg.state.construction.trace-bound.proof.inequality2} with setting
$x_i\coloneqq2\vab{m_i}$, $X\coloneqq\sum_i2\vab{m_i}$, and $X'\coloneqq\sqrt L$.
(Since $\vab{m_i} \leq c_{\rmmax}^{(V)}-c_{\rmmin}^{(V)}$, we have $\sum_{i=1}^{\vab{K_V}} 2 \vab{m_i} \leq 2 \vab{K_V} \pab{c_{\rmmax}^{(V)} - c_{\rmmin}^{(V)}}$.)
This completes the proof of \cref{thm:Aberg.state.construction.trace-bound}.

\bigskip

We now go back to our main claim of this section; \cref{thm:Aberg.extended.main}.
Using $\eta_E^{(L)}$ as the initial state of the auxiliary system, \cref{thm:Aberg.error-bound} suggests that the error is bounded from above as
\begin{equation}
      \Vab{\Lambda_{SE}(\cdot\otimes\eta_E)-\V}_{\diamond}\le\frac{2\sqrt{2\vab{K_V}\pab{c_{\rmmax}^{(V)}-c_{\rmmin}^{(V)}}}}{\sqrt[4]{L}}.
\end{equation}
Hence, setting $L$ as satisfying
\begin{equation}
    L\ge\left\lceil\frac{64\vab{K_V}^2\pab{c_{\rmmax}^{(V)}-c_{\rmmin}^{(V)}}^2}{\epsilon^4}\right\rceil,\label{eq:Aberg.error-bound.cor.L}
\end{equation}
we arrive at the desired result: \cref{thm:Aberg.extended.main}.

\newpage
\section{No-go theorem for channel distillation (Proof of \cref{thm:main.channelnogo})}\label{sec:channel no-go}

In this and the next sections, we study asymptotic distillations of unitary channels in the resource theory of asymmetry.
More precisely, we extract a smaller number of coherent unitary channels from many coherent non-unitary channels.
This section is devoted to proving the upper bound of the conversion rate (i.e., no-go theorem) of distillation, and the next section is devoted to proving the lower bound of it (i.e., achievability) of distillation.

\subsection{Main theorem}

To state our no-go theorem, We first introduce the notion of a full-rank channel.
Topologically, a full-rank channel corresponds to an interior point of the convex set of all possible channels.

\begin{definition}{Full-rank channel}{channelnogo.fullrank}
Let $J_{\Lambda}$ be the Choi matrix of a quantum channel $\Lambda \in \L(\H_{\rmin} \to \H_{\rmout})$.
We say that $\Lambda$ is \emph{full-rank} if $J_{\Lambda}$ is full-rank.
\end{definition}

\begin{theorem}{Impossibility of asymptotic distillation of coherent channels}{channelnogo.main-theorem}
    Let $\E \in \L(A \to B)$ be a coherent full-rank channel, and $\U \in \L(A' \to A')$ be a coherent unitary channel, respectively.
    If $\{m_{n}\}_{n}$ is a sequence of natural numbers satisfying $\lim_{n \to \infty} m_{n} / \sqrt{n} > 0$, then there exists a positive constant $\epsilon > 0$ such that for any sequence of covariant combs $\{\Theta_{n}\}_{n}$ and for every natural number $n$, we have $\Vab{\Theta_{n}(\E^{\times n}) - \U^{\otimes m_{n}}}_{\diamond} > \epsilon$.
\end{theorem}

This no-go theorem shows that the asymptotic distillation $\E^{\times n} \to \U^{\otimes m_{n}}$ is impossible whenever $m_{n} = \Omega(\sqrt{n})$, which reveals a scaling law that is qualitatively different from those encountered in conventional resource theories.
In standard quantum resource theories of both states and channels, asymptotic conversion is typically possible at a linear rate, $m_n=\Theta(n)$, so that one can characterize the conversion by a nonzero constant rate $R=\lim_{n\to\infty}m_n/n$.
A notable exception is state distillation in the resource theory of asymmetry, where linear-rate distillation is impossible, while every sublinear scaling
$m_n=o(n)$ is achievable~\cite{Marvian2020coherence}.
Thus, even in this case, although the conventional linear rate vanishes, there is no further threshold within the sublinear regime.

The present channel setting exhibits a much stronger and qualitatively different restriction.
This theorem rules out not only linear yields but also all yields of order $\sqrt n$ or larger.
Hence, combined with the achievability theorem shown in the next section, even within the sublinear regime, the achievable and impossible regions are separated by a nontrivial square-root threshold:
$m_n=o(\sqrt n)$ is achievable, whereas $m_n=\Omega(\sqrt n)$ is impossible.
In this sense, the result uncovers a new hierarchy of asymptotic conversion rates that cannot be captured by the conventional linear rate $m_n/n$.

\subsection{Proof structure}
We prove \cref{thm:channelnogo.main-theorem} by dividing it into two propositions:

\begin{proposition}{Exact conversion from a state to a full-rank channel (proved in \cref{sec:channelnogo.step1})}{channelnogo.step1}
    For any coherent full-rank channel $\E \in \L(A \to B)$, there exist a finite-dimensional system $E$, a coherent state $\eta_{E} \in \L(E)$, and a covariant channel $\Lambda_{\cov}: \L(A) \times \L(E) \to \L(B)$ such that $\Lambda_{\cov}(\cdot; \eta_{E}) = \E$.
    That is, there exists a covariant exact conversion $\eta_{E} \mapsto_{0} \E$.
\end{proposition}

\begin{proposition}{Impossibility of conversion from a state to a unitary channel (proved in \cref{sec:channelnogo.step2})}{channelnogo.step2}
    Let $\U \in \L(A' \to A')$ be a coherent unitary channel, and let $\eta_{E} \in \L(E)$ be a coherent state.
    If $\{m_{n}\}_{n}$ is a sequence of natural numbers satisfying $\lim_{n \to \infty} m_{n} / \sqrt{n} > 0$, then the asymptotic state-to-channel conversion $\eta_{E}^{\otimes n} \to \U^{\otimes m_{n}}$ with a vanishing error cannot be implemented by any sequence of covariant operations.
\end{proposition}

\begin{figure}[htbp]
    \centering
    \begin{tikzpicture}[x=1cm,y=1cm,>=Stealth]
        \node[scale=2.4] at (0.5, 1.3) {$\eta^{\otimes n}$};
        \node[scale=2.4] at (4.8, 1.3) {$\E^{\times n}$};
        \node[scale=2.4] at (9.6, 1.3) {$\U^{\otimes m}$};

        \draw[-{Stealth[length=4mm,width=2.4mm]}, line width=0.9pt] (1.3, 1.3) -- (3.5, 1.3) node[pos=0.5, above=4pt] {\cref{thm:channelnogo.step1}} node[pos=1, anchor=north west, xshift=-3pt, yshift=-2pt] {$0$};
        \draw[-{Stealth[length=4mm,width=2.4mm]}, line width=0.9pt] (6.0, 1.3) -- (8.2, 1.3) node[pos=0.5, above=4pt] {Assumption} node[pos=1, anchor=north west, xshift=-3pt, yshift=-2pt] {$\delta$};

        \draw[-{Stealth[length=4mm,width=2.6mm]}, blue!80!black, line width=1.2pt] (0.8, 0.75) .. controls (3.8, -0.25) and (7.0, -0.25) .. (9.1, 0.75);
        \node[blue!80!black] at (9.12, 0.38) {$\delta$};

        \node[align=center, blue!80!black] at (5.0, -0.65) {\cref{thm:channelnogo.step1} + Assumption: $\eta^{\otimes n} \to_{\delta} \U^{\otimes m}$\\(but contradiction with \cref{thm:channelnogo.step2})};
    \end{tikzpicture}
    \caption{Schematic of the contradiction-based proof strategy for \cref{thm:channelnogo.main-theorem}}
    \label{fig:channelnogo.proof}
\end{figure}
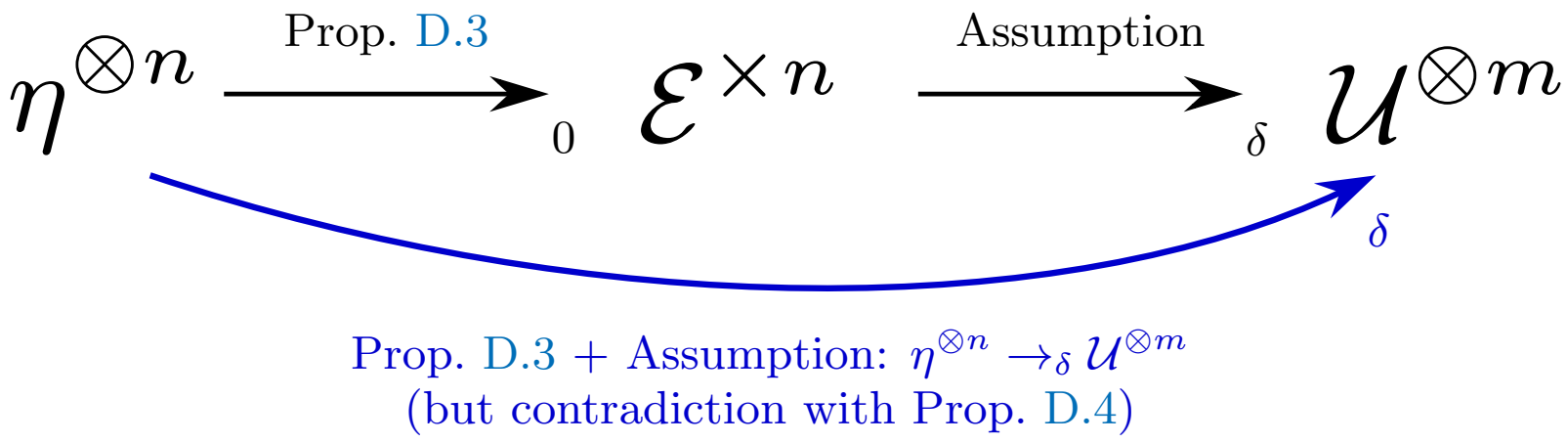

We first ensure that these two propositions directly lead to \cref{thm:channelnogo.main-theorem} (see \cref{fig:channelnogo.proof}).

\begin{proof}[Proof of \cref{thm:channelnogo.main-theorem}]
We prove the desired theorem by contradiction.
Assume that the asymptotic distillation $\E^{\times n} \to \U^{\otimes m_{n}}$ is possible for a sequence of natural numbers $\{m_{n}\}_{n}$ satisfying $\lim_{n \to \infty} m_{n} / \sqrt{n} > 0$.

First, since $\E$ is a full-rank channel, \cref{thm:channelnogo.step1} implies that there exists a covariant asymptotic conversion $\eta_{E} \mapsto_{0} \E$.
Combining this with the assumption, we obtain an asymptotic conversion $\eta_{E}^{\otimes n} \to \U^{\otimes m_{n}}$ with a vanishing error.
However, this contradicts \cref{thm:channelnogo.step2}.
Therefore, if $\{m_{n}\}_{n}$ satisfies $\lim_{n \to \infty} m_{n} / \sqrt{n} > 0$, then asymptotic distillation $\E^{\times n} \to \U^{\otimes m_{n}}$ is impossible.
\end{proof}

\subsection{Step 1: Exact conversion from a state to a full-rank channel (Proof of \cref{thm:channelnogo.step1})} \label{sec:channelnogo.step1}

In this subsection, we prove \cref{thm:channelnogo.step1}.
In this proof, we first show that any quantum channel can be implemented with vanishing error by a covariant channel with a coherent state.
Using this result, we then show that any full-rank quantum channel can be implemented exactly by a covariant channel with a coherent state.

\vskip\baselineskip
First, we show that any quantum channel can be implemented with a vanishing error by using a coherent state and a covariant channel.
\begin{lemma}{State-to-channel conversion with arbitrary accuracy}{channelnogo.step1.arbitrary-accuracy-conversion}
    Let $H_{A}, \, H_{B}$ be the Hamiltonians of systems $A, \, B$.
    For any positive constant $\epsilon > 0$, there exist a finite-dimensional system $E$ and a state $\eta_{E}$ (independent of the channel) such that for any quantum channel $\E \in \L(A \to B)$ there exists a covariant channel $\Lambda_{\cov}^{(\E)}: \L(A) \times \L(E) \to \L(B)$ satisfying
    \begin{equation}
        \Vab{\E - \Lambda_{\cov}^{(\E)}(\cdot; \eta_{E})}_{\diamond} \leq \epsilon.
    \end{equation}
\end{lemma}

\begin{proof}
Using the Stinespring representation, we first rewrite $\E$ in terms of a quantum state $\sigma$ and a unitary channel $\V$.
Precisely, we use systems $E_{0}$ and $F_{0}$ such that the composite systems $AE_0$ and $BF_{0}$ represent the same total system, a quantum state $\sigma_{E_{0}} \in \L(E_{0})$, and a (coherent) unitary channel $\V_{\E} \in \L(AE_{0} \to AE_{0})$, with which $\E$ is written as
\begin{equation}
    \E = \Tr_{F_{0}} [\V_{\E}(\cdot \otimes \sigma_{E_{0}})]. \label{eq:channelnogo.step1.arbitrary-accuracy-conversion.Stinespring}
\end{equation}
In addition, we can put the following two requirements:
\begin{itemize}
    \item $E_{0}$ can be chosen to satisfy $\dim E_{0} \leq (\dim B)^{2}$, since $\dim(AE_{0})=\dim(BF_{0})$ and the Kraus rank of $\E$ is at most $(\dim A)(\dim B)$.
    \item The quantum state $\sigma_{E_{0}}$ can be chosen as a symmetric state \cite{Keyl1999optimal}.
\end{itemize}

Now we prove \cref{thm:channelnogo.step1.arbitrary-accuracy-conversion} by implementing this coherent unitary channel $\V_{\E} = V_{\E} \, (\cdot) \, V_{\E}^{\dag} \in \L(AE_{0} \to AE_{0})$ by a covariant operation.
To this end, we apply \cref{thm:Aberg.extended.main}, the approximation theorem of unitary channels with multiple ladders, with setting the target system $S$ as $S \coloneqq A E_{0}$ and the target unitary $V$ as $V \coloneqq V_{\E}$.
Through this construction, we obtain a state $\eta_{E}^{(L)}$ independent of $\V_{\E}$ and a covariant channel $\L_{\cov}^{(\V_{\E})}$ satisfying
\begin{equation}
    \Vab{\V_{\E} - \L_{\cov}^{(\V_{\E})}\pab{\cdot; \eta_{E}^{(L(\epsilon))}}}_{\diamond} \leq \epsilon.
\end{equation}
Here the length of ladders $L$ is set as $L(\epsilon) \coloneqq \left\lceil \frac{64 \vab{K}^{2} \pab{c_{\rmmax}^{(V)} - c_{\rmmin}^{(V)}}^{2}}{\epsilon^{4}}\right\rceil$ (see \cref{eq:Aberg.error-bound.cor.L}), where $K=K_V$ and $c_{\rmmax}^{(V)}, \, c_{\rmmin}^{(V)}$ are set according to the construction shown in \cref{thm:Aberg.Kc.construction}.

Then, by setting $\Lambda_{\cov}^{(\E)}(\cdot;\cdot) \coloneqq \Tr_{F_{0}} [\L_{\cov}^{(\V_{\E})}(\cdot \otimes \sigma_{E_{0}}; \cdot)]$ the monotonicity of the diamond norm implies
\begin{equation}
    \Vab{\E - \Lambda_{\cov}^{(\E)}\pab{\cdot; \eta_{E}^{(L(\epsilon))}}}_{\diamond} =\Vab{\Tr_{F_{0}} [\V_{\E}(\cdot \otimes \sigma_{E_{0}})] - \Tr_{F_{0}} [\L_{\cov}^{(\V_{\E})}(\cdot \otimes \sigma_{E_{0}}; \eta_{E}^{(L(\epsilon))})]}_{\diamond} \leq \Vab{\V_{\E} - \L_{\cov}^{(\V_{\E})}\pab{\cdot; \eta_{E}^{(L(\epsilon))}}}_{\diamond} \leq \epsilon, \label{eq:channelnogo.step1.arbitrary-accuracy-conversion.monotonicity}
\end{equation}
which completes the proof of \cref{thm:channelnogo.step1.arbitrary-accuracy-conversion}.
\end{proof}

\begin{proof}[Proof of \cref{thm:channelnogo.step1}]
We show that a full-rank channel can be implemented exactly by a covariant channel, which is the desired result.
To show this, we combine \cref{thm:channelnogo.step1.arbitrary-accuracy-conversion} and the following mathematical lemma on a convex set.

\begin{lemma}{Inclusion of interior points via approximating sets (\textcite[Cor.~7]{Wilming2022correlations})}{channelnogo.step1.Wilming}
    Let $(V, \Vab{\cdot})$ be a finite-dimensional real normed space, and let $C \subseteq V$ be a full-dimensional convex set.
    Let $\{C_{\epsilon}\}_{\epsilon}$ be a family of closed convex sets satisfying $C_{\epsilon} \subseteq V$ and $\inf_{z \in C_{\epsilon}}\Vab{x - z} < \epsilon$ for all $x \in C$.
    Then for any $y \in \operatorname{int} C$, there exists $\epsilon_{0} > 0$ such that $y \in C_{\epsilon}$ holds for all $\epsilon < \epsilon_{0}$.
\end{lemma}

This lemma means that if every element of $C$ can be approximated with sufficiently small error $\epsilon$, then each interior point of $C$ must be a member of some element of $C_{\epsilon}$ (with zero error).

Recall that a full-rank channel is an interior point of the set of CPTP channels in terms of the diamond norm.
Now we apply \cref{thm:channelnogo.step1.Wilming} with the setting
    \begin{itemize}
        \item $V$: the set of Hermiticity-preserving trace-preserving maps in $\L(A \to B)$
        \item $\Vab{\cdot}$: the diamond norm $\Vab{\cdot}_{\diamond}$
        \item $C$: the set of CPTP maps in $\L(A \to B)$
        \item $C_{\epsilon}$: the convex closure of all quantum channels $\F$ expressible as $\F \coloneqq \Lambda_{\cov} \pab{\cdot; \eta_{E}^{(L(\epsilon))}}$ using the coherent state $\eta_{E}^{(L(\epsilon))}$ above and some covariant channel $\Lambda_{\cov}: \L(A) \times \L(E) \to \L(B)$.
    \end{itemize}
Note that this $C_{\epsilon}$ is indeed a closed convex set and satisfies $\inf_{z \in C_{\epsilon}}\Vab{x - z} < \epsilon$ for $x \in C$.
The former follows from the definition, and the latter follows from \cref{thm:channelnogo.step1.arbitrary-accuracy-conversion}.
Thus, we safely apply \cref{thm:channelnogo.step1.Wilming} and find that for any full-rank quantum channel $\E$, there exists $\epsilon_{0} > 0$ such that $\E \in C_{\epsilon}$ for all $\epsilon < \epsilon_{0}$.
Therefore, for such $\epsilon$, there exists a covariant conversion $\Lambda_{\cov}$ such that $\eta_{E}^{(L(\epsilon))} \mapsto_{0} \E$ exactly.
\end{proof}

\subsection{Step 2: Impossibility of conversion from a state to a unitary channel (Proof of \cref{thm:channelnogo.step2})} \label{sec:channelnogo.step2}
In this subsection, we prove \cref{thm:channelnogo.step2}.
To this end, we extend the unitary WAY (Wigner-Araki-Yanase) theorem shown by \textcite{Tajima2022universal} to the asymptotic setting.

We first introduce some quantities employed in the unitary WAY theorem.

\begin{definition}{\textcite[Sec.~2.B]{Tajima2020coherence}}{channeonogo.TSS.def}
    Let $H$ be the Hamiltonian of system $\H$, $X \in \L(\H)$ be a Hermitian operator, and $U \in \L(\H)$ be a unitary operator.
    We define the following two quantities
    \begin{gather}
        \Delta(X) \coloneqq \lambda_{\rmmax}(X) - \lambda_{\rmmin}(X), \\
        \A_{H}(U) \coloneqq \frac{1}{2} \Delta\pab{U^{\dag} H U - H}
    \end{gather}
    where $\lambda_{\rmmax}(X)$ and $\lambda_{\rmmin}(X)$ denote the maximum and minimum eigenvalues of $X$.
\end{definition}

We note that $\Delta(X)$  measures the spectral spread of $X$, and thus $\A_{H}(U)$ quantifies the extent to which $U$ changes the conserved quantity $H$ (i.e., the degree of violation of the conservation of $H$).

An important property of these two quantities is tensor-product additivity:
\begin{gather}
        \Delta(X \otimes I + I \otimes Y) = \Delta(X) + \Delta(Y), \label{Delta-additive} \\
        \A_{X \otimes I + I \otimes Y}(U \otimes V) = \A_{X}(U) + \A_{Y}(V). \label{A-additive}
    \end{gather}
The former additivity \eqref{Delta-additive} is shown as
\begin{equation}
    \begin{split}
        \Delta(X \otimes I + I \otimes Y) &= \lambda_{\rmmax}(X \otimes I + I \otimes Y) - \lambda_{\rmmin}(X \otimes I + I \otimes Y) \\
        &= [\lambda_{\rmmax} (X) + \lambda_{\rmmax} (Y)] - [\lambda_{\rmmin} (X)+ \lambda_{\rmmin} (Y)] \\
        &= \Delta(X) + \Delta(Y),
    \end{split}
\end{equation}
where we used the fact that every eigenvalue of $I$ is $1$.
The latter additivity \eqref{A-additive} follows from the tensor-product additivity of $\Delta$ shown above as
\begin{equation}
    \begin{split}
        \A_{X \otimes I + I \otimes Y}(U \otimes V) &= \frac{1}{2} \Delta\bab{(U \otimes V)^{\dag} (X \otimes I + I \otimes Y) (U \otimes V) - (X \otimes I + I \otimes Y)} \\
        \Explain{U^{\dag} U = I, \, V^{\dag} V = I} &= \frac{1}{2} \Delta\bab{U^{\dag} X U \otimes I + I \otimes V^{\dag} Y V - (X \otimes I + I \otimes Y)} \\
        &= \frac{1}{2} \Delta\bab{\pab{U^{\dag} X U - X} \otimes I + I \otimes \pab{V^{\dag} Y V - Y}} \\
        \Explain{\text{Additivity of } \Delta} &= \frac{1}{2} \bab{\Delta\pab{U^{\dag} X U - X} + \Delta\pab{V^{\dag} Y V - Y}} \\
        &= \A_{X}(U) + \A_{Y}(V).
    \end{split}
\end{equation}

We next introduce a distance between two channels.

\begin{definition}{Channel purified distance}{}
    Consider two channels $\Lambda, \Upsilon \in \L(A \to B)$.
    The channel purified distance between these two channels is defined as
    \begin{equation}
        P(\Lambda, \Upsilon) \coloneqq \max_{\psi_{RA}} \sqrt{1 - \Fid((\id_{R} \otimes \Lambda)(\psi_{RA}), (\id_{R} \otimes \Upsilon)(\psi_{RA}))^{2}},
    \end{equation}
    where $R$ is a reference system whose dimension is equal to that of $A$.
\end{definition}

Since we have used the diamond norm in most of this paper, it will be useful to clarify the connection between the channel purified distance and the diamond norm distance.
Using the Fuchs--van de Graaf inequality, we find
\begin{equation}
    \frac{1}{2} \Vab{\Lambda - \Upsilon}_{\diamond} \leq P(\Lambda, \Upsilon) \leq \sqrt{\Vab{\Lambda - \Upsilon}_{\diamond}}.
\end{equation}
In particular, these two distances converge to zero simultaneously.

\bigskip

Now we state the unitary WAY theorem.

\begin{proposition}{\textcite[Thm.~1]{Tajima2020coherence} and \textcite[Thm.~3]{Tajima2022universal}}{channelnogo.TSS.oneshot}
    Let $\U \coloneqq U \, (\cdot) \, U^{\dag} \in \L(S \to S)$ be a unitary channel.
    Suppose a quantum channel $\Lambda$ is implemented by a tuple $(E, \, \eta_{E}, \, V_{SE})$ as $\Lambda \coloneqq \Tr_{E} \bab{V_{SE} (\cdot \otimes \eta_{E}) V_{SE}^{\dag}}$, and it approximates $\U$ within error at most $\epsilon$ in terms of the channel purified distance.
    Then the following inequality holds:
    \begin{equation}
        \sqrt{\F_{\eta_{E}}(H_{E})} \geq \frac{\A_{H_{S}}(U)}{\sqrt{2} \, \epsilon} - 3 \Delta(H_{S}).
    \end{equation}
\end{proposition}

Thus, the above proposition quantifies the necessary amount of resources for the implementation of a coherent channel with a finite error by a covariant channel.

This unitary WAY theorem has so far been viewed as a lower bound on the implementation cost of approximating a coherent unitary channel $\U$ (the coherent cost of the coherent state $\eta_{E}$ used to generate it).
For our purpose, we extend this result to an asymptotic setting with many copies of channels:

\begin{proposition}{Unitary WAY theorem for many copies of channels}{channelnogo.step2.TSS.many-body}
    Let $\U \coloneqq U \, (\cdot) \, U^{\dag} \in \L(S \to S)$ be a unitary channel.
    Suppose a quantum channel $\Lambda$ is implemented by the tuple $\pab{E^{\otimes n}, \, \eta_{E}^{\otimes n}, \, V_{SE}^{\otimes n}}$, and it approximates $\U^{\otimes m}$ within error $\delta$ in terms of the channel purified distance $P$.
    Then the following inequality holds:
    \begin{equation}
        \sqrt{n} \sqrt{\F_{\eta_{E}}(H_{E})} \geq \frac{m \A_{H_{S}}(U)}{\sqrt{2} \, \epsilon} - 3 m \Delta(H_{S}).
    \end{equation}
\end{proposition}

\begin{proof}
Using the additivity of $\F, \, \A_{H_{S}}, \, \Delta$, namely  $\F_{\eta_{E}^{\otimes n}}(H_{E^{\otimes n}}) = n \F_{\eta_{E}}(H_{E})$, $ \Delta(H_{S^{\otimes m}}) = m \Delta(H_{S}),$ and $\A_{H_{S^{\otimes m}}}(U^{\otimes m}) = m \A_{H_{S}}(U)$, the unitary WAY theorem (\cref{thm:channelnogo.TSS.oneshot}) applied to the setting with many copies of channels reads
\begin{equation}
    \sqrt{n} \sqrt{\F_{\eta_{E}}(H_{E})} \geq \frac{m \A_{H_{S}}(U)}{\delta} - 3 m \Delta(H_{S})
\end{equation}
as claimed.
Here, the additivity of the quantum Fisher information ${\F_{\rho \otimes \sigma}(X \otimes I + I \otimes Y) = \F_{\rho}(X) + \F_{\sigma}(Y)}$ was already given in \cref{eq:RT.RTA.QFI.additivity}.
\end{proof}

Using this many-body unitary WAY theorem (\cref{thm:channelnogo.step2.TSS.many-body}), we finally prove \cref{thm:channelnogo.step2}.

\begin{proof}[Proof of \cref{thm:channelnogo.step2}]
We show that any covariant conversion $\eta_{E}^{\otimes n} \to_{\delta} \U^{\otimes m_{n}}$ with $\lim_{n \to \infty} m_{n} / \sqrt{n} > 0$ has a non-vanishing error $\delta\geq \delta^*>0$, where $\delta^*$ is a lower bound of errors.

To this end, we rewrite \cref{thm:channelnogo.step2.TSS.many-body} as
\begin{equation}
    \delta \geq \cfrac{\A_{H_{S}}(U) \cdot \cfrac{m_{n}}{\sqrt{n}}}{\sqrt{\F_{\eta_{E}}(H_{E})} + 3 \Delta(H_{S}) \cdot \cfrac{m_{n}}{\sqrt{n}}}.
\end{equation}
Since $U$ is a coherent unitary, $\A_{H_{S}}(U) > 0$ holds.
Then, $\lim_{n \to \infty} m_{n} / \sqrt{n} > 0$ implies that the right-hand side is always bounded below by a positive constant, which is the nonzero lower bound $\delta^*$.
\end{proof}

\newpage
\section{Achievable theorem for channel distillation (Proof of \cref{thm:main.channelgo})}\label{sec:channel go}

In the previous section, we have derived a no-go theorem of asymptotic distillations of quantum channels in the framework of the resource theory of asymmetry.
In this section, we present a complementary result: an achievability theorem of asymptotic distillations of quantum channels in the framework of the resource theory of asymmetry.
Namely, one can always construct a covariant conversion protocol as long as the transformation yield $m_{n}$ is below $o(\sqrt{n})$, which is the value identified by the no-go theorem.
Combining these two results, we arrive at a sharp threshold of convertibility; the conversion is implementable if the yield $m_n$ is below $o(\sqrt{n})$, while it is impossible if $m_n$ is above $\Omega(\sqrt{n})$.

\subsection{Main theorem}

We first present the main theorem of this section, stating that there exists a covariant channel conversion protocol as long as the transformation yield $m(n)$ is below $o(\sqrt{n})$.

\begin{theorem}{Achievability of asymptotic distillation of coherent channels}{channelgo.main-theorem}
    Let $\E \in \L(A \to B)$ be a coherent channel and $\U \in \L(A' \to A')$ be a coherent unitary channel.
    If $\calC(\E) \supseteq \calC(\U)$ and $\{m_{n}\}_{n}$ is a sequence of natural numbers satisfying $\lim_{n \to \infty} m_{n} / \sqrt{n} = 0$, then for any positive constant $\epsilon > 0$, there exists a sequence of covariant combs $\{\Theta_{n}\}_{n}$ such that there exists a sufficiently large $N$ and for all natural number $n\geq N$ we have $\Vab{\Theta_{n}(\E^{\times n}) - \U^{\otimes m_{n}}}_{\diamond} \leq \epsilon$.
\end{theorem}

This theorem shows that any coherent channel $\E$ is asymptotically convertible to $\U$ whenever $m_{n} = o(\sqrt{n})$ holds.
Combining this theorem with the no-go theorem shown in the previous section (\cref{thm:channelnogo.main-theorem}), we establish a sharp threshold of convertibility in channel distillation.
The no-go theorem ruled out conversion at $m_{n} = \Omega(\sqrt{n})$, while the present theorem guarantees the conversion at $m_{n} = o(\sqrt{n})$.
Note that a sequence only slightly smaller than $\sqrt{n}$, such as $\sqrt{n} / \ln{n}$, suffices to achieve the channel conversion with a vanishing error.

In the following proof, we show the achievability by explicitly constructing the conversion protocol.
We now outline the construction of the conversion protocol.
We first use copies of the coherent channel $\E$ to prepare coherent states on suitable two-level systems.
We then apply the phase-estimation-based distillation protocol to many copies of these states~\cite{Marvian2020coherence}, obtaining a sublinear number of pure coherent states.
Finally, we combine the distilled states into the coherent auxiliary resource required by the multiple-ladder extension of \AA berg's construction (\cref{thm:Aberg.extended.main}) and use it to approximate the desired unitary channel $\U$.

\bigskip

For convenience, we shift the energy levels of $\U$ in the same way as in \cref{sec:Aberg.ELambda.construction}.
Below, we denote the original input/output Hamiltonians of $A'$ by $H_{A'}^{(\rmin)}, \, H_{A'}^{(\rmout)}$, and the modified output Hamiltonian by $H'_{A'}$.

\subsection{Step 1: Asymptotic conversion from channels to pure states}

In this conversion protocol, we first convert a coherent channel $\E^{\times n}$ to a pure coherent state $\phi_{\widetilde{E'}}^{\otimes l_{n}}$ satisfying $\calC\pab{\phi_{\widetilde{E'}}} = \calC(\U)$, where the sequence $\{l_{n}\}_{n}$ is sublinear in $n$ (i.e., $\lim_{n \to \infty} l_{n} / n = 0$).
This conversion protocol consists of three substeps:
\begin{enumerate}
\renewcommand{\labelenumi}{(\theenumi)}
    \item We generate the Choi state $\widetilde{J}_{\E}$ from the input channel $\E$.
    \item We convert some copies of $\widetilde{J}_{\E}$ into states $\rho_{i} \in \L\pab{\widetilde{E'}_{i}}$ which is a coherent state of a two-level system.
    \item Using Marvian's state-distillation protocol~\cite{Marvian2020coherence}, we convert many copies of $\rho_{i}$ into $l_{n} = o(n)$ copies of the pure state $\phi_{\widetilde{E'}_{i}}$.
\end{enumerate}
Below we explain these three substeps in turn.

\vskip\baselineskip
(1) We here generate the Choi state $\widetilde{J}_{\E} \in \L(AB)$ from the given channel $\E \in \L(A \to B)$ by a standard procedure.
Precisely, we attach an auxiliary system $R \coloneqq A$ to $\E$, and input the maximally entangled state $\ket{\Phi}_{AA}$ to obtain $\widetilde{J}_{\E}$.
Setting the total Hamiltonian $H_{\rmtot} = I_{A} \otimes H_{B} - H_{A}^{\T} \otimes I_{B}$, we implement this conversion by a covariant operation \cite[in Proof of Thm.~1]{Marvian2020coherence}.
We denote this map $\E \mapsto \widetilde{J}_{\E}$ by $\Lambda^{(1.1)}(\Phi; \E) \coloneqq \id \otimes \E (\Phi)$.

Remark that, if $\E$ is a coherent channel, the corresponding Choi state $\widetilde{J}_{\E}$ is a coherent state, and their modes of asymmetry and coherent modes coincide (\cref{thm:coherentmode.Choi.equivalence}).

\vskip\baselineskip
(2) We convert the obtained Choi state $\widetilde{J}_{\E}$ into a coherent state $\rho_{i} \in \L\pab{\widetilde{E'}_{i}}$ of a two-level system.
The level spacings of the two-level systems are given by the elements of $K_U$ for $\U$ given in \cref{thm:Aberg.Kc.construction}, which we denote by $k_{i} \ (i = 1,\dots, \vab{K_{U}})$.
Thus, for each such $k_{i}$, we define a two-level system $\widetilde{E'}_{i}$ with orthonormal basis $\Bab{\ket{0}_{\widetilde{E'}_{i}}, \ket{1}_{\widetilde{E'}_{i}}}$ and Hamiltonian $H_{i} \coloneqq k_{i} \ketbra{1}{1}_{\widetilde{E'}_{i}}$.

By construction, there exists $\alpha_i$ such that $k_i \in \D(\widetilde{J}_{\E}^{\otimes \alpha_i})$.
Now we dephase all the coherent modes of $\widetilde{J}_{\E}^{\otimes \alpha_i}$ except for the mode $k_i$, and embed it into the two-level system.
The precise description of this map is given as follows.
Let $\ket{a_i}$ and $\ket{b_i}$ are energy eigenstates with $b_i=a_i+k_i$ and $\braket[3]{a_i}{\widetilde{J}_{\E}^{\otimes \alpha_i}}{b_i} \neq 0$.
Then, we construct the desired map as
\begin{equation}
    \rho \mapsto
    \begin{pmatrix}
        \braket[3]{a_i}{\rho}{a_i} + \frac{\Tr{\rho} - \braket[3]{a_i}{\rho}{a_i} - \braket[3]{b_i}{\rho}{b_i}}{2} & \braket[3]{a_i}{\rho}{b_i} \\
        \braket[3]{b_i}{\rho}{a_i} & \braket[3]{b_i}{\rho}{b_i} + \frac{\Tr{\rho} - \braket[3]{a_i}{\rho}{a_i} - \braket[3]{b_i}{\rho}{b_i}}{2}
    \end{pmatrix}.
\end{equation}
This map is obviously CPTP and covariant.
We denote this map by $\Lambda_{i}^{(1.2)}(\cdot)$.

\vskip\baselineskip
(3) For each $i$, we distill the pure state $\phi_{\widetilde{E'}_{i}}$ on $\widetilde{E'}_{i}$ defined by
\begin{equation}
    \ket{\phi_{\widetilde{E'}_{i}}} \coloneqq \frac{\ket{0}_{\widetilde{E'}_{i}} + \ket{1}_{\widetilde{E'}_{i}}}{\sqrt{2}}
\end{equation}
from $\rho_i\coloneqq \Lambda_{i}^{(1.2)}\pab{\widetilde{J}_{\E}^{\otimes \alpha_{i}}}$.
This distillation is implemented by the following protocol proposed by Marvian.

\begin{proposition}{Covariant sublinear distillation of coherent states (\textcite[Thm.~\& Suppl.~Note 7]{Marvian2020coherence})}{RT.conversion.prior-work.Marvian}
    Let $\rho \in \L(A)$ be a full-rank coherent state and $\phi \in \L(B)$ be a pure coherent state.
    Assume that the periods of these two states are equal, i.e., $\inf\set{\tau}{\U_{\tau}(\rho) = \rho} = \inf\set{\tau}{\U_{\tau}(\phi) = \phi}$.

    Then, for any natural-number sequence $\{m_{n}\}_{n}$ satisfying $\lim_{n \to \infty} m_{n} / n = 0$ and for any positive constant $\epsilon > 0$, there exists a covariant-channel sequence $\{\Lambda_{n}\}_{n}$ such that, for sufficiently large natural numbers $n$, we have $\Vab{\Lambda_{n}(\rho^{\otimes n}) - \phi^{\otimes m_{n}}}_{1} \leq \epsilon$.
\end{proposition}

Using this protocol, we convert $\rho_{i}^{\otimes n / \sum_{j} \alpha_{j}}$ to $\phi_{\widetilde{E'}_{i}}^{\otimes l_{n}}$, where $l_{n}$ is a natural number sequence satisfying $\lim_{n \to \infty} l_{n} / n = 0$.
We denote this transformation by $\Lambda_{n,i}^{(1.3)}$, and denote the asymptotic conversion error by $\epsilon_{n}^{(i)}$, which can be set arbitrarily small by taking $n$ sufficiently large.
Thus, the overall error in step 1, $\sum_i \epsilon_n^{(i)}$, can be suppressed to an arbitrarily small value.

\subsection{Step 2: Asymptotic conversion from quantum states to unitary channels}
Since the obtained state $\phi_{\widetilde{E'}}^{\otimes l_{n}}$ is the same as the binomial distribution state $\eta_{E}^{(l_{n})}$ introduced in \cref{thm:Aberg.eta.construction}, we can obtain the target channel $\U^{\otimes m_{l_{n}}}$ by employing the conversion protocol shown in \cref{sec:Aberg}.
Here, $\{m_{k}\}_{k}$ is a sequence of natural numbers satisfying $\lim_{k \to \infty} m_{k} / \sqrt{k} = 0$.

Concretely, we set $S = A'^{\otimes m_{l_{n}}}$ and apply \cref{thm:Aberg.Kc.construction.many-body-remark}. 
Then, we get an asymptotic conversion from $\phi_{\widetilde{E'}}^{\otimes l_{n}}$ to $\U^{\otimes m_{n}}$ with error
\begin{equation}
\epsilon_2\geq \left\lceil \sqrt{\frac{8 \vab{K_{U}} \pab{c_{\rmmax}^{(U)} - c_{\rmmin}^{(U)}} m_{l_{n}}}{\sqrt{l_n}} }\right\rceil.
\end{equation}
This clearly shows that we have a transformation from $\phi_{\widetilde{E'}}^{\otimes l_{n}}$ to $\U^{\otimes m_{n}}$ with a vanishing error if $\lim_{k \to \infty} m_{k} / \sqrt{k} = 0$ is satisfied.

In summary, both step 1 and step 2 have vanishing errors, which completes the proof of \cref{thm:channelgo.main-theorem}.

\newpage
\section{Measurement distillation (Proof of \cref{thm:main.measurementnogo,thm:main.measurementgo})}

In this section, we turn to asymptotic distillation of quantum measurements.
Treating transformations of quantum measurements is much more difficult compared to channel transformations, and thus it had remained largely unexplored, especially within resource-theoretic frameworks.
Here, using the framework of the resource theory of asymmetry, we prove both the no-go theorem and the achievability theorem.

\subsection{Background and main theorems}

\subsubsection{Quantum measurements}

In our framework, we treat a measurement as a quantum channel from a quantum state $\rho$ to classical information, which is implemented by an incoherent state.
We first define a measurement channel.
\begin{definition}{Measurement channel}{}
    Let $\{Q_{k}\}_{k} \subseteq \L(A)$ be a POVM.
    A quantum channel $\M_{\{Q_{k}\}_{k}} \in \L(A \to B)$ is called a (POVM) measurement channel if, for any $\rho \in \L(A)$,
    \begin{equation}
        \M_{\{Q_{k}\}_{k}}(\rho) = \sum_{k} \Tr(Q_{k} \rho) \ketbra{k}{k},
    \end{equation}
    where $\{\ket{k}\}_{k}$ is an orthonormal basis of the output system $B$.
    In particular, when $\{Q_{k}\}_{k}$ is a projective measurement, $\M_{\{Q_{k}\}_{k}}$ is called a projective-measurement channel.
\end{definition}
We remark that in our definition of measurement channels the post-measurement state is supposed to be discarded.
Thus, a measurement channel is always a map from a quantum state to an incoherent state.
In the following, we simply refer to $\M_{\{Q_{k}\}_{k}}$ as a measurement channel when $\{Q_{k}\}_{k}$ is a POVM, and as a projective-measurement channel when $\{Q_{k}\}_{k}$ is a projective measurement.
Also note that the output state of this channel is always diagonal in the basis $\{\ket{k}\}_{k}$, which confirms that the output is classical.

We remark that any measurement channel maps a quantum state to a classical state, so one may think that coherent measurements fail to create coherent states from incoherent states.
However, fortunately, coherent measurements can indeed produce quantum outputs with coherence by applying a measurement channel to a subsystem of a composite system.

We finally clarify the equivalence of a coherent measurement and a non-covariant measurement, which is a direct consequence of \textcite[Lem.~3]{Marvian2014modes}.

In this section, as the resource object in the resource theory of asymmetry, we focus on coherent measurements.
\begin{proposition}{Equivalence conditions for coherent measurements}{}
    For a measurement channel $\M_{\{Q_{k}\}_{k}} \in \L(A \to B)$, $\M_{\{Q_{k}\}_{k}}$ is a coherent measurement if and only if at least one POVM element is non-symmetric.
\end{proposition}

\subsubsection{Transformations of quantum measurements}
Now we shall formulate a measurement transformation, which is a special case of a channel transformation.

\begin{definition}{Transformation of quantum measurements}{}
    A measurement transformation is defined as a transformation from a given quantum channel $\E \in \L(A \to B)$ to a target measurement channel $\M_{\{P_{k}\}_{k}} \in \L(A' \to B')$.
    An asymptotic transformation of quantum measurements is defined analogously to an asymptotic channel transformation.

    A measurement distillation is defined as the case where the target measurement channel is projective.
\end{definition}

Here, although the input channel can be set to a general quantum channel $\E$, a particularly important case is when $\E$ itself is a measurement channel, i.e., $\M_{\{Q_{k}\}_{k}} \to \M_{\{P_{k}\}_{k}}$.
Although many studies have addressed distillations of quantum states and quantum channels, distillations of quantum measurements had remained almost untouched especially in resource theories.
One major obstacle lies in the fact that the target channel of measurement distillation lacks the unitary structure that simplifies channel distillation.
In channel distillation, the target is typically a unitary channel, whose unitary structure provides powerful tools for analysis. 
By contrast, in measurement distillation, even the ideal target (i.e., a projective measurement $\M_{\{P_{k}\}_{k}} = \sum_{k} \Tr(P_{k} \cdot) \ketbra{k}{k}$) is a non-unitary channel. 
Consequently, when we formulate the problem as a channel-conversion problem, measurement distillation involves a transformation between non-unitary channels, and many techniques developed for unitary-channel distillation do not apply directly.

We remark that although a measurement conversion has been rarely investigated, some exceptional studies have treated it, mainly with different motivations from ours. 
For example, \textcite{Linden2025how} studied the reproduction of one measurement from another using quantum pre-processing and classical post-processing. 
They derived one-shot error bounds and constructed multi-copy protocols, including asymptotic schemes with rates characterized in terms of classical capacity. 
However, their analysis mainly treats achievability rather than an optimal rate characterization, and no converse bound is provided. 
In addition, their framework allows a broad class of processing operations, not imposing a resource-theoretic physical constraint on admissible transformations. 
The problem considered in this paper is therefore complementary: we investigate the optimal asymptotic conversion law under explicitly constrained free operations.

\subsubsection{Main theorems}
We first present our results on asymptotic distillations of quantum measurements, which consist of a no-go theorem and an achievability theorem.

\begin{theorem}{No-go theorem for asymptotic distillation of coherent measurements}{measurementnogo.main-theorem}
    Let $C'$ be a system with trivial Hamiltonian $H_{C'} = I_{C'}$.
    Let $\E \in \L(A \to B)$ be a coherent full-rank channel (\cref{thm:channelnogo.fullrank}), and let $\M_{\{P_{k}\}_{k}} \in \L(A' \to C')$ be a coherent projective-measurement channel.
    If $\{m_{n}\}_{n}$ is a sequence of natural numbers satisfying $\lim_{n \to \infty} m_{n} / \sqrt{n} > 0$, then there exists a positive constant $\epsilon > 0$ such that for any covariant-comb sequence $\{\Theta_{n}\}_{n}$ and any natural number $n$, $\Vab{\Theta_{n}(\E^{\times n}) - \M_{\{P_{k}\}_{k}}^{\otimes m_{n}}}_{\diamond} > \epsilon$.
\end{theorem}

\begin{theorem}{Achievable protocol of asymptotic distillation of coherent measurements}{measurementgo.main-theorem}
    Let $\E \in \L(A \to B)$ be a coherent channel, and let $\M_{\{P_{k}\}_{k}} \in \L(A' \to C')$ be a coherent projective-measurement channel.
    If $\calC(\E) \supseteq \calC\pab{\M_{\{P_{k}\}_{k}}}$ and $\{m_{n}\}_{n}$ is a sequence of natural numbers satisfying $\lim_{n \to \infty} m_{n} / \sqrt{n} = 0$, then for any positive constant $\epsilon > 0$ there exists a covariant-comb sequence $\{\Theta_{n}\}_{n}$ such that for all sufficiently large $n$, $\Vab{\Theta_{n}(\E^{\times n}) - \M_{\{P_{k}\}_{k}}^{\otimes m_{n}}}_{\diamond} \leq \epsilon$.
\end{theorem}

The former no-go theorem (\cref{thm:measurementnogo.main-theorem}) states that the asymptotic distillation $\E^{\times n} \to \M_{\{P_{k}\}_{k}}^{\otimes m_{n}}$ is impossible.
The latter achievability theorem (\cref{thm:measurementgo.main-theorem}) states that there exists an asymptotic distillation protocol $\E^{\times n} \to \M_{\{P_{k}\}_{k}}^{\otimes m_{n}}$.
These two theorems provide a clear characterization of the possible and impossible regimes for asymptotic distillation of quantum measurements, which is the first result on measurement distillations within the resource theory of asymmetry.

As noted above, we cannot derive these results by directly applying standard channel-theoretic methods, since the target of measurement transformations is a non-unitary channel.
We overcome this difficulty by leveraging Wigner-Araki-Yanase-type constraints.

Interestingly, although the target channel here is non-unitary (projective measurement), the obtained threshold coincides with that in the asymptotic channel distillation with unitary targets (\cref{thm:channelnogo.main-theorem,thm:channelgo.main-theorem}).
This coincidence is currently established only in this specific setting, and it is not yet clear whether it extends directly to other resource-theoretic settings.
Still, it is plausible that analogous coincidences between channels and measurements exist in other resource theories.

\subsection{Proof of no-go theorem}\label{sec:measurement no-go}
In this subsection, we prove the no-go theorem of measurement distillations (\cref{thm:measurementnogo.main-theorem}).
We prove it by contradiction, which follows the same flow as the no-go theorem for channel distillation (\cref{thm:channelnogo.main-theorem}):
we assume, contrarily to the claim, that $\E^{\times n} \to \M_{\{P_{k}\}_{k}}^{\otimes m}$ is implementable by a covariant operation.
Then, using \cref{thm:Aberg.extended.main,thm:channelnogo.step1.Wilming}, we construct an exact covariant conversion protocol from a quantum state $\eta_{E}$ into a full-rank channel $\E$.
Combining with the assumption, we obtain a covariant conversion protocol $\eta^{\otimes n} \to \M_{\{P_{k}\}_{k}}^{\otimes m}$.
On the other hand, employing a Wigner-Araki-Yanase type bound, we independently show this transformation is impossible, which is a contradiction.

Since the only difference between the proof of \cref{thm:channelnogo.main-theorem} and this proof is the last step (prohibiting the obtained state-to-channel conversion by employing Wigner-Araki-Yanase type bound), in the following we discuss only the last step.

\bigskip

In the proof of \cref{thm:channelnogo.main-theorem}, we derived a limitation on possible state-to-unitary-channel conversions via the asymptotic extension (\cref{thm:channelnogo.step2.TSS.many-body}) of the unitary WAY theorem.
However, in measurement distillation, we cannot obtain a similar limitation simply by applying the asymptotic extension of the WAY theorem.
In fact, the counterpart of the WAY theorem to the measurement setting reads~\cite[Thm.~2]{Tajima2022universal}
\begin{equation}
    \sqrt{\F_{\eta_{E}}(H_{E})} \geq \frac{\max_{k} \sqrt{2} \Vab{[H_{S}, P_{k}]}_{\infty}}{\epsilon} - (\Delta(H_{S}) + 2 \Delta(H_{S'})), \label{eq:measurementnogo.TTK.oneshot}
\end{equation}
while the term $\max_{k} \Vab{[H, P_{k}]}_{\infty}$ in the asymptotic settings is usually not proportional to the number $m$ of target measurement channels.
To avoid this difficulty, we instead use the following proposition.

\begin{proposition}{Refined WAY theorem}{measurementnogo.TTK.extension}
    Let $S'$ be a system with trivial Hamiltonian $H_{S'} = I_{S'}$.
    Let $\M_{\{P_{k}\}_{k = 1}^{K}} \in \L(S \to S')$ be a coherent projective-measurement channel, and let $\eta_{E} \in \L(E)$ be a coherent state.
    Then, a covariant operation implementing $\eta_{E} \to_{\delta} \M_{\{P_{k}\}_{k}}$ within error $\delta$ in terms of the channel purified distance satisfies
    \begin{equation}
        \sqrt{\F_{\eta_{E}}(H_{E})} \geq \max_{\Pi \in \P} \max_{\substack{\ket{\psi}: \Pi \ket{\psi} = \ket{\psi} \\ \ket{\psi^{\bot}}: \Pi \ket{\psi^{\bot}} = O}} \frac{\vab{\braket[3]{\psi}{H_{\rmin}}{\psi^{\bot}}}}{\sqrt{2} \delta} - \Delta(H_{\rmin}). \label{eq:refined-WAY}
    \end{equation}
    Here, $\P$ is a set of projection operators onto a subspace spanned by some energy eigenstates defined as $\P \coloneqq \set{\sum_{k \in \I} P_{k}}{\I \subseteq \{1, 2, \dots, K\}}$.
\end{proposition}

We first notice that the coefficient $\max_{\Pi \in \P} \max_{\substack{\ket{\psi}: \Pi \ket{\psi} = \ket{\psi} \\ \ket{\psi^{\bot}}: \Pi \ket{\psi^{\bot}} = O}}\vab{\braket[3]{\psi}{H_{\rmin}}{\psi^{\bot}}}$ in \cref{eq:refined-WAY} is sharper than the coefficient $\max_k \Vab{[H_{S}, P_{k}]}_{\infty}$ in \cref{eq:measurementnogo.TTK.oneshot}, which is shown as follows.
For any $\ket{\phi}$, we can expand it as $\ket{\phi}=\alpha \ket{\phi_k}+\beta \ket{\phi_k^\perp}$ with $P_k\ket{\phi_k}=\ket{\phi_k}$ and $P_k\ket{\phi_k^\perp}=O$.
Using this expansion, $\vab{[H_S, P_k]\ket{\phi}}$ can be evaluated as
\begin{equation}
    \vab{[H_S, P_k] \ket{\phi}} = \vab{(H_S P_k-P_k H_S)(\alpha \ket{\phi_k} + \beta \ket{\phi_k^\perp})} = \vab{\beta P_k H_S \ket{\phi_k^\perp}} = \vab{\beta} \vab{\bra{\psi_k} H_S \ket{\phi_k^\perp}},
\end{equation}
where $\ket{\psi_k}$ is a suitable state satisfying $P_k\ket{\psi_k}=\ket{\psi_k}$.
Since $\max_{\ket{\phi}} \vab{[H_S, P_k]\ket{\phi}} = \Vab{[H_{S}, P_{k}]}_{\infty}$, we conclude that the coefficient in \cref{eq:measurementnogo.TTK.oneshot} is a special case of that in \cref{eq:refined-WAY} by restricting $\Pi$ to be one of $P_k$.
This improvement allows us to obtain a linearly growing coefficient in the asymptotic setting.

We remark on an important advantage of \cref{eq:refined-WAY} compared to \cref{eq:measurementnogo.TTK.oneshot}; the applicable class of approximating channels.
In the setting of \cref{eq:measurementnogo.TTK.oneshot}, the actual output channel with error should also be a measurement channel.
However, since there exists a channel which is very close to the target measurement channel but this channel itself is not a measurement channel (e.g., it has small off-diagonal coefficients), we cannot derive the desired impossibility statement in \cref{thm:measurementnogo.main-theorem} under this restriction.
By contrast, in the setting of \cref{thm:measurementnogo.TTK.extension}, the actual output channel is a general quantum channel, which enables us to prove \cref{thm:measurementnogo.main-theorem}.

On the other hand, \cref{thm:measurementnogo.main-theorem} puts a small additional requirement compared to \cref{eq:measurementnogo.TTK.oneshot}.
Precisely, we assume that the Hamiltonian of $S'$ is trivial: $H_{S'}=I_{S'}$.
As seen in the proof, we put this assumption in order to use the fact that a unital channel preserves the identity.
Still, in many practical cases this is not problematic.

Now we prove \cref{thm:measurementnogo.TTK.extension}.
We employ the following result on the relation between coherence in the ancillary system and state reversibility shown in \textcite[Thm.~1]{Tajima2022universal}.
Below, we presuppose $S\otimes E=S'\otimes F$.

\begin{lemma}{}{measurementnogo.SIQ.theorem.orthogonal-version}
    Let $\Lambda \in \L(S \to S')$ be a quantum channel implemented by a tuple $(E, F, \eta_{E}, V_{SE})$ as $\Lambda \coloneqq \Tr_{F} \bab{V_{SE} (\cdot \otimes \eta_{E}) V_{SE}^{\dag}}$.
    If the pure states $\psi$ and $\psi^{\bot}$ are orthogonal, then we have
    \begin{equation}
        \sqrt{\F_{\eta_{E}}(H_{E})} \geq \frac{\vab{\braket[3]{\psi}{\pab{H_{S} - \Lambda^{\dag}(I_{S'})}}{\psi^{\bot}}}}{\sqrt{2} \delta_{\text{irrev}}} - (\Delta(H_{S}) + \Delta(H_{S'})).
    \end{equation}
    where $\delta_{\text{irrev}}$ is the irreversibility defined by
    \begin{equation}
        \delta_{\text{irrev}} \coloneqq \min_{\calR \in \L(S' \to S): \text{CPTP}} \sqrt{\frac{1}{2} (1 - \Fid(\calR \circ \Lambda(\psi), \psi)^{2}) + \frac{1}{2} (1 - \Fid(\calR \circ \Lambda(\psi^{\bot}), \psi^{\bot})^{2}}).
    \end{equation}
\end{lemma}

Using this lemma, we show \cref{thm:measurementnogo.TTK.extension}.

\begin{proof}[Proof of \cref{thm:measurementnogo.TTK.extension}]
For any index set $\I \subseteq \{1, 2, \dots, K\}$, we define a projector on $S$ by $\Pi_{\I} \coloneqq \sum_{k \in \I} P_{k}$.
We fix pure states $\psi_{\I}, \, \psi_{\I}^{\bot} \in \L(S)$ satisfying $\Pi_{\I} \ket{\psi_{\I}} = \ket{\psi_{\I}}, \, \Pi_{\I} \ket{\psi_{\I}^{\bot}} = O$.
Since $\{P_{k}\}$ is projective, such states always exist for any $\I$.

Let $\{\ket{k}\}_{k}$ be an orthonormal basis of $S'$.
We define a quantum channel $\calR_{\I} \in \L(S' \to S)$ by
\begin{equation}
    \calR_{\I} \coloneqq \sum_{k \in \I} \braket[3]{k}{\cdot}{k} \ket{\psi_{\I}}\bra{\psi_{\I}} + \sum_{k \notin \I} \braket[3]{k}{\cdot}{k} \ket{\psi_{\I}^{\bot}}\bra{\psi_{\I}^{\bot}}.
\end{equation}
Then, from the definition of $\psi_{\I}$,
\begin{equation}
    \begin{split}
        \calR_{\I} \circ \M_{\{P_{k}\}_{k}}(\psi_{\I}) &= \calR_{\I} \pab{\sum_{k = 1}^{K} \Tr(P_{k} \psi_{\I}) \ketbra{k}{k}} \\
        \Explain{\Pi_{\I} \ket{\psi} = \ket{\psi}} &= \calR_{\I} \pab{\sum_{k \in \I} \Tr(P_{k} \psi_{\I}) \ketbra{k}{k}} \\
        \Explain{\text{Definition of } \calR_{\I}} &= \sum_{k \in \I} \Tr(P_{k} \psi_{\I}) \, \psi_{\I} \\
        \Explain{\Pi_{\I} = \sum_{k \in \I} P_{k}} &= \Tr(\Pi_{\I} \psi_{\I}) \, \psi_{\I} \\
        &= \psi_{\I}.
    \end{split}
\end{equation}
We combine this relation, the assumption of \cref{thm:measurementnogo.TTK.extension} that there exists a covariant transformation $\eta_{E} \mapsto \Lambda \approx_{\delta} \M_{\{P_{k}\}_{k}}$, and the definition of error $\delta$, which yields
\begin{equation}
    \begin{split}
        \delta &= \max_{\rho} \sqrt{1 - \Fid(\Lambda(\rho), \M_{\{P_{k}\}_{k}}(\rho))^{2}} \\
        \Explain{\rho \coloneqq \psi_{\I}} &\geq \sqrt{1 - \Fid(\Lambda(\psi_{\I}), \M_{\{P_{k}\}_{k}}(\psi_{\I}))^{2}} \\
        \Explain{\text{Monotonicity}} &\geq \sqrt{1 - \Fid(\calR_{\I} \circ \Lambda(\psi_{\I}), \calR_{\I} \circ \M_{\{P_{k}\}_{k}}(\psi_{\I}))^{2}} \\
        \Explain{\calR \circ \M_{\{P_{k}\}_{k}}(\psi_{\I}) = \psi_{\I}} &= \sqrt{1 - \Fid(\calR_{\I} \circ \Lambda(\psi_{\I}), \psi_{\I})^{2}}.
    \end{split}
\end{equation}
Similarly, one obtains $\calR_{\I} \circ \M_{\{P_{k}\}_{k}}\pab{\psi_{\I}^{\bot}} = \psi_{\I}^{\bot}$ and $\delta \geq \sqrt{1 - \Fid(\calR_{\I} \circ \Lambda(\psi_{\I}^{\bot}), \psi_{\I}^{\bot})^{2}}$.

Now we apply \cref{thm:measurementnogo.SIQ.theorem.orthogonal-version} to our setting with $\ket{\psi}=\ket{\psi_{\I}}$.
The irreversibility $\delta_{\text{irrev}}$ is evaluated as
\begin{equation}
    \begin{split}
        \delta_{\text{irrev}} &\coloneqq \min_{\calR \in \L(B \to A): \text{CPTP}} \sqrt{\frac{1}{2} (1 - \Fid(\calR \circ \Lambda(\psi_{\I}), \psi_{\I})^{2}) + \frac{1}{2} (1 - \Fid(\calR \circ \Lambda(\psi_{\I}^{\bot}), \psi_{\I}^{\bot})^{2})} \\
        \Explain{\text{We set } \calR \text{ to } \calR_{\I}} &\leq \sqrt{\frac{1}{2} (1 - \Fid(\calR_{\I} \circ \Lambda(\psi_{\I}), \psi_{\I})^{2}) + \frac{1}{2} (1 - \Fid(\calR_{\I} \circ \Lambda(\psi_{\I}^{\bot}), \psi_{\I}^{\bot})^{2})} \\
        &\leq \sqrt{\frac{1}{2} \delta^{2} + \frac{1}{2} \delta^{2}} \\
        &= \delta.
    \end{split}
\end{equation}
Thus \cref{thm:measurementnogo.SIQ.theorem.orthogonal-version} reads
\begin{equation}
    \begin{split}
        \sqrt{\F_{\eta_{E}}(H_{E})} &\geq \frac{\vab{\braket[3]{\psi_{\I}}{\pab{H_{S} - \Lambda^{\dag}(I_{S'})}}{\psi_{\I}^{\bot}}}}{\sqrt{2} \delta_{\text{irrev}}} - (\Delta(H_{S}) + \Delta(I_{S'})) \\
        \Explain{\delta_{\text{irrev}} \leq \delta, \Delta(I_{S'}) = 0} &\geq \frac{\vab{\braket[3]{\psi_{\I}}{\pab{H_{S} - \Lambda^{\dag}(I_{S'})}}{\psi_{\I}^{\bot}}}}{\sqrt{2} \delta} - \Delta(H_{S}) \\
        \Explain{\Lambda^{\dag}(I_{S'}) = I_{S}} &= \frac{\vab{\braket[3]{\psi_{\I}}{H_{S}}{\psi_{\I}^{\bot}}}}{\sqrt{2} \delta} - \Delta(H_{S}).
    \end{split}
\end{equation}
This relation holds for any choice of $\I \subseteq \{1,2,\dots,K\}$ and any pure states $\psi_{\I}, \psi_{\I}^{\bot}$ with $\Pi_{\I}\ket{\psi_{\I}}=\ket{\psi_{\I}}, \Pi_{\I}\ket{\psi_{\I}^{\bot}}=O$.
Thus, taking maximization over $\Pi$ (i.e., $\I$),$\psi_{\I}$, and $\psi_{\I}^{\bot}$, we arrive at \cref{thm:measurementnogo.TTK.extension}.
\end{proof}

Using \cref{thm:measurementnogo.TTK.extension}, we derive an extension of the WAY theorem to the asymptotic setting.

\begin{proposition}{Extended WAY theorem to asymptotic setting}{measurementnogo.TTK.asymptotic}
    Let $S'$ be a system with trivial Hamiltonian $H_{S'} = I_{S'}$.
    Let $\M_{\{P_{k}\}_{k = 1}^{K}} \in \L(S \to S')$ be a coherent projective-measurement channel, and $\eta_{E} \in \L(E)$ a coherent state.
    If a covariant channel transforms $\eta_{E}^{\otimes n}$ to $\M_{\{P_{k}\}_{k}}^{\otimes m}$ with error $\delta$ in terms of the channel purified distance, then there exists a positive constant $\alpha > 0$ depending on $\{ P_k\}_k$ and $H$ but not on other quantities such that
    \begin{equation}
        \sqrt{n} \sqrt{\F_{\eta_{E}}(H_{E})} \geq \frac{m \alpha}{\sqrt{2} \delta} - m \Delta(H_{S}). \lb{eq:extended-WAY-multiple}
    \end{equation}
\end{proposition}

This theorem is a projective-measurement counterpart of \cref{thm:channelnogo.step2.TSS.many-body}, which is an extension of the unitary WAY theorem to the setting of multiple copies.
We note that in proving \cref{thm:measurementnogo.main-theorem} the concrete value of $\alpha$ is not essential. 
Its concrete value is $c_{2}$ in the proof below.

\begin{proof}
We apply \cref{thm:measurementnogo.TTK.extension} to a covariant transformation $\eta_{E}^{\otimes n} \to_{\delta} \M_{\{P_{k}\}_{k}}^{\otimes m}$ and use the additivity of quantum Fisher information $\F$ and $\Delta$ (\cref{eq:RT.RTA.QFI.additivity} and Eq.~\eqref{Delta-additive}), which reads
\begin{equation}
    \sqrt{n} \sqrt{\F_{\eta_{E}}(H_{E})} \geq \max_{\Pi \in \P_{m}} \max_{\substack{\ket{\psi}: \Pi \ket{\psi} = \ket{\psi} \\ \ket{\psi^{\bot}}: \Pi \ket{\psi^{\bot}} = O}} \frac{\vab{\braket[3]{\psi}{H_{S^{\otimes m}}}{\psi^{\bot}}}}{\sqrt{2} \delta} - m \Delta(H_{S}). \label{eq:measurementnogo.TTK.asymptotic.TTK-extension-substitution}
\end{equation}
Here $\P_{m} \coloneqq \set{\bigotimes_{l=1}^{m} \Pi_{l}}{\Pi_{l} \in \P}$ is a set of products of $m$ projection operators.

The comparison of \cref{eq:measurementnogo.TTK.asymptotic.TTK-extension-substitution} with \cref{eq:extended-WAY-multiple} clearly show that our remaining task is to prove that $\max_{\Pi \in \P_{m}} \max_{\substack{\ket{\psi}: \Pi \ket{\psi} = \ket{\psi} ,  \ket{\psi^{\bot}}: \Pi \ket{\psi^{\bot}} = O}}\vab{\braket[3]{\psi}{H_{S^{\otimes m}}}{\psi^{\bot}}}$ is proportional to $m$.
It suffices to show that the quantity $\vab{\braket[3]{\psi}{H_{S^{\otimes m}}}{\psi^{\bot}}}$ with a suitable choice of $\Pi, \psi, \psi^{\bot}$ is proportional to $m$.
Below, we construct them explicitly.

Since $\{P_{k}\}_{k}$ is a coherent projective measurement, there exists an index $k^{\star}$ such that $\bab{H_{S}, P_{k^{\star}}} \neq 0$.
Hence there exists an eigenstate of $P_{k^{\star}}$ with eigenvalue 1, which we denoted by $\ket{0}$, such that $H_{S}\ket{0}$ is not an eigenstate of $P_{k^{\star}}$.
We expand $H_{S}\ket{0}$ as
\begin{gather}
    P_{k^{\star}} \ket{0} = \ket{0}, \label{eq:measurementnogo.TTK.asymptotic.state0} \\
    H_{S} \ket{0} = c_{1} \ket{\phi_{1}} + c_{2} \ket{\phi_{2}} \quad (c_{2} \neq 0), \label{eq:measurementnogo.TTK.asymptotic.state1}
\end{gather}
where $\ket{\phi_{1}}, \ket{\phi_{2}}$ are eigenstates with eigenvalue 1 of $P_{k^{\star}}$ and $I_{S}-P_{k^{\star}}$, respectively.
Using the arbitrariness of the phase of $\ket{\phi_2}$, without loss of generality we assume that the coefficient $c_2$ is a positive real number.
Below, we denote this $\ket{\phi_{2}}$ by $\ket{1}$.

We denote $\Pi_{0} \coloneqq P_{k^{\star}}, \, \Pi_{1} \coloneqq I_{S} - P_{k^{\star}}$, and define
\begin{equation}
    \Pi_{\mathbf{i}} \coloneqq \bigotimes_{l = 1}^{m} \Pi_{i_{l}}
\end{equation}
for $\mathbf{i}\in\{0,1\}^{m}$.
Using this, we introduce a projection operator onto the parity-even sector:
\begin{equation}
    \Pi_{\star} \coloneqq \sum_{\substack{\mathbf{i} \in \{0,1\}^{m} \\ \vab{\mathbf{i}}: \text{even}}} \Pi_{\mathbf{i}}.
\end{equation}
Here $\vab{\mathbf{i}}$ denotes the number of 1's in $\mathbf{i}$.
Finally we define $\ket{\psi_{\star}}, \ket{\psi_{\star}^{\bot}} \in S^{\prime \otimes m}$ by
\begin{gather}
    \ket{\psi_{\star}} \coloneqq \frac{1}{\sqrt{2^{m-1}}} \sum_{\substack{\mathbf{i} \in \{0,1\}^{m} \\ \vab{\mathbf{i}}: \text{even}}} \ket{\mathbf{i}}, \\
    \ket{\psi_{\star}^{\bot}} \coloneqq \frac{1}{\sqrt{2^{m-1}}} \sum_{\substack{\mathbf{i} \in \{0,1\}^{m} \\ \vab{\mathbf{i}}: \text{odd}}} \ket{\mathbf{i}},
\end{gather}
where $\ket{\mathbf{i}} \coloneqq \bigotimes_{l = 1}^{m} \ket{i_{l}}$ and $\ket{i_{l}} \in \{\ket{0},\ket{1}\}$ are the states used in \cref{eq:measurementnogo.TTK.asymptotic.state0,eq:measurementnogo.TTK.asymptotic.state1}.

Now we shall show that these $\Pi_{\star}$, $\ket{\psi_{\star}}$, and $\ket{\psi_{\star}^{\bot}}$ lead to the desired linearly-growing bound with respect to $m$ (i.e., $\vab{\braket[3]{\psi_{\star}}{H_{S^{\otimes m}}}{\psi_{\star}^{\bot}}}$ is proportional to $m$).
Recall that $H_{S^{\otimes m}}=\sum_{i=0}^{m-1}I_{S^{\otimes i}}H_S\otimes I_{S^{\otimes m-1-i}}$.
The contribution of a summand, e.g., $H_{S}\otimes I_{S^{\otimes(m-1)}}$, reads
\begin{equation}
    \begin{split}
        &\mathrlap{\braket[3]{\psi_{\star}}{H_{S} \otimes I_{S^{\otimes (m - 1)}}}{\psi_{\star}^{\bot}}} \hphantom{{}\iff{}} \\
        &= \frac{1}{2^{m-1} }\pab{\sum_{\substack{\mathbf{i} \in \{0,1\}^{m} \\ \vab{\mathbf{i}}: \text{even}}} \bra{\mathbf{i}}} H_{S} \otimes I_{S^{\otimes (m - 1)}} \pab{\sum_{\substack{\mathbf{j} \in \{0,1\}^{m} \\ \vab{\mathbf{j}}: \text{odd}}} \ket{\mathbf{j}}} \\
        \Explain{\text{Orthogonality}} &= \frac{1}{2^{m-1}} \pab{\braket[3]{0}{H_{S}}{1} \sum_{\substack{\mathbf{i} \in \{0,1\}^{m-1} \\ \vab{\mathbf{i}}: \text{even}}} \sum_{\substack{\mathbf{j} \in \{0,1\}^{m-1} \\ \vab{\mathbf{j}}: \text{even}}} \braket{\mathbf{i}}{\mathbf{j}} + \braket[3]{1}{H_{S}}{0} \sum_{\substack{\mathbf{i} \in \{0,1\}^{m-1} \\ \vab{\mathbf{i}}: \text{odd}}} \sum_{\substack{\mathbf{j} \in \{0,1\}^{m-1} \\ \vab{\mathbf{j}}: \text{odd}}} \braket{\mathbf{i}}{\mathbf{j}}} \\
        &= \frac{1}{2^{m-1}} \pab{\braket[3]{0}{H_{S}}{1} \cdot \#\set{\mathbf{i} \in \{0,1\}^{m-1}}{\vab{\mathbf{i}}: \text{even}} + \braket[3]{1}{H_{S}}{0} \cdot \#\set{\mathbf{i} \in \{0,1\}^{m-1}}{\vab{\mathbf{i}}: \text{odd}}} \\
        &={c_{2}},
    \end{split}
\end{equation}
where we used the fact that $c_{2}=\braket[3]{0}{H_{S}}{1}$ is real.
The same calculation applies to the other terms, which gives the desired linearly growing behavior:
\begin{equation}
    \braket[3]{\psi_{\star}}{H_{S^{\otimes m}}}{\psi_{\star}^{\bot}} = m {c_{2}}.
\end{equation}
\end{proof}

Now we are ready to prove \cref{thm:measurementnogo.main-theorem}.

\begin{proof}[Proof of \cref{thm:measurementnogo.main-theorem}]
Consider a covariant transformation $\eta_{E}^{\otimes n} \to_{\delta} \M_{\{P_{k}\}_{k}}^{\otimes m_{n}}$ with error $\lim_{n \to \infty} m_{n} / \sqrt{n} > 0$ with error $\delta$.
Then \cref{thm:measurementnogo.TTK.asymptotic} implies a strictly positive lower bound of error $\delta$ given by
\begin{equation}
    \delta \geq \cfrac{\alpha \cdot \cfrac{m_{n}}{\sqrt{n}}}{\sqrt{\F_{\eta_{E}}(H_{E})} + \Delta(H_{S}) \cdot \cfrac{m_{n}}{\sqrt{n}}},
\end{equation}
where $\alpha$ is a positive constant.
When $\lim_{n \to \infty} m_{n}/\sqrt{n}>0$, the right-hand side is always bounded below by a positive constant, meaning that $\delta$ cannot be a vanishing error.
\end{proof}

\subsection{Achievability proof}\label{sec:measurement go}

In this subsection, we prove the achievability theorem (\cref{thm:measurementgo.main-theorem}).
This theorem is proved by combining the channel-distillation achievability theorem (\cref{thm:channelgo.main-theorem}) with the following lemma.
\begin{lemma}{}{measurementgo.UR.lemma}
    For any coherent projective-measurement channel $\M_{\{P_{k}\}_{k}} \in \L(A' \to C')$, there exist a covariant projective-measurement channel $\M_{\{R_{k}\}_{k}} \in \L(A' \to C')$ and a coherent unitary channel $\U = U \, (\cdot) \, U^{\dag} \in \L(A' \to A')$ such that
    \begin{equation}
        \M_{\{R_{k}\}_{k}} \circ \U = \M_{\{P_{k}\}_{k}}, \label{eq:measurementgo.UR.lemma.channel-equation}
    \end{equation}
    with
    \begin{equation}
        \calC(\U) = \calC\pab{\M_{\{P_{k}\}_{k}}}. \label{eq:measurementgo.UR.lemma.C-equation}
    \end{equation}
\end{lemma}

\begin{figure}[htbp]
    \centering
    \includegraphics[width=0.8\linewidth]{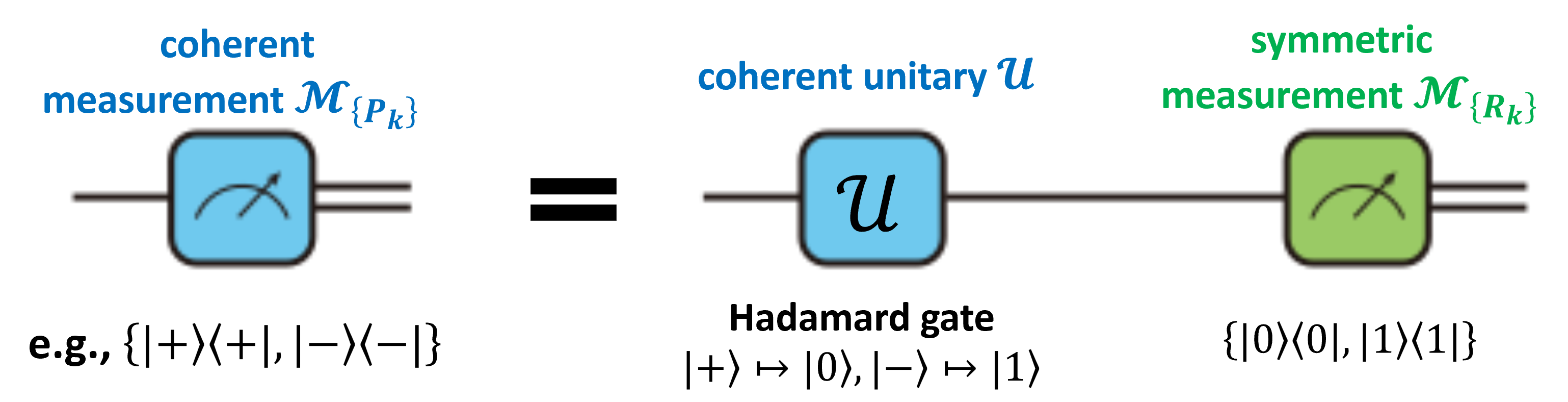}
    \caption{Equivalent representation of coherent projective measurement via unitary transformation and energy-basis measurement: any measurement in a coherent basis (e.g., $\{\ket{+},\ket{-}\}$) can be expressed as a composition of (i) a unitary returning it to the energy basis (e.g., $\ket{+}\mapsto\ket{0},\ket{-}\mapsto\ket{1}$), and (ii) projective measurement in the energy basis (e.g., $\{\ket{0},\ket{1}\}$).}
    \label{fig:measurementgo.UR.lemma}
\end{figure}

A subtle point in its proof is the choice of basis used to expand the subspace of each projector.
Let $P$ be a projection operator onto the subspace spanned by $\{ \ket{2}, \ket{3}\}$.
This expansion clearly shows the incoherence of this projection according to the definition of incoherent channels.
However, the same subspace can also be expanded by the coherent states as $\{\ket{+_{2,3}}, \ket{-_{2,3}}\}$, while this does not make $P$ coherent; it only introduces coherence at the level of the basis vectors.
To avoid such a misleading representation, in the proof we carefully choose the basis which keeps the coherence properties of the projectors.

\begin{proof}
To visualize the structure of $P_k$, we introduce a graph representation $G(P_k)$.
Vertices are integers $j$ labeling energy $E_j$ satisfying $\braket[3]{\psi_j}{P_k}{\psi_j}\neq 0$ with some $\ket{\psi_j}\in V_j$, where $V_j$ is the eigenspace with energy $E_j$.
An edge $ij$ exists if $\braket[3]{\psi_i}{P_k}{\psi_j}\neq 0$ holds with some $\ket{\psi_i}\in V_i$ and $\ket{\psi_j}\in V_j$.
Then, the graph $G(P_k)$ is a composition of some connected subgraphs $G_{k,l}$, which corresponds to the block diagonalization of $P_k$ with respect to the energy eigenbasis.
We denote the corresponding block by $P_{k,l}$, which satisfies $P_k=\sum_l P_{k,l}$.
By construction, if $G(P_k)$ has edge $ij$, this projection operator $P_k$ accompanies coherence $E_i-E_j$,  i.e., $E_i-E_j\in \D(\M_{\{P_k\}_k})\subseteq \calC(\M_{\{P_k\}_k})$.
In addition, due to the connectivity of $G_{k,l}$, for any vertices $i,j$ in $G_{k,l}$ we have $E_i-E_j\in \calC(\M_{\{P_k\}_k})$.

We diagonalize each $P_{k,l}$, and set the composition of the diagonalizing basis as the entire basis of the systems.
Setting the unitary channel $\U$ as a map converting this basis to the energy eigenbasis, we immediately have the desired relations; \cref{{eq:measurementgo.UR.lemma.channel-equation}} and \cref{eq:measurementgo.UR.lemma.C-equation}.
\end{proof}

Finally, we prove \cref{thm:measurementgo.main-theorem}.

\begin{proof}[Proof of \cref{thm:measurementgo.main-theorem}]
Owing to $\calC(\U)=\calC\pab{\M_{\{P_{i}\}_{i}}}$ in \cref{thm:measurementgo.UR.lemma}, we have $\calC(\E)\supseteq\calC(\U)$.
Thus, the desired measurement protocol is obtained by first applying $\U$, which can be constructed from $\E$, and then applying a symmetric measurement channel.
\end{proof}

\end{document}